\documentclass[journal]{IEEEtran}
\usepackage{mystyle}
\usepackage{xr}

\begin{document}
\title{Continuous Relaxation of Trimmed-$\ell_1$ Shrinkage Operator: Algorithmic Computation, Theoretical Analysis, and Simulation Studies}

\author{Taiki Okuda, Kyohei Suzuki, and
Masahiro Yukawa\thanks{This work
was supported by the Grants-in-Aid for Scientific Research (KAKENHI)
under Grant Number 23K22762.
The authors used Anthropic's Claude to improve the readability of the manuscript.
All suggestions were reviewed and revised by the authors.}
\thanks{Corresponding author: Masahiro Yukawa}\thanks{T. Okuda and M. Yukawa are with the Department of Electronics and Electrical Engineering, Keio University, Yokohama 223-8522, Japan (e-mails: okuda.taiki@ykw.elec.keio.ac.jp, yukawa@elec.keio.ac.jp).}\thanks{K. Suzuki is with the Department of Information and Communications Engineering, Institute of Science Tokyo, Yokohama, 226-8501, Japan (e-mail: suzuki.k.439f@m.isct.ac.jp).}}

\maketitle

{\begin{abstract}
The trimmed-$\ell_{1}$ penalty has a notable property
that the sparsity level can be prescribed directly 
by limiting the number of non-penalized components in the estimate
explicitly.
While this penalty is known to yield reduction of estimation biases
and improvements of variable selection performance at the same time,
its associated shrinkage (proximity) operator is ``discontinuous'',
which may cause instability when employed in splitting algorithms.
This article studies its continuous relaxation,
which will be referred to as  the extended trimmed-$\ell_{1}$
 (exTrim-$\ell_{1}$) shrinkage operator,
on the basis of {\em the so-called proximal inclusion and conversion technique}.
We derive an algorithm to compute the shrinkage
and prove that it exactly produces the exTrim-$\ell_1$ shrinkage operator
in finitely many steps when the scaling parameter is sufficiently large.
Simulation studies on sparse modeling with synthetic data and on image denoising show that exTrim-$\ell_1$ shrinkage is relatively insensitive to mismatches between the true sparsity level and its prescribed estimate and, in image denoising, preserves fine structures under imperfect hyperparameter tuning.
These results are obtained with a sufficiently large scaling parameter, without fine tuning.

\end{abstract}}

{}

\section{Introduction}

{%
Sparse estimation arises in various applications, including feature
selection~\cite{tibshirani1996lasso}, compressed
sensing~\cite{donoho2006cs,candes2006robust}, graphical model
estimation~\cite{friedman2008glasso}, and image
processing~\cite{rudin1992tv,elad2006ksvd}.
{
In some applications, the number of nonzero components can be estimated
in advance, e.g., the number of sources in direction-of-arrival
estimation~\cite{wax1985detection} or of propagation
paths in channel estimation~\cite{bajwa2010compressed}; in others, the
number of active components is specified by design, e.g., in sensor
selection~\cite{joshi2009sensor}, best subset
selection~\cite{bertsimas2016best}, and sparse portfolio
optimization~\cite{bertsimas2022scalable}.
In both cases, direct control of the sparsity level of the estimate is
particularly appealing, although the specified number may differ from
the true one, e.g., due to estimation errors.}
The trimmed-$\ell_1$ penalty~\cite{LuoWangZhang2015_DiffTwoNorms,Gotoh2018},
which has been employed in several sparse estimation
problems~\cite{bertsimas2017trimmedlassosparsityrobustness,yun2019trimming,10448119},
enables such direct control: it is defined as the sum of the absolute
values of all components except a prespecified number of the largest ones,
which are left unpenalized.
In addition, it reduces the estimation bias for the active components
compared with the $\ell_1$ penalty.}%

{
This paper focuses on the proximity operator of the trimmed-$\ell_1$
penalty, referred to as the trimmed-$\ell_1$ shrinkage operator, rather than
on the penalty itself.
Because this operator is discontinuous, it may fail to identify the
correct active components when employed in iterative algorithms.
In compressed sensing, abrupt changes in the selected variables caused by
small perturbations may lead to instability in support recovery.
In image processing, such instability can affect the preservation of edges
and fine structures, as will be exemplified in Sections~\ref{sec:exp_3_performance}
and~\ref{sec:exp_3_convergence}.
This motivates us to derive a continuous relaxation of the
trimmed-$\ell_1$ shrinkage operator that overcomes this drawback while
retaining the above advantages.
Accordingly, the focus of this paper is computational rather than
statistical; a statistical analysis of the proposed operator is beyond the
scope of this study.
}

\subsection{Nonconvex Penalties for Sparse Signal Recovery}
\label{subsec:nonconvex}

Sparse optimization has been a workhorse in science and
engineering, especially in signal processing, 
where the optimization problem is often formulated in the following form:
\begin{equation}
  \min_{\bm{x}\in\mathbb{R}^N}~
f(\bm{x})
+ \lambda g(\bm{x}),
\end{equation}
where 
{$f$} is the data fidelity (typically the squared errors),
{$g$} is a sparsity-inducing regularizer, and $\lambda>0$ is the regularization parameter.
When the regularizer is a (usually nonsmooth) convex function, 
proximal splitting methods, such as
forward-backward \cite{combettes:hal-04853626,Lions1979},
Douglas-Rachford \cite{Lions1979},
the alternating direction method of multipliers (ADMM) \cite{Gabay1976},
and primal--dual splitting \cite{Chambolle2011,Condat2013,Vu2013},
have widely been used as efficient solvers.

Many nonconvex regularizers have been investigated 
to improve the performance of sparse estimation,
such as the $\ell_0$ pseudo-norm~\cite{blumensath2008iterativehardthresholdingcompressed,article},
the smoothly clipped absolute deviation (SCAD)~\cite{Fan2001},
the $\ell_p$ quasi-norm for $p\in(0,1)$ \cite{chartrand07,yukawa16,jeong14},
the capped-$\ell_1$ penalty~\cite{zhang2008multi}, 
the minimax concave (MC) penalty \cite{zhang,Selesnick},
the trimmed-$\ell_1$ penalty \cite{LuoWangZhang2015_DiffTwoNorms,bertsimas2017trimmedlassosparsityrobustness,Gotoh2018,yun2019trimming},
and 
the weighted $\ell_0$ and $\ell_1$ norm (WL1L0) regularization~\cite{Berkessa2024}.
Among these, MC and SCAD possess {\em weak convexity},
which yields a well-structured subclass of nonconvex functions
(see Section \ref{subsec:convexity_preserving}).

The present study highlights the trimmed-$\ell_1$ penalty,
which is known to yield
an estimate satisfying the prescribed sparsity constraint under suitable
conditions \cite{Gotoh2018},
in contrast to other sparsity-promoting penalties
whose sparsity level is typically adjusted
via careful tuning of the regularization parameter.
However, finding a globally optimal solution of optimization problems involving
the trimmed-$\ell_1$ penalty is challenging
because it is not weakly convex, so that the convexity-preserving strategy (Section~\ref{subsec:convexity_preserving}) does not apply, and
its proximity operator is discontinuous
\cite{Yukawa_2025} (cf.~Section \ref{subsec:molgrad_continuous_relaxation}).

\subsection{Convexity-Preserving Strategies}
\label{subsec:convexity_preserving}
Assume that $f$ is strongly convex. 
Then, by combining $f$ with a weakly convex penalty $g$, 
the overall cost function $f+\lambda g$ can remain convex by adjusting the regularization parameter appropriately.
This convexity-preserving strategy has evolved significantly 
in the past decade.
The generalized MC (GMC) penalty has been proposed in \cite{Selesnick}
to address the underdetermined case in which the fidelity is not strongly
convex.
Its nontrivial extension called
the linearly involved generalized Moreau enhanced (LiGME) model
\cite{Abe2, abe_ip20} has been developed 
so that the composition with a linear operator can be treated.
The linearly-involved Moreau-enhanced-over-subspace (LiMES) model
has been proposed to address debiased sparse modeling and outlier-robust
signal processing under a unified umbrella \cite{yukawa23}.
The idea is to restrict the impact of enhancement to a subspace
so that the overall convexity can be preserved even in the underdetermined case.
Related work includes the external division operator 
(an affine combination of two proximity operators with positive and negative weights)~\cite{11203249,11203253}.
In particular, a specific instance associated with OSCAR~\cite{bondell2008simultaneous} 
has been shown to be a generalization of the Moreau-enhanced OSCAR regularizer~\cite[Proposition~4]{11203253}.
A unified framework to deal with
a  general class of (non-quadratic) convex fidelity functions
has also been developed under the name of
the partially smoothed difference-of-convex (pSDC) regularizer \cite{zhang23}.

\subsection{Continuous Relaxation Yielding the Proximity Operator of a Weakly Convex Function}
\label{subsec:molgrad_continuous_relaxation}

The proximity operator of a proper lower-semicontinuous weakly-convex
penalty is single-valued
under appropriate scaling.
It can actually be used,
combined with the gradient of a
strongly convex fidelity, in the proximal forward-backward splitting method
to solve the penalized least squares problem
\cite{Bayram_2016}.
In \cite{yukawa2025monotonelipschitzgradientdenoiserexplainability},
a solid mathematical framework has been established 
to solve optimization problems involving strongly 
and weakly convex functions with the proximal splitting methods, 
or even with the plug-and-play methods.
The framework here is based on an intrinsic connection between weak convexity 
of a function and Lipschitz continuity (and monotonicity) of the associated proximity operator.\footnote{
More specifically, it has been shown that, for a constant $\beta\in(0,1)$,
a given operator is the single-valued proximity operator of 
a proper lower-semicontinuous $(1-\beta)$-weakly-convex function
if and only if it is 
a monotone $\beta^{-1}$-Lipschitz-continuous gradient operator
(i.e., the gradient of $\beta^{-1}$-smooth convex function).}

Motivated by these insights,
a principled way of transforming discontinuous operators into 
continuous ones has been presented in \cite{Yukawa_2025},
where the resulting operator is actually 
the proximity operator of a weakly convex function.
We refer to this transforming technique as
{\rm the proximal inclusion and conversion}.
Applying it to the hard-shrinkage operator \cite{article},
for instance, yields the firm-shrinkage operator \cite{Gao},
which is the proximity operator of the MC penalty.

\subsection{Contributions}
\label{subsec:contribution}

The proximal inclusion and conversion framework was established in \cite{Yukawa_2025}.
In the present study, we apply this framework to obtain a continuous relaxation
of trimmed-$\ell_1$ shrinkage in arbitrary finite dimensions, referred to as
the extended trimmed-$\ell_1$ (exTrim-$\ell_1$) shrinkage.
The exTrim-$\ell_1$ shrinkage operator is the proximity operator
of a nonseparable penalty, and finding its closed-form expression is a challenging task.
The major contributions of this work are summarized below.

{\begin{enumerate}
\item[{(a)}] {\bf Efficient algorithm to compute the exTrim-$\ell_{1}$
	   shrinkage operator:}
We circumvent the above difficulty
by transforming the task into the problem of finding a certain vector
(see \eqref{eq:proximal_conversion_3}).
Based on this transformation, we develop
an efficient algorithm (Algorithms~\ref{alg:judge2} and~\ref{alg:prox}) that computes the exTrim-$\ell_{1}$ shrinkage operator
by a finite number of operations.

\item[{(b)}] {\bf Theoretical justification of the algorithm:}

We prove the correctness of Algorithms 
\ref{alg:judge2} and \ref{alg:prox}; i.e.,
Algorithm \ref{alg:judge2} produces the desired index set, and 
Algorithm \ref{alg:prox} yields the output of
the exTrim-$\ell_{1}$ shrinkage operator given an arbitrary input vector.
{Combined with the framework of
	     \cite{yukawa2025monotonelipschitzgradientdenoiserexplainability},
	     this ensures, under appropriate conditions, the convergence
	     of the entire optimization algorithm to a unique minimizer
	     of the cost function involving the exTrim-$\ell_1$
	     regularizer.}

\item[{(c)}] {\bf Practical advantages:}
{Simulations show the following advantages.
First, compared with trimmed-$\ell_1$ shrinkage, exTrim-$\ell_1$ shrinkage is relatively insensitive to the mismatch between the true sparsity level and its prescribed estimate (Remark \ref{remark:extrim_l1} and Section~\ref{subsubsec:impact_mismatch}), and it achieves high estimation accuracy with a sufficiently large scaling parameter, requiring no fine tuning (Remark \ref{remark:soft_decision} and Section~\ref{subsubsec:impact_w}); these properties show the benefits of the continuous relaxation.
Second, compared with the firm, SCAD, and soft shrinkage operators, its performance is robust to a mismatch between the noise level used for tuning the hyperparameters and the actual noise level when the sparsity level is correctly specified (Sections~\ref{sec:exp_2} and~\ref{sec:exp_3_performance}).}
In image denoising, exTrim-$\ell_{1}$ shrinkage preserves fine structures
such as edges, and 
it outperforms the other compared shrinkage operators
under imperfect hyperparameter tuning.

\end{enumerate}}

\noindent{\bf Note:}
The algorithm derivation (Section \ref{sec:alg}) and
its theoretical justification rely on the assumption that
the scaling parameter of the exTrim-$\ell_{1}$ penalty is sufficiently large (see Assumption \ref{asm:large-w} and Remark~\ref{rem:large_w_practical}),
which simplifies the discussions substantially and is supported by our simulation results
(Section \ref{sec:exp_1}).

The remainder of this article is organized as follows.
Section~\ref{sec:prelimi} presents preliminaries, including the proximal inclusion and conversion technique and the trimmed-$\ell_1$ penalty.
Section~\ref{sec:extrim} derives the exTrim-$\ell_1$ shrinkage operator and its basic properties.
Section~\ref{sec:alg} presents the algorithm to compute it and its theoretical justification, whose proofs are given in the appendices.
Section~\ref{sec:denoising} describes the application to image denoising, Section~\ref{sec:numerical} presents simulations, and Section~\ref{sec:conc} concludes the paper.

\section{Preliminaries}\label{sec:prelimi}
\subsection{Notation and Definitions}\label{subsec:notation}
Let $\mathbb{R}$, $\mathbb{R}_+$, $\mathbb{R}_{++}$, and
$\mathbb{N}$ denote the sets of real numbers, nonnegative real
numbers, strictly positive real numbers, 
and nonnegative integers, respectively.
We define
the monotone nonnegative cone
\cite{Boyd_Vandenberghe_2004}:
 $\mathbb{R}_{+\downarrow}^N \coloneqq \{\bm{x} \in \mathbb{R}^N
\mid x_1 \geq x_2 \geq \dots \geq x_N \geq 0\}$.
{For $\bm{x}\in\mathbb{R}^N$, we define
$|\bm{x}| \coloneqq [|x_1|, |x_2|, \dots, |x_N|]^\top \in \mathbb{R}_+^N$,
and denote by $|\bm{x}|_{[n]}$ the $n$th largest component of $|\bm{x}|$
and by $|\bm{x}|_{\downarrow} \coloneqq
[|\bm{x}|_{[1]}, \dots, |\bm{x}|_{[N]}]^\top \in \mathbb{R}_{+\downarrow}^N$
the vector obtained by sorting the components of $|\bm{x}|$ in descending
order.}
For an arbitrary  $N \in\mathbb{N}^*\coloneqq \mathbb{N} \setminus \{0\}$, define the inner product $\langle \cdot, \cdot \rangle : \mathbb{R}^N \times \mathbb{R}^N \to \mathbb{R} : (\bm{x}, \bm{y}) \mapsto \sum_{n=1}^N x_n y_n$, and its induced norm $\|\cdot\| : \mathbb{R}^N \to \mathbb{R}_+ : \bm{x} \mapsto \sqrt{\langle \bm{x}, \bm{x} \rangle}$.
Let $\bm{0}_N, \bm{1}_N \in \mathbb{R}^N$ denote the zero vector and the all-one vector of dimension $N$, respectively;
the subscript $N$ will be dropped when the dimension is clear from the context.

Let $\operatorname{sgn}\!:\! \mathbb{R}^N \!\rightarrow\!\{-1,1\}^N$ denote the componentwise signum function (with the additional convention that if $x_n=0,$ $[\operatorname{sgn}(\bm{x})]_n=1)$.
Let $\odot$ denote the componentwise (Hadamard) product.
For every finite set \(\mathcal{I}\), we let \(\lvert \mathcal{I}\rvert\) denote its cardinality, i.e., the number of elements in \(\mathcal{I}\).
For $i,j \in \Natural$ s.t. $i \leq j$, we define $\overline{i,j} \coloneqq \{i,i+1,\ldots,j\}$.
Given an index set $\mathcal{I} \subseteq \overline{1,N}$,
the subvector $\bm{x}_\mathcal{I}$ of a vector $\bm{x}$ of arbitrary dimension $N\in \mathbb{N}^*$
is defined as the vector consisting of the components of $\bm{x}$ indexed
by $\mathcal{I}$.
Likewise, given a subset $\mathcal{S} \subset \mathbb{R}^N$, we define $\mathcal{S}_\mathcal{I} \coloneqq \{\bm{x}_{\mathcal{I}}\in\mathbb{R}^{|\mathcal{I}|} \mid \bm{x} \in \mathcal{S}\}$.

Let $\mathrm{Id}$ denote the identity mapping on $\mathbb{R}^N$, and $\bm{I}$ the identity matrix.
{The main notation used in this paper is summarized in
Table~\ref{s:tab:notation} of Appendix~\ref{s:sec:overview}.}

\subsection{Properties of Functions}
A function $ f:  \mathbb{R}^N \rightarrow (-\infty, +\infty] \coloneqq \mathbb{R} \cup \{+\infty\} $ is proper if its domain is nonempty; \textit{i.e.}, $\text{dom}(f) \coloneqq \{ \bm{x} \in  \mathbb{R}^N \mid f(\bm{x}) < +\infty \} \neq \varnothing$. 
A function $ f:  \mathbb{R}^N \rightarrow (-\infty, +\infty] $ is lower semicontinuous (l.s.c.) if the level set $\text{lev}_{\leq \alpha}(f) \coloneqq \{ \bm{x} \in  \mathbb{R}^N \mid f(\bm{x}) \leq \alpha \}$ is closed for every $\alpha \in \mathbb{R}$.
A function $f: \mathbb{R}^N \rightarrow (-\infty, +\infty]$ is: $\nu$-strongly convex for $\nu \in \mathbb{R}_{++}$, if $f - (\nu/2) \|\cdot\|^2$ is convex; $\zeta$-weakly convex for $\zeta \in \mathbb{R}_{++}$, if $f + (\zeta/2) \|\cdot\|^2$ is convex.
It is straightforward to show that if a function $f$ is $\nu$-strongly convex (or $\zeta$-weakly convex), then for any $\alpha\in \mathbb{R}_{++}$, the function $\alpha f$ is $\alpha \nu$-strongly convex (or $\alpha\zeta$-weakly convex, respectively).
\subsection{Fenchel Conjugate}
Let $f:  \mathbb{R}^N \rightarrow (-\infty, +\infty]$. The Fenchel conjugate of $f$ is defined by
$f^* \colon  \mathbb{R}^N \rightarrow (-\infty, +\infty] \colon \bm{y} \mapsto \sup_{\bm{x} \in  \mathbb{R}^N} ( \langle \bm{x}, \bm{y} \rangle - f(\bm{x}) )$,
and the conjugate $f^{**} \coloneqq (f^*)^*$ of $f^*$ is called the biconjugate of $f$.
\subsection{Proximity Operator}
\label{subsec:prox}

The proximity operator of a proper function $ f:  \mathbb{R}^N
\rightarrow (-\infty, +\infty] $ of index $\gamma > 0$ is
defined as a set-valued operator:
\begin{align*}
\mathbf{Prox}_{\gamma f} \!:\!  \mathbb{R}^N \!\rightarrow\! 2^{ \mathbb{R}^N}\!:\!\bm{x}\! \mapsto\! \underset{\bm{y} \in  \mathbb{R}^N}{\operatorname{argmin}} \bigg( f(\bm{y}) + \frac{1}{2\gamma} \|\bm{x} - \bm{y}\|^2 \bigg). \label{eq:def_prox}
\end{align*}
When $ f + \frac{1}{2\gamma} \|\bm{x} - \cdot\|^2 $ has a unique
minimizer for every fixed $\bm{x} \in  \mathbb{R}^N$, 
$\mathbf{Prox}_{\gamma f}$
is single-valued, denoted specifically by
$\mathrm{s\text{-}Prox}_{\gamma f}$
to emphasize the single-valuedness;
$\mathrm{s\text{-}Prox}_{\gamma f}$ is single-valued
if $f+(\rho/2)\|\cdot\|^2$ is l.s.c.~convex for $\rho <1$.

{\begin{fac}
[{Proximal inclusion \cite{Yukawa_2025} for Euclidean case}]\label{fac:fact1}
Let $f: \mathbb{R}^N \to (-\infty, +\infty]$ be proper with $f + (1/2)
 \|\cdot\|^2$ possessing a continuous affine minorant.\footnote{
This condition is equivalent to properness of the conjugate function
$(f + (1/2) \|\cdot\|^2)^*$ (see \cite[Propositions 13.10, 13.12]{bauschke2017convex}).
}
Define the l.s.c.~1-weakly-convex envelope of $f$ by
$\tilde{f} := (f + (1/2)\|\cdot\|^2)^{**} - (1/2) \|\cdot\|^2,$
which coincides with the proximal hull \cite{BB12328282}.
Then, it holds that
$\mathbf{Prox}_{f}(\bm{x}) \subseteq \mathbf{Prox}_{\tilde{f}}(\bm{x})$
for every $\bm{x} \in \mathbb{R}^N$.
{
It is straightforward to verify the properness of $\tilde{f}$.
}
\end{fac}}

{\begin{fac}[{Proximal conversion \cite{Yukawa_2025} for Euclidean case}]\label{fact:proximal_conversion}
    Let $\phi\colon  \mathbb{R}^N \rightarrow (-\infty,+\infty]$ be a function such that $\phi + (1/2) \|\cdot\|^2\in\Gamma_{0}(\mathbb{R}^N)$. Then, the proximity operator of the $(\delta + 1)^{-1}$-weakly convex function $\phi / (\delta + 1)$ for $\delta \in \mathbb{R}_{++}$ can be expressed as
$\operatorname{s-Prox}_{\phi / (\delta + 1)} = \left[ \mathbf{Prox}_{\phi}^{-1} + \delta \mathrm{Id} \right]^{-1} \circ (\delta + 1) \mathrm{Id}.$
\end{fac}}
\subsection{Trimmed-$\ell_1$ Penalty}\label{subsec:trimmed_l1}

The trimmed-$\ell_1$ penalty
\cite{LuoWangZhang2015_DiffTwoNorms,bertsimas2017trimmedlassosparsityrobustness,Gotoh2018,yun2019trimming}
with the scaling parameter (weight) $w>0$
is defined by
\begin{equation}
\label{eq:trim}
  \Omega_{w,N_{\rm a}}(\bm{x}) \coloneqq w\displaystyle\sum_{n=N_{\rm a}+1}^{N}  |\bm x|_{[n]},~~~\bm{x} \in \mathbb{R}^N,
\end{equation}
where
$N_{\rm a}\in\overline{1,N-1}$ is the { prescribed sparsity level}.
While $\Omega_{1,N_{\rm a}}$ is usually called the trimmed-$\ell_1$ penalty,
the definition given in \eqref{eq:trim} facilitates the derivation of
the proposed shrinkage operator, as detailed in Remark~\ref{rem:w_mean} in Section~\ref{sec:2}.

The trimmed-$\ell_1$ penalty only penalizes the $N-N_{\rm a}$ inactive
components, thereby controlling  the number of active components directly.
This is in sharp contrast to the other penalties \cite{zhang,Selesnick,Fan2001,Berkessa2024,zhang2008multi},
where the sparsity level is typically controlled by tuning the
regularization parameter.
While the trimmed-$\ell_1$ shrinkage (the proximity operator of the trimmed-$\ell_1$ penalty)
requires careful tuning of $w$ to attain good performance,
our continuous relaxation of the trimmed-$\ell_1$ shrinkage works well
for a sufficiently large $w$, 
as will be corroborated in Section \ref{sec:exp_1}.
The trimmed-$\ell_1$ penalty yields an exact penalty in a certain sense
for the $\ell_0$ (cardinality-constrained) optimization
problem under certain conditions~\cite{Gotoh2018}.
A proximity operator of the \enquote{nonconvex} trimmed-$\ell_1$ penalty has been derived in \cite{LuoWangZhang2015_DiffTwoNorms,10448119}.
However, since the ordering of $|\bm{x}|$ is nonunique when ties occur,
the proximity operator can be set-valued.
The following lemma provides the set-valued proximity operator of the trimmed-$\ell_1$ penalty.
{\begin{LEM}[{Set-valued proximity operator of the trimmed-$\ell_1$ penalty}]\label{lem:trim_prox_set}
For every $ \bm{x} \in \mathbb{R}^N $, the proximity operator of the
trimmed-$\ell_1$ penalty is given by
\begin{equation}
\label{eq:ROWL_prox_pre}
  \begin{split}
  &\mathbf{Prox}_{\Omega_{w,N_{\rm a}}}(\bm{x})\\
  &\quad=\bigg\{\!\operatorname{sgn}(\bm{x}) \odot \left( \mathbf{\Pi}^{\top}_{\bm{x}} (|\bm{x}|_{\downarrow} - \bm{w})_{+} \right) \bigg| \mathbf{\Pi}_{\bm{x}} \in \mathcal{P}(|\bm{x}|) \!\bigg\}.
  \end{split}
\end{equation}
Here, $\mathcal{P}(|\bm{x}|)$ is the set of permutation matrices sorting $|\bm{x}|$ to $|\bm{x}|_{\downarrow}$,
\textit{i.e.}, $|\bm{x}|_{\downarrow} \!= \!\mathbf{\Pi}_{\bm{x}} |\bm{x}|,\quad  \forall \mathbf{\Pi}_{\bm{x}} \in \mathcal{P}(|\bm{x}|)$,
$(\cdot)_+ \!:\! \mathbb{R}^N \!\rightarrow \!\mathbb{R}_+^N \!:\! [x_1, x_2, \dots, x_N]^{\top}
\!\mapsto\! $$\big[ \max\{x_1, 0\},  \max\{x_2, 0\}, \cdots ,  \max \{x_N,
0\} \big]^\top$ denotes the componentwise ramp function, and
\begin{align} 
  \bm{w} \coloneqq \Big[ \bm{0}_{N_{\rm a}}^\top ~
 w\bm{1}_{N-N_{\rm a}}^\top \Big]^\top. \label{eq:w}
\end{align}
\end{LEM}}
{\begin{proof}\leavevmode\label{proof:trim_prox}
  The trimmed-$\ell_1$ penalty can be regarded as a special case of the reverse ordered weighted $\ell_1$ (ROWL) penalty \cite{10448119}.
  A selection of the proximity operator of the ROWL penalty is given in \cite{10448119} in the form of $\operatorname{sgn}(\bm{x}) \odot \left( \mathbf{\Pi}^{\top}_{\bm{x}} (|\bm{x}|_{\downarrow} - \bm{w})_{+} \right), \mathbf{\Pi}_{\bm{x}} \in \mathcal{P}(|\bm{x}|)$.\footnote{This form in \cite{10448119} holds for any $\bm{w}=[w_1,\ldots,w_N]^\top\in\mathbb{R}_+^N$ satisfying $0\le w_1\le\cdots\le w_N$.}
  When ties occur, the permutation matrix $\mathbf{\Pi}_{\bm{x}}$ is nonunique, and hence the proximity operator is generally the set-valued operator given in \eqref{eq:ROWL_prox_pre}.
\end{proof}}
The discontinuity of the proximity operator of trimmed-$\ell_1$ makes the output sensitive to small perturbations of the input and complicates the convergence analysis when the operator is used in splitting algorithms~\cite{Yukawa_2025}.
We thus present a continuous relaxation of
$\mathbf{Prox}_{\Omega_{w,N_{\rm a}}}$ in the following section.

\section{Extended Trimmed-$\ell_1$ Shrinkage}\label{sec:extrim}

We present the exTrim-$\ell_1$ shrinkage operator
which is a continuous relaxation of the trimmed-$\ell_1$ shrinkage.
A characterization of the exTrim-$\ell_1$ shrinkage operator
is also presented
in terms of the inverse image of the closed convex hull of the trimmed-$\ell_1$ shrinkage.
We then give a geometric interpretation of exTrim-$\ell_1$ shrinkage
with its important implication.

\subsection{Continuous Relaxation of Trimmed-$\ell_1$ Shrinkage}\label{sec:2}

{
Let us start by considering 
the ``set-valued'' proximity operator \cite[Lemma 2.9]{proximal_average}
\begin{equation}
\label{eq:proximal_inclusion}
\hspace*{-.5em}  \textsfnormal{R}(\bm{x}) \!\coloneqq \!
 \mathbf{Prox}_{\widetilde{\Omega}_{w,N_{\rm a}}} \!(\bm{x})
\!=\! \overline{\textrm{conv}} \, \mathbf{Prox}_{\Omega_{w,N_{\rm
 a}}}(\bm{x}),
\, \bm{x} \in \mathbb{R}^N,
\end{equation}
of the l.s.c.~1-weakly-convex envelope 
{ $\widetilde{\Omega}_{w,N_{\rm a}}$}
of
$\Omega_{w,N_{\rm a}}$
(see Fact \ref{fac:fact1}),
where
$\overline{\text{conv}}$ denotes the closed convex hull.
%
{
See \cite{suzuki2026icassp}
for a closed-form expression of $\widetilde{\Omega}_{w,N_{\rm a}}$,
where $\Omega_{w,N_{\rm a}}$ is treated as a special case of the ROWL penalty.}
Note here that the graph of $\textsfnormal{R}$ contains
that of $\mathbf{Prox}_{\Omega_{w,N_{\rm a}}}$ (and thus that of the
trimmed-$\ell_1$ shrinkage); this agrees with Fact~\ref{fac:fact1}.
}

{
Applying the proximal conversion (Fact~\ref{fact:proximal_conversion}) to $\textsfnormal{R}$
yields a continuous relaxation
of the trimmed-$\ell_1$ shrinkage:
\begin{equation}
 R_{\delta}\coloneqq
  \mathrm{s\text{-}Prox}_{\widetilde{\Omega}_{w,N_{\rm a}}/(\delta+1)}
= [ \textsfnormal{R}^{-1} + \delta
 \mathrm{Id}]^{-1} \circ (\delta +1)\mathrm{Id},
\label{eq:6_27_1}
\end{equation}
{ where $\delta\in\mathbb{R}_{++}$ is the relaxation parameter.
We refer to $R_{\delta}$} as the extended
trimmed-$\ell_1$ (exTrim-$\ell_1$) shrinkage.
{Closed-form expressions for the two inversions in
\eqref{eq:6_27_1} are, however, difficult to obtain in general.
To circumvent this difficulty, for a given input $\bm{x}\in\mathbb{R}^N$,
we express $R_{\delta}(\bm{x})$ in terms of the vector
$(1+\delta)\bm{x}-\delta R_{\delta}(\bm{x})$
{ 
(see Fig.~\ref{fig:ROWL6}), which can be obtained via an efficient
algorithm presented in the following section.
}
}

%

\begin{PROP}[{exTrim-$\ell_1$ shrinkage}]\label{PROP:new_1}
Given every $\delta\in \mathbb{R}_{++}$, 
the proximity operator $R_{\delta}\coloneqq
  \mathrm{s\text{-}Prox}_{\widetilde{\Omega}_{w,N_{\rm a}}/(\delta+1)}$ 
of the $(\delta+1)^{-1}$-weakly convex function
$\widetilde{\Omega}_{w,N_{\rm a}}/(\delta+1)$
is $(1+1/\delta)$-Lipschitz continuous, and 
it can be expressed by
\begin{equation}
     R_{\delta}(\bm{x})
    =\frac{\delta+1}{\delta}\bm{x}-\frac{1}{\delta}\bm{m}^* \in
 \textsfnormal{R}(\bm{m}^*),
\quad \bm{x}\in\mathbb{R}^N,
\label{eq:proximal_conversion_3}
\end{equation}
where 
\begin{align}
\label{eq:m_star}
    \bm{m}^*\coloneqq(\delta+1)\bm{x}-\delta R_{\delta}(\bm{x})\in \textsfnormal{R}^{-1}(R_{\delta}(\bm{x})).
\end{align}
%
%
\begin{proof}\leavevmode\label{proof:proximal_conversion}
Since $\widetilde{\Omega}_{w,N_{\rm a}}$ is 1-weakly convex (i.e., 
$\widetilde{\Omega}_{w,N_{\rm a}}+ (1/2){\|\cdot\|^2}$ is convex)
by Fact~\ref{fac:fact1},
$\widetilde{\Omega}_{w,N_{\rm a}}/(\delta+1)$ is
  $(\delta+1)^{-1}$-weakly convex.
The $(1+1/\delta)$-Lipschitz continuity of $R_\delta$ is verified by
\cite[Theorem~1]{yukawa2025monotonelipschitzgradientdenoiserexplainability}.
The identity in \eqref{eq:proximal_conversion_3} can be verified
by simple manipulations, and the inclusion is obtained
by rearranging 
$(R_{\delta}(\bm{x}) =)
((\delta+1)/\delta)\bm{x}-(1/\delta)\bm{m}^* 
= [ \textsfnormal{R}^{-1} + \delta
 \mathrm{Id}]^{-1} ((\delta +1)\bm{x})$,
which relies on \eqref{eq:6_27_1}.
\end{proof}
\end{PROP}}

{%
{
Let us give an overview for the computation of $\bm{m}^*$.
If $|\bm{x}|_{[N_{\rm a}]}$ and $|\bm{x}|_{[N_{\rm a}+1]}$ are well
separated, $\bm{m}^*$ can be computed trivially.
Otherwise, $|\bm{m}^*|_{[N_{\rm a}]}$ and $|\bm{m}^*|_{[N_{\rm a}+1]}$
coincide (see Section~\ref{subsec:geometric}).
In this case, 
the algorithm in Section~\ref{sec:alg} 
first identifies all components of $\bm{m}^*$ 
that share the same magnitude as $|\bm{m}^*|_{[N_{\rm a}]}$, and 
then computes the common magnitude in closed form and the
remaining components in a trivial way.
}
}%

{\begin{rem}[{Rationale for the inclusion of { the scaling parameter} $w$ in the definition}]
\label{rem:w_mean}
Typically, the regularization parameter scales penalty functions, and 
it is not a part of the penalty itself.
The trimmed-$\ell_1$ penalty $\Omega_{w,N_{\rm a}}$ given
 in \eqref{eq:trim}, however, 
includes { the scaling parameter} $w$ in its definition.
In fact, 
a scaled version $w\,\widetilde{\Omega}_{1,N_{\rm a}}$
of the envelope $\widetilde{\Omega}_{1,N_{\rm a}}$ of the unweighted one $\Omega_{1,N_{\rm a}}$
is $w$-weakly convex; i.e.,
the modulus of weak convexity depends on { $w$}.
In contrast, $\widetilde{\Omega}_{w,N_{\rm a}}$ is always $1$-weakly convex
for every $w>0$.

{ This normalization separates $w$}
from the modulus of weak convexity of the penalty function.
Consequently, $w$ exclusively determines the strength of the shrinkage,
whereas the modulus is fixed to unity.
This facilitates the analysis, bringing a significant practical advantage.
Indeed, the weak convexity level can be chosen independently of $w$,
and this makes it easier to check whether
the convergence condition of the employed proximal splitting algorithm
is satisfied.

\end{rem}}

\subsection{Property 1 of $R_{\delta}$: Order-Sign Preservation}\label{subsec:order_sign}
The operator $R_{\delta}$ preserves the signs of the vector components
as well as the order of the magnitudes, as shown below.

{\begin{LEM}[{Preservation of order and signs}]
\label{LEM:eROWL_order}
    For all $\bm{x} \in \mathbb{R}^N$ and $\mathbf{\Pi}_{\bm{x}} \in \mathcal{P}(|\bm{x}|)$, the following identity holds:
    \begin{align}\label{eq:eROWL_order}
        R_{\delta}(\bm{x}) =  \operatorname{sgn}(\bm{x}) \odot \left( \mathbf{\Pi}^\top_{\bm{x}} R_{\delta}(|\bm{x}|_{\downarrow}) \right).
    \end{align}
\begin{proof}
 See Appendix~\ref{s:sec:aux_lemmas}.
\end{proof}
\end{LEM}}
{
By Lemma~\ref{LEM:eROWL_order}, $R_\delta(\bm{x})$ is obtained from
$R_\delta(|\bm{x}|_\downarrow)$ by permuting its components and changing
their signs.
Hence, in what follows, we focus on $\bm{x}\in\mathbb{R}^N_{+\downarrow}$
without loss of generality when discussing the computation of
$R_\delta(\bm{x})$.
}

\subsection{Property of $R_{\delta}$: 
Geometric Interpretation}\label{subsec:geometric}

{

By definition~\eqref{eq:m_star}, $\bm{m}^*$ is the image of
$\bm{x}$ under the mapping $(\delta+1)\mathrm{Id}-\delta R_\delta$.
For a vector
$\bm{m}\in 
\operatorname{range}((\delta+1)\mathrm{Id}-\delta R_\delta)$,
we consider its preimage
\begin{equation}
  \mathcal{C}_{\bm{m}}\coloneqq
  \{\bm{x}\in\mathbb{R}^N\mid
  (\delta+1)\bm{x}-\delta R_{\delta}(\bm{x})=\bm{m}\},
\end{equation}
which is not necessarily a singleton, since this mapping is not
necessarily injective.
The following proposition shows that 
$\mathcal{C}_{\bm{m}}$ is a closed polytope.

{\begin{figure}[!t]
  \centering
  \subfloat[{small $\delta$}]{\includegraphics[width=0.7\columnwidth,clip,trim=0 0 0 0]{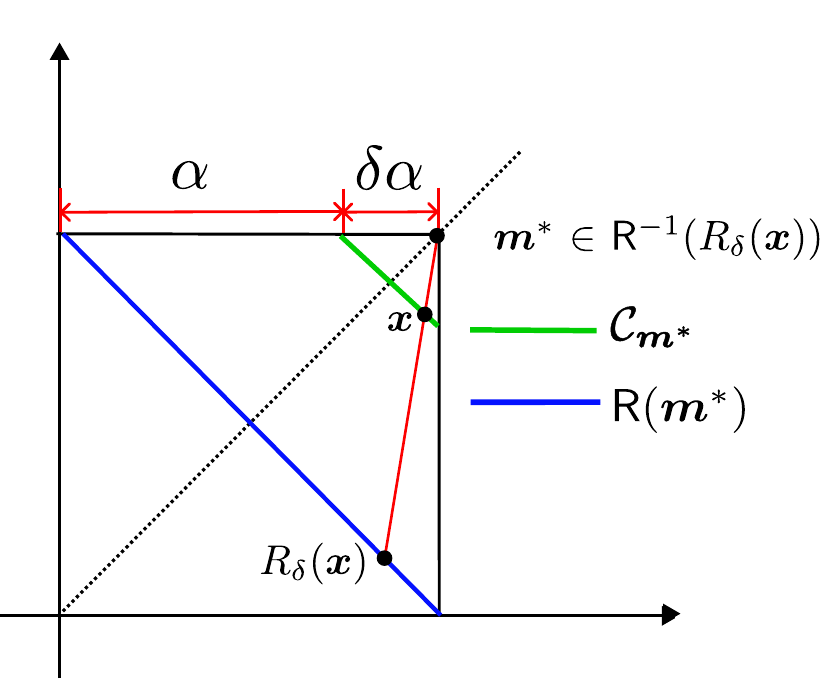}\label{fig:sub2}}\par\vspace{-0.3em}
  \subfloat[{large $\delta$}]{\includegraphics[width=0.7\columnwidth,clip,trim=0 0 0 0]{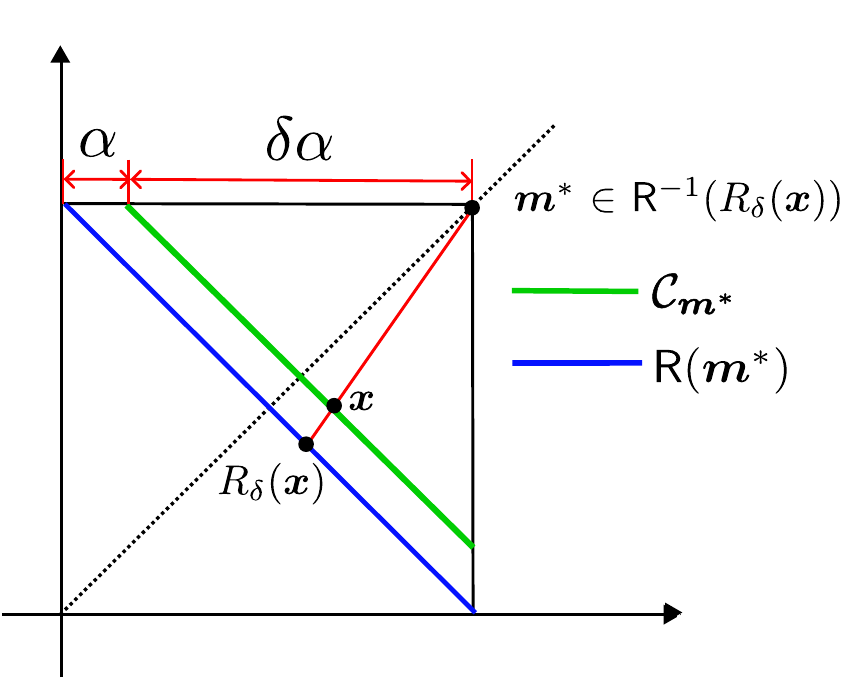}\label{fig:sub1}}
\caption{Effect of 
{ the relaxation parameter}
$\delta$ in exTrim-$\ell_1$ shrinkage:
(a) small $\delta$; (b) large $\delta$.
{Here, $\alpha \in \mathbb{R}_{++}$ denotes an arbitrary length.
The point $\bm m^*$ lies on the extension of the line segment from
$R_\delta(\bm x)$ through $\bm x$, satisfying
$\|\bm m^* - \bm x\| : \|\bm m^* - R_\delta(\bm x)\| = \delta : (1+\delta)$.
When $\bm x \in \mathcal{C}_{\bm m^*}$, {
$\bm m^*$ also} lies on the diagonal line, along which the two coordinates are equal.
In (a), shrinkage occurs mainly along a single coordinate axis, whereas
in (b), the two components are shrunk more evenly.}
}
 \label{fig:ROWL6}
\end{figure}}
\begin{PROP}[{Characterization of the preimage $\mathcal{C}_{\bm{m}}$}]
\label{PROP:im_chara}
For every $\bm{m}\in
\{
 (\delta+1)\bm{x}-\delta R_\delta(\bm{x})\mid
\bm{x}\in \mathbb{R}_{+\downarrow}^N\}
\subset \operatorname{range}((\delta+1)\mathrm{Id}-\delta R_\delta)$
and $\bm{w}$ given in \eqref{eq:w},
it holds that
\begin{align}
         &
 \mathcal{C}_{\bm{m}}
= \overline{{\rm conv}}\bigg\{ 
\bm{m} -\frac{\delta}{\delta+1} 
\min\{
\bm{m}, \mathbf{\Pi}_{\bm{m}}^{\top} \bm{w}\}  \bigg| \mathbf{\Pi}_{\bm{m}}\! \in \!\mathcal{P}(\bm{m}) \!\bigg\},
\label{eq:Cxim}
\end{align}
where $\min\{\cdot,\cdot\}$ is the componentwise minimum.
\begin{proof}\leavevmode\label{proof:geometric_characterization}
{
Since $\bm{m}\in\mathbb{R}^N_{+\downarrow}$ by
Lemma~\ref{s:lemma:m_monotone} in Appendix~\ref{s:sec:theo_ana},
}
\eqref{eq:ROWL_prox_pre} and \eqref{eq:proximal_inclusion} lead to
\begin{align}
\textsfnormal{R}(\bm{m})\!
= &~
 \overline{\text{conv}}\bigg\{\!\operatorname{sgn}(\bm{m}) \!\odot\! \left( \mathbf{\Pi}_{\bm{m}}^{\top} (|\bm{m}|_{\downarrow} \!-\! \bm{
  w})_{+} \!\right) \, \bigg|\, \mathbf{\Pi}_{\bm{m}}\! \in
 \!\mathcal{P}(|\bm{m}|) \!\bigg\}\nonumber\\
= &~
 \overline{\text{conv}}\bigg\{\mathbf{\Pi}_{\bm{m}}^{\top} (\bm{m} \!-\! \bm{
  w})_{+}  \, \bigg|\, \mathbf{\Pi}_{\bm{m}}\! \in \!\mathcal{P}(\bm{m}) \!\bigg\}\nonumber\\
= &~
 \overline{\text{conv}}\bigg\{ (\bm{m} - \mathbf{\Pi}_{\bm{m}}^{\top}\bm{w})_{+} \, \bigg|\, \mathbf{\Pi}_{\bm{m}}\! \in \!\mathcal{P}(\bm{m}) \!\bigg\}.
\label{eq:proximal_inclusion_ind}
\end{align}
Hence, by Proposition \ref{PROP:new_1}, it can be verified that, for $\bm{x}\in\mathbb{R}^N$,
\begin{align*}
    & \bm{x}\in  \mathcal{C}_{\bm{m}}
\Leftrightarrow
\frac{\delta+1}{\delta} \bm{x} - \frac{1}{\delta} \bm{m} \in
\textsfnormal{R}(\bm{m})  \\
    \Leftrightarrow &\bm{x} \in \frac{1}{\delta+1} \bm{m} 
    \! +\! \frac{\delta}{\delta+1} 
\overline{\text{conv}}\bigg\{ (\bm{m} - \mathbf{\Pi}_{\bm{m}}^{\top}\bm{w})_{+}  \, \bigg|\, \mathbf{\Pi}_{\bm{m}}\! \in \!\mathcal{P}(\bm{m}) \!\bigg\}
 \\
    \Leftrightarrow &\bm{x} \in 
\overline{\text{conv}}\bigg\{ 
\frac{1}{\delta+1} \bm{m} \!+\!
 \frac{\delta}{\delta+1} 
(\bm{m} - \mathbf{\Pi}_{\bm{m}}^{\top}\bm{w})_{+}  \, \bigg|\, \mathbf{\Pi}_{\bm{m}}\! \in \!\mathcal{P}(\bm{m}) \!\bigg\}
 \\
    \Leftrightarrow &\bm{x} \in 
\overline{\text{conv}}\bigg\{ 
\bm{m} -\frac{\delta}{\delta+1} 
\min\{
\bm{m}, \mathbf{\Pi}_{\bm{m}}^{\top}\bm{w} \}  \, \bigg|\,
 \mathbf{\Pi}_{\bm{m}} \! \in \!\mathcal{P}(\bm{m}) \!\bigg\}.
\end{align*}
\end{proof}
\end{PROP}}

{%
Recall from \eqref{eq:proximal_conversion_3} that
$R_\delta(\bm x)\in\textsfnormal{R}(\bm m^*)$.
In view of \eqref{eq:proximal_inclusion}, { the vector
$\mathbf{\Pi}_{\bm m^*}^\top\bm w$} depends on the choice of the sorting
permutation $\mathbf{\Pi}_{\bm m^*}\in\mathcal P(|\bm m^*|)$ only when the
boundary between the $N_{\rm a}$ unpenalized components and the penalized
ones is ambiguous, i.e., when
$|\bm m^*|_{[N_{\rm a}]} = |\bm m^*|_{[N_{\rm a}+1]}$.
In this case, two or more components of $\bm m^*$ share the magnitude
$|\bm m^*|_{[N_{\rm a}]}$, and we therefore collect them into a
single index set.
Such coupling among components stems from the ordering-based nature of the
trimmed-$\ell_1$ penalty and does not arise for separable penalties such as
SCAD and MC.
Define
\begin{equation}
  \mathcal{I}_{\bm{m}^*} \coloneqq
  \begin{cases}
    \bigl\{n\in\overline{1,N} : |\bm m^*|_{[n]}=|\bm m^*|_{[N_{\rm a}]}\bigr\}, \\
    \hspace*{4em}\qquad\text{if } |\bm m^*|_{[N_{\rm a}]} = |\bm m^*|_{[N_{\rm a}+1]},\\
    \varnothing, \quad \text{otherwise}.
  \end{cases}
\end{equation}
Letting 
\begin{equation}
 \mathcal{I}_{\mathrm{core}}\coloneqq \{N_{\rm a},N_{\rm a}+1\},
\end{equation}
we have $\mathcal{I}_{\bm{m}^*}\supseteq\mathcal{I}_{\mathrm{core}}$
whenever $\mathcal{I}_{\bm{m}^*}\neq\varnothing$ by definition.
}%

{%
 Focusing on the components in $\mathcal{I}_{\bm m^*}$,
Proposition~\ref{PROP:im_chara} characterizes the set
of input subvectors
whose corresponding components of $\bm{m}^*$ share a common magnitude. 
Since this set widens as 
$\delta$ increases, the proposition
explains the soft-decision behavior of $R_\delta$; see the
following remarks.}%

\begin{rem}[{Continuity permits a sufficiently large $w$}]
\label{remark:soft_decision}
{Figure~\ref{fig:ROWL6} illustrates
{
the behaviors of exTrim-$\ell_1$ shrinkage
in the two-dimensional case with $\mathcal{I}_{\bm m^*} = \{1,2\}$ 
using Propositions \ref{PROP:new_1} and \ref{PROP:im_chara}.
}
For a small { relaxation parameter}
 $\delta$ (Fig.~\ref{fig:ROWL6}(a)), the output is close to a
hard decision even in the ambiguous region, where the two components have
nearly equal magnitudes; hence, a slight perturbation that moves $\bm{x}$
across the diagonal dotted line may change the selected variable
\cite[Figure~9]{Yukawa_2025}.
For a large $\delta$ (Fig.~\ref{fig:ROWL6}(b)), in contrast, the components
in the ambiguous region are shrunk more evenly, yielding a soft decision.

{This soft decision stems from the continuity of exTrim-$\ell_1$ shrinkage,
owing to which important components are not strongly suppressed even for a
large { scaling parameter} $w$.
As will be discussed in Remark~\ref{rem:large_w_practical},
moreover, for a sufficiently large $w$, further increasing $w$ does not
change the output; the operator is then governed by 
{ the relaxation parameter} $\delta$, 
which controls both the degree of continuous
relaxation and the balance between the data-fidelity and regularization
terms.
Hence, near-optimal performance is achieved without fine-tuning $w$
(Section~\ref{subsubsec:impact_w}), and continuous relaxation also
stabilizes the iterations with such a $w$
(Section~\ref{sec:exp_3_convergence}).}}
\end{rem}

\begin{rem}[{Robustness to sparsity-level mismatch}]
\label{remark:extrim_l1}
{
Using the same geometric interpretation, we discuss a mismatch between the
true sparsity level and its estimate $N_{\mathrm a}$.
Suppose that both components are active and equally important, but
$N_{\mathrm a}=1$.
The discontinuous trimmed-$\ell_1$ shrinkage (corresponding to
$\delta \to 0$) then essentially eliminates one of them by a hard decision.
A small $w$ would prevent this, but at the cost of the ability to
discriminate between active and inactive components.

{
With a large $\delta$, exTrim-$\ell_1$ shrinkage resolves this dilemma
through its soft decision, which stems from its continuity
(Remark~\ref{remark:soft_decision}): components with close magnitudes are
shrunk nearly evenly and both remain active, whereas, if their magnitudes
are well separated, only the smaller one is shrunk to attain
$N_{\mathrm a}=1$.}

}
\end{rem}



{In summary, continuous relaxation reduces the sensitivity to
underestimation of the sparsity level even with a sufficiently large $w$,
and hence without careful tuning of $w$, as demonstrated by simulations in
Section~\ref{sec:exp_1}.}

\section{Algorithmic Computation of exTrim-$\ell_1$ Shrinkage}\label{sec:alg}

{We present our proposed algorithm to compute the exTrim-$\ell_1$ shrinkage operator,
together with the main theoretical results justifying each of its steps.
{Identifying $\mathcal I_{\bm m^*}$ (Algorithm~\ref{alg:judge2}) is
actually a key step to compute $R_{\delta}$.
Our derivation and analysis rely on the following
sufficiently-large-$w$ assumption, introduced informally in the previous
section, which significantly simplifies the discussion.
This assumption is also justified experimentally: a sufficiently large $w$
achieves near-optimal performance (Section~\ref{subsubsec:impact_w}).
Practical aspects of this assumption are discussed in
Remark~\ref{rem:large_w_practical} { (Section \ref{sec:denoising})}.
}}

{\begin{asm}[{Sufficiently large $w$}]\label{asm:large-w}
The scaling parameter $w>0$ is sufficiently large so that 
$w>|m_n^*|$ for all $n\in\overline{1,N}$ whenever necessary.
\end{asm}}

{By the definition of $\mathcal{I}_{\bm{m}^*}$, all components of
$\bm{m}^*_{\mathcal{I}_{\bm{m}^*}}$ share a common value, which we denote by
$m^*_{\mathcal{I}_{\bm{m}^*}}$ 
(see \eqref{eq:def_of_m_i} and \eqref{eq:m_asterisk_Im} 
below for its expression).
Proposition~\ref{PROP:im_chara} { under Assumption~\ref{asm:large-w}} then implies that all components of
$\bm{x}_{\mathcal{I}_{\bm{m}^*}}$ lie in
$[m^*_{\mathcal{I}_{\bm{m}^*}}/(\delta+1),\,
m^*_{\mathcal{I}_{\bm{m}^*}}]$.
This observation motivates the following condition, which is the key
ingredient of the algorithm in Section~\ref{sec:alg}.
}

{\begin{cond}
\label{cond:1}
    Let $\bm{x} \in \mathbb{R}^N_{+\downarrow}$ and fix $\delta \in \mathbb{R}_{++}$.
Then, a given index set 
\( \mathcal{I} \coloneqq \overline{p, q} \supseteq
  \mathcal{I}_\mathrm{core}\)
 is said to satisfy condition \( \sharp \) (given $\bm{x}$ and
 $\delta$) if 
the following two conditions are jointly satisfied:
    \begin{align}
        &(\sharp_1)\quad x_p \leq m_{\mathcal{I}},  \nonumber \\
        &(\sharp_2)\quad x_q \geq \frac{1}{\delta+1}m_{\mathcal{I}}, \nonumber
    \end{align}
    where 
    \begin{align} \label{eq:def_of_m_i}
        m_{\mathcal{I}} 
        &\coloneqq \frac{(\delta+1) \displaystyle\sum_{n\in \mathcal{I}} x_n}{|\mathcal{I}|(\delta+1) - \delta n_w(\mathcal{I})}.
    \end{align}
{Here, $n_w(\mathcal{I})$ is the number of $w$'s
in the subvector $\bm{w}_{\mathcal{I}}$.}
\end{cond}}

{{Since $\bm{x}$ is sorted in descending order,
 condition~$\sharp$ means that all components of $\bm{x}_{\mathcal{I}}$
 lie in $[m_{\mathcal{I}}/(\delta+1),\, m_{\mathcal{I}}]$.
The following theorem shows that checking condition~$\sharp$ for
$\mathcal{I}_{\mathrm{core}}$ determines whether $\mathcal{I}_{\bm{m}^*}$ is
nonempty.

}}

{\begin{thm}[Determining whether $|\bm m^*|_{[N_{\rm a}]}=|\bm m^*|_{[N_{\rm a}+1]}$
via condition~$\sharp$ for $\mathcal{I}_{\mathrm{core}}$]
\label{thm:condition_sharp}
Let $\bm{x} \in \mathbb{R}^N_{+\downarrow}$ and fix $\delta \in \mathbb{R}_{++}$.
Assume that Assumption~\ref{asm:large-w} is satisfied.
Then, the following statements are equivalent.
{\begin{enumerate}
\item[{(i)}] $ \mathcal{I}_{\bm{m}^*}\neq \varnothing$.
\item[{(ii)}] $ \mathcal{I}_{\bm{m}^*}\supseteq \mathcal{I}_{\mathrm{core}}$.
\item[{(iii)}] $m^*_{N_{\rm a}}=m^*_{N_{\rm a}+1}$.
\item[{(iv)}] $\mathcal{I}_{\mathrm{core}}$ satisfies condition $\sharp$.
{
\item[{(v)}] $x_{N_{\rm a}}\leq(\delta+1)x_{N_{\rm a}+1}$; intuitively,
	     (because $x_{N_{\rm a}+1}\leq x_{N_{\rm a}}$)
this means that $x_{N_{\rm a}}$ and $x_{N_{\rm a}+1}$ are close.}

\end{enumerate}}
\end{thm}}

{%
\begin{proof}[Proof sketch]
The equivalence  (i) $\Leftrightarrow$ (ii) $\Leftrightarrow$ (iii) follows from the definition of
$\mathcal{I}_{\bm{m}^*}$ (see Section~\ref{subsec:geometric}) and the fact
that $\bm{m}^*$ is sorted in descending order
(Lemma~\ref{s:lemma:m_monotone} in Appendix~\ref{s:sec:theo_ana}).
{
The equivalence (iv) $\Leftrightarrow$ (v) is straightforward.
}
For (iii)$\Rightarrow$(iv), the key idea is that $\mathcal{I}_{\mathrm{core}}$
inherits condition~$\sharp$ from $\mathcal{I}_{\bm{m}^*}$.
Indeed, $\mathcal{I}_{\bm{m}^*}$ satisfies condition~$\sharp$ by
{Proposition~\ref{s:PROP:PROP_condition}}, 
and one of its end indices can
always be removed while preserving condition~$\sharp$
(Lemma~\ref{s:lemma:1}).
{Since any set satisfying condition~$\sharp$ contains
$\mathcal{I}_{\mathrm{core}}$ by definition, repeating this removal
eventually yields $\mathcal{I}_{\mathrm{core}}$, which therefore satisfies
condition~$\sharp$.
For (iv)$\Rightarrow$(i), we prove the contrapositive.
If $\mathcal{I}_{\bm{m}^*}=\varnothing$, then
$m^*_{N_{\rm a}}=x_{N_{\rm a}}$ and
$m^*_{N_{\rm a}+1}=(\delta+1)x_{N_{\rm a}+1}$
(Proposition~\ref{s:PROP:independ}), and
$m^*_{N_{\rm a}}>m^*_{N_{\rm a}+1}$.
Hence, $x_{N_{\rm a}}>(\delta+1)x_{N_{\rm a}+1}$, which violates
{ (v) ($\Leftrightarrow$ (iv))}.
A formal proof is given in Appendix~\ref{s:subsec:core_cond}.}
\end{proof}
}%


{
If $\mathcal{I}_{\mathrm{core}}$ satisfies condition~$\sharp$,
Algorithm~\ref{alg:judge2} enlarges $\mathcal{I}_{\mathrm{core}}$ one index
at a time while preserving condition~$\sharp$.
The following theorem guarantees that the resulting set coincides with
$\mathcal{I}_{\bm{m}^*}$.}

{\begin{thm}[{Justification of Algorithm~\ref{alg:judge2}}]\label{thm:im}
Let $\bm{x} \in \mathbb{R}^N_{+\downarrow}$ and fix $\delta \in \mathbb{R}_{++}$.
Assume that (i) Assumption~\ref{asm:large-w} is satisfied
and (ii) $\mathcal{I}_{\mathrm{core}}$ satisfies condition~$\sharp$.
    Then, Algorithm~\ref{alg:judge2} produces $\mathcal{I}_{\bm{m}^*}$.
\end{thm}}

{%
\begin{proof}[Proof sketch]
Algorithm~\ref{alg:judge2} reverses the reduction used in the proof of
Theorem~\ref{thm:condition_sharp}: starting from $\mathcal{I}_{\mathrm{core}}$,
it adds one index at a time while preserving condition~$\sharp$.
{This process terminates exactly at $\mathcal{I}_{\bm{m}^*}$ for two
 reasons.}
First, as long as the current set is a proper subset of
$\mathcal{I}_{\bm{m}^*}$, it can be enlarged while preserving
condition~$\sharp$ (Lemma~\ref{s:lemma:superset} in 
Appendix~\ref{s:subsec:find_ind}).
Second, the current set never grows beyond $\mathcal{I}_{\bm{m}^*}$
(Lemma~\ref{s:lemma:ensure_reaching_locally_maximal_set}).
Indeed, $\mathcal{I}_{\bm{m}^*}$ satisfies condition~$\sharp$ but cannot be
enlarged while preserving it (Proposition~\ref{s:PROP:PROP_condition} and
Lemma~\ref{s:lemma:maximality}).
{If the current set satisfied condition~$\sharp$ but contained an index
outside $\mathcal{I}_{\bm{m}^*}$, its union with $\mathcal{I}_{\bm{m}^*}$
would also satisfy condition~$\sharp$ (Lemma~\ref{s:lemma:union}),
contradicting { the} maximality.}
A formal proof is given in Appendix~\ref{s:subsec:find_ind}.
\end{proof}
}%

Once $\mathcal{I}_{\bm{m}^*}$ is obtained by Algorithm~\ref{alg:judge2},
the vector $\bm{m}^*$ can be computed as follows.
The subvector for the index set $\mathcal{I}_{\bm{m}^*}$ (if nonempty) is given by
\begin{equation}
 \bm{m}^*_{\mathcal{I}_{\bm{m}^*}} \eqqcolon m^*_{\mathcal{I}_{\bm{m}^*}}\bm{1} = m_{\mathcal{I}_{\bm{m}^*}}\bm{1},
\label{eq:m_asterisk_Im}
\end{equation}
where $m_{\mathcal{I}_{\bm{m}^*}}$ is given by \eqref{eq:def_of_m_i}
with $\mathcal{I}\coloneqq \mathcal{I}_{\bm{m}^*}$.
The remaining components 
$m_n^*$, 
$n\in\overline{1,N}\setminus \mathcal{I}_{\bm{m}^*}$, 
are given by
      \begin{equation}
m^*_n = 
\begin{cases}
x_n,            & \text{if } n\leq N_{\rm a},\\
(\delta+1)x_n,  & \text{if } n\geq N_{\rm a}+1.
\end{cases}
\label{eq:m_asterisk_notIm}
\end{equation}
The whole process of computing
the exTrim-$\ell_1$ shrinkage operator $R_{\delta}$
is summarized in 
Algorithm~\ref{alg:prox}, which is justified by the following theorem.

{\begin{thm}[{Justification of Algorithm~\ref{alg:prox}}]
\label{thm:main}
Assume that Assumption~\ref{asm:large-w} is satisfied.
Then, for every $\bm{x}\in\mathbb{R}^N$
and $\delta\in\mathbb{R}_{++}$, Algorithm~\ref{alg:prox}
generates $R_{\delta}(\bm{x})$.
\end{thm}}

{%
\begin{proof}[Proof sketch]
By Lemma~\ref{LEM:eROWL_order}, $R_\delta(\bm{x})$ is obtained from
$R_\delta(|\bm{x}|_{\downarrow})$ by permuting its components and
changing their signs, and hence it suffices to consider
$\bm{x}\in\mathbb{R}^N_{+\downarrow}$.
For such $\bm{x}$, whether $\mathcal{I}_{\bm{m}^*}$ is empty can be
determined by checking condition~$\sharp$ for $\mathcal{I}_{\mathrm{core}}$
(Theorem~\ref{thm:condition_sharp}); if it is nonempty,
Algorithm~\ref{alg:judge2} yields $\mathcal{I}_{\bm{m}^*}$
(Theorem~\ref{thm:im}).
Once $\mathcal{I}_{\bm{m}^*}$ is available, $\bm{m}^*$ is obtained in closed
form: the components in $\mathcal{I}_{\bm{m}^*}$ share the common value
$m_{\mathcal{I}_{\bm{m}^*}}$ in \eqref{eq:m_asterisk_Im}
(Proposition~\ref{s:PROP:prop1} in Appendix~\ref{s:sec:theo_ana}), and
the remaining components are given componentwise by
\eqref{eq:m_asterisk_notIm}, since their weights are uniquely determined as
either $0$ or $w$ under Assumption~\ref{asm:large-w}
(Proposition~\ref{s:PROP:independ}).
Finally, $R_\delta(\bm{x})$ is obtained from $\bm{m}^*$ by
\eqref{eq:proximal_conversion_3}.
A formal proof is given in Appendix~\ref{s:subsec:proof_theorem3}.
\end{proof}
}%

{An illustrative example of Algorithm~\ref{alg:judge2} and a numerical validation of Algorithms~\ref{alg:judge2} and~\ref{alg:prox} are given in Appendix~\ref{s:sec:example_validation}.}

{\begin{algorithm}[t]
  \caption{Compute $\mathcal{I}_{\bm{m}^*}$}
  \label{alg:judge2}
  {\begin{algorithmic}
    \REQUIRE $\bm{x}\in \mathbb{R}^N_{+\downarrow}$, $N_{\rm a}\in\overline{1,N-1}$, $\delta\in\mathbb{R}_{++}$
    \STATE $\mathcal{I} \leftarrow \{N_{\rm a},N_{\rm a}+1\}$
    \REPEAT
  \IF{{$\min\mathcal{I}>1$ \textbf{and}}\newline\hspace*{\algorithmicindent}$\mathcal{I}\cup\{\min\mathcal{I}-1\}$ satisfies condition $\sharp$}
    \STATE $\mathcal{I} \gets \mathcal{I}\cup\{\min\mathcal{I}-1\}$
  \ENDIF
  \IF{{$\max\mathcal{I}<N$ \textbf{and}}\newline\hspace*{\algorithmicindent}$\mathcal{I}\cup\{\max\mathcal{I}+1\}$ satisfies condition $\sharp$}
    \STATE $\mathcal{I}\gets \mathcal{I}\cup\{\max\mathcal{I}+1\}$
  \ENDIF
\UNTIL{$\mathcal{I}$ is unchanged}
    \ENSURE $\mathcal{I}_{\bm{m}^*}\coloneqq\mathcal{I}$
\end{algorithmic}}
\end{algorithm}}
{\begin{algorithm}[t]
\caption{Compute $R_{\delta}(\bm{x})$}\label{alg:prox}
{\begin{algorithmic}
  \REQUIRE $\bm{x}\in \mathbb{R}^N$, $N_{\rm a}\in\overline{1,N-1}$, $\delta\in\mathbb{R}_{++}$
  \STATE Sort the components of $\bm{x}$ in descending order of absolute value (with ties broken by an arbitrary fixed rule) to obtain $|\bm{x}|_{\downarrow}=\mathbf{\Pi}_{\bm{x}}|\bm{x}|$.
  \STATE Store the corresponding permutation matrix $\mathbf{\Pi}_{\bm{x}}$ and the vector of original signs $\operatorname{sgn}(\bm{x})$.
  \IF{ $\mathcal{I}_{\mathrm{core}}$ satisfies condition~$\sharp$ for $|\bm{x}|_{\downarrow}$}
    \STATE Run Algorithm~\ref{alg:judge2} with input $|\bm{x}|_{\downarrow}$
and produce $\mathcal{I}_{\bm{m}^*}$.
  \ELSE
    \STATE $\mathcal{I}_{\bm{m}^*}\coloneqq\varnothing$.
\ENDIF
  \STATE  Compute $\bm{m}^*$ for $|\bm{x}|_{\downarrow}$ by \eqref{eq:m_asterisk_Im} and \eqref{eq:m_asterisk_notIm}, where $x_n$ is replaced by the $n$th component of $|\bm{x}|_{\downarrow}$.
  \STATE Compute $ R_{\delta}\bigl(|\bm{x}|_{\downarrow}\bigr)$ by
substituting the $\bm{m}^*$ into \eqref{eq:proximal_conversion_3}.
  \STATE  Restore the original order by \eqref{eq:eROWL_order}.
\ENSURE $R_{\delta}(\bm{x})$
\end{algorithmic}}
\end{algorithm}}
The overall complexity of Algorithm \ref{alg:prox}
to compute the exTrim-$\ell_1$ shrinkage operator
is $\order{N\log N}$. 
This complexity is
dominated by the initial sorting of the input vector.
Algorithm \ref{alg:judge2} needs to compute
$\displaystyle\sum_{n \in \mathcal{I}} x_{n}$ 
to test whether $\mathcal{I}$ satisfies condition $\sharp$,
which takes $\order{1}$ time using the cumulative sum (prefix sum) precomputed in $\order{N}$ time~\cite{prefix_sum}.

\section{Application to Image Denoising}\label{sec:denoising}
We consider group exTrim-$\ell_1$ shrinkage for application to image denoising.
The image denoising task is cast as the following optimization problem:
\begin{equation}\label{eq:opt_problem}
    \min_{\bm{x}\in \mathbb{R}^{3P}} \frac{1}{2} \|\bm{f} - \bm{x}\|^2 + \eta\,\widetilde{\Omega}^{\mathcal{G}}_{w,N_{\rm a}}(\bm{Dx}),
\end{equation}
where \( \bm{f} \) is an RGB image with \( P \) pixels contaminated by
 noise, $\bm{D} \in \{0,-1,1\}^{6P \times 3P}$ is the first-order
 difference operator that captures the changes between neighboring
 pixels in both horizontal and vertical directions, $\eta>0$ is the
 regularization parameter,
and 
\begin{equation} \label{eq:g-eROWL}
    \widetilde{\Omega}^{\mathcal{G}}_{w,N_{\rm a}}(\bm{y}) \coloneqq \widetilde{\Omega}_{w,N_{\rm a}}(\left[\|\bm{y}_{\mathcal{G}_1}\|, \ldots, \|\bm{y}_{\mathcal{G}_G}\|\right]^{\top}),~ \bm{y}\in\mathbb{R}^{dG}
\end{equation}
is the group exTrim-$\ell_1$ regularizer.
Here, $\mathcal{G} \coloneqq \{ \mathcal{G}_1, \mathcal{G}_2, \cdots, \mathcal{G}_G\}$ is the set of group indices, and $\bm{y}_{\mathcal{G}_i}\in\mathbb{R}^d$ denotes the subvector of the $i$th group.
In \eqref{eq:opt_problem}, $\bm{D}\bm{x}\in\mathbb{R}^{6P}$ is divided into $G=P$ groups of size $d=6$, each consisting of the horizontal and vertical differences of the three color channels at a pixel.

{It can be verified that $\widetilde{\Omega}^{\mathcal{G}}_{w,N_{\rm
a}}$ is $1$-weakly convex due to the $1$-weak convexity of 
$\widetilde{\Omega}_{w,N_{\rm a}}$.
Thus, the proximity operator of 
the $1/(\delta+1)$-weakly convex function
$\widetilde{\Omega}^{\mathcal{G}}_{w,N_{\rm a}}/(\delta+1)$ is
single-valued (see Section \ref{subsec:prox}),
given in blockwise fashion by}
\begin{align}
    [\text{s-Prox}_{\widetilde{\Omega}_{w,N_{\rm a}}^{\mathcal{G}}/(\delta+1)}(\bm{y})]_{\mathcal{G}_i} = 
    \begin{cases}
    \bm{0} &  \text{if } \bm{y}_{\mathcal{G}_i} = \bm{0}, \\
        \dfrac{[R_{\delta}(\bm{s})]_i}{\|\bm{y}_{\mathcal{G}_i}\|} \bm{y}_{\mathcal{G}_i} & \text{otherwise},
    \end{cases}
\label{eq:group_prox}
\end{align}
where $\bm{s}\coloneqq \left[\|\bm{y}_{\mathcal{G}_1}\|,\cdots,\|\bm{y}_{\mathcal{G}_G}\|\right]^{\top}$.
{The derivation of \eqref{eq:group_prox}, which reduces the proximity operator to the exTrim-$\ell_1$ shrinkage $R_\delta(\bm{s})$ of the vector $\bm{s}$ of group norms, is given in Appendix~\ref{s:sec:group_prox}.}

Plugging group exTrim-$\ell_1$ shrinkage into the primal-dual splitting algorithm in \cite{yukawa2025monotonelipschitzgradientdenoiserexplainability} yields Algorithm~\ref{alg:image_denoising} for solving \eqref{eq:opt_problem}.

\begin{rem}[{Convergence of Algorithm~\ref{alg:image_denoising}}]
\label{rem:stepsize}
The convergence of Algorithm~\ref{alg:image_denoising} is guaranteed by applying the framework of {\em monotone Lipschitz-gradient denoiser} \cite[Theorem~3]{yukawa2025monotonelipschitzgradientdenoiserexplainability}.
{Since the function $(1/2)\|\bm{f} - \cdot\|^2$ is 1-strongly convex, it is also $\rho$-strongly convex for $\rho\in(0,1]$.
Let $\beta \coloneqq \delta/(1+\delta)\in(0,1)$, and let $\|\bm{D}\|$ denote the operator norm of $\bm{D}$.
Assume that the step sizes $\sigma$ and $\tau$ satisfy $\sigma <
  \rho\beta/\big(\|\bm{D}\|^2 (1 - \beta)\big)=\rho\delta/\|\bm{D}\|^2$
  and $\tau < 1/\big(\sigma \|\bm{D}\|^2 + 1/2\big)$.
Then, {for an arbitrary pair $(\bm{x}_0,\bm{u}_0)$ of initial primal and dual estimates},
{
the sequences $(\bm{x}_t)_{t\in\Natural}$ 
and $(\bm{u}_t)_{t\in\Natural}$ 
generated by Algorithm~\ref{alg:image_denoising} converge to the
  solution of \eqref{eq:opt_problem} 
and that of the dual problem, respectively, with
$\eta \coloneqq (\sigma+\rho/\|\bm{D}\|^2)/(\delta+1).$
It is then clear that 
$(\tilde{\bm{u}}_t)_{t\in\Natural}$, $(\bm{y}_t)_{t\in\Natural}$, 
$(\bm{s}_t)_{t\in\Natural}$, and
$(\bm{v}_t)_{t\in\Natural}$ also converge.
}
{%
It is worth emphasizing that the above step-size conditions play a role
beyond ensuring convergence: they guarantee the strong convexity of the
objective function of \eqref{eq:opt_problem}. As a result, the problem has
a unique minimizer, to which the sequence $(\bm{x}_t)_{t\in\Natural}$
converges regardless of the initial point.
}%
}%

\end{rem}

{The convergence argument in Remark \ref{rem:stepsize} 
concerns the outer loop of Algorithm~\ref{alg:image_denoising}; 
this relies on the correctness of the inner loops,
i.e., Algorithms~\ref{alg:judge2} and~\ref{alg:prox}.
Indeed, the correctness of Algorithms~\ref{alg:judge2}
 and~\ref{alg:prox} has been validated in 
Theorems~\ref{thm:im} and~\ref{thm:main}
under Assumption~\ref{asm:large-w}.}
{
A natural question is whether Assumption~\ref{asm:large-w} holds each
time Algorithm~\ref{alg:prox} is invoked in the loop of
Algorithm~\ref{alg:image_denoising}, i.e., whether a single
$w\in\mathbb{R}_{++}$ satisfies Assumption~\ref{asm:large-w} for all
$\bm{s}_t$ simultaneously.
Such a $w$ indeed exists, provided that $(\bm{s}_t)_{t=0}^{\infty}$ is
bounded, which follows from the convergence of
Algorithm~\ref{alg:image_denoising}.
To avoid circularity, the convergence must be established without
Assumption~\ref{asm:large-w}, on which the correctness of
Algorithm~\ref{alg:prox} relies.
The following proposition resolves this issue: the mapping computed by
Algorithm~\ref{alg:prox} is the proximity operator of a
$(\delta+1)^{-1}$-weakly convex function independent of $w$, which
justifies the convergence argument in Remark~\ref{rem:stepsize}.
}

{
\begin{PROP}[$w$-independence of Algorithm~\ref{alg:prox}]
\label{s:PROP:T_wfree}
Let $T_{\delta}\colon\mathbb{R}^N\to\mathbb{R}^N$ be the operator that maps
$\bm{x}\in\mathbb{R}^N$ to the output of Algorithm~\ref{alg:prox}
for every $\delta\in\mathbb{R}_{++}$.
Then, 
there exists a proper l.s.c.~$(\delta+1)^{-1}$-weakly convex function
$\varphi_\delta$ such that $T_{\delta}=\mathrm{s\text{-}Prox}_{\varphi_{\delta}}$, 
where $\varphi_{\delta}$ does not depend on $w$.
\begin{proof}
 See Appendix~\ref{s:proof_proposition_3}.
\end{proof}
\end{PROP}
}

{
\begin{rem}[Assumption~\ref{asm:large-w} in Algorithm~\ref{alg:image_denoising}]
\label{rem:large_w_practical}
Algorithms~\ref{alg:judge2} and~\ref{alg:prox} do not take $w$ as an input;
for each input $\bm{x}$, they compute
 $\mathrm{s\text{-}Prox}_{\widetilde{\Omega}_{w,N_{\rm
 a}}/(\delta+1)}(\bm{x})$, which is
common to all $w$ satisfying Assumption~\ref{asm:large-w}
(Theorem~\ref{thm:main}).
Hence, there is no need to choose $w$ in practice.

When Algorithm~\ref{alg:prox} is invoked repeatedly in
Algorithm~\ref{alg:image_denoising}, a single $w$ must satisfy
Assumption~\ref{asm:large-w} for all inputs $\bm{s}_t$, which holds if
$(\bm{s}_t)_{t\in\mathbb{N}}$ is bounded.
To show the boundedness without circularly invoking
Assumption~\ref{asm:large-w}, we use
Proposition~\ref{s:PROP:T_wfree}: the operator $T_\delta$ computed by
Algorithm~\ref{alg:prox} is the proximity operator of a
$1/(\delta+1)$-weakly convex function $\varphi_\delta$ independent of $w$.
Hence, under the conditions in Remark~\ref{rem:stepsize},
Algorithm~\ref{alg:image_denoising} converges, and thus
$(\bm{s}_t)_{t\in\mathbb{N}}$ is bounded{, i.e.,
$K\coloneqq\sup_{t\in\mathbb{N}}\|\bm{s}_t\|_1<+\infty$}.
{Consequently}, Assumption~\ref{asm:large-w} holds
{at every iteration} for every $w>{K}$, {and
by Theorem~\ref{thm:main}, $T_\delta(\bm{s}_t)$ coincides with 
$\mathrm{s\text{-}Prox}_{\widetilde{\Omega}_{w,N_{\rm
 a}}/(\delta+1)} (\bm{s}_t)$ for all $t$.
Thus, the iterates of Algorithm~\ref{alg:image_denoising} coincide with
those obtained with this $w$ and converge to the unique minimizer of
\eqref{eq:opt_problem} for this $w$; in particular, this minimizer is
common to all $w>K$.}


For a specific $w$, including one that violates
Assumption~\ref{asm:large-w}, see Appendix~\ref{s:sec:general_w}.
\end{rem}
}

\begin{algorithm}[t]
    \caption{Solver of (\ref{eq:opt_problem})}
    \label{alg:image_denoising}
    \begin{algorithmic}
        \REQUIRE  $N_{\rm a}\in\overline{1,P-1}$, $\delta,\sigma,\tau\in\mathbb{R}_{++}$, $\rho\in(0,1]$, $\bm{x}_0\in\mathbb{R}^{3P}$, $\bm{u}_0\in\mathbb{R}^{6P}$
        \FOR{$t = 0,1,2,\ldots$}
            \STATE $\bm{\tilde{u}}_{t+1} \!\coloneqq\! \bm{u}_{t} + \sigma \bm{D}\bm{x}_t$
{
  \STATE $\bm{y}_t:=\bigg(\sigma\!+\!\dfrac{\rho}{\norm{\bm{D}}^2}\!\bigg)^{-1}
 \bm{\tilde{u}}_{t+1}\!$
  \STATE Apply Algorithm \ref{alg:prox} to 
$\bm{s}_t\coloneqq \left[\|[\bm{y}_t]_{\mathcal{G}_1}\|,\cdots,\|[\bm{y}_t]_{\mathcal{G}_G}\|\right]^{\top}
$ and produce $R_{\delta}(\bm{s}_t)$
  \STATE {$\bm{v}_t:=\text{s-Prox}_{\widetilde{\Omega}_{w,N_{\rm
      a}}^{\mathcal{G}}/(\delta+1)}(\bm{y}_t)$
\hfill
 \eqref{eq:group_prox}
     with
$\bm{s}:= \bm{s}_t$}
}
   \STATE $\bm{u}_{t+1} \!\coloneqq\! \bm{\tilde{u}}_{t+1} \!-\!\sigma \bm{v}_t$
            \STATE $\bm{x}_{t+1} \!\coloneqq\! \bm{x}_{t} + \dfrac{\tau\rho}{\norm{\bm{D}}^2}\bm{D}^{\top}\!\bm{D} \bm{x}_{t} -\tau(\bm{x}_t-\!\bm{f}) -\tau\! \bm{D}^{\top}\!(2\bm{u}_{t+1}\!-\bm{u}_t)$
        \ENDFOR
        \ENSURE $\bm{x}_{t+1}$
    \end{algorithmic}
\end{algorithm}

\section{Simulation Studies}\label{sec:numerical}
We consider the simple linear system model
$\bm{y} = \bm{A}\bm{x}^\diamond + \bm{\epsilon}$
where $\bm{x}^\diamond\in\mathbb{R}^N$ is a sparse estimand, $\bm{A}\in\mathbb{R}^{M\times N}$ is a known matrix, and $\bm{\epsilon}\in\mathbb{R}^M$ is the noise vector.
{%
For the following comparisons, we use the soft shrinkage with threshold $\lambda>0$, the firm shrinkage~\cite{Gao} with thresholds $0<\lambda_1<\lambda_2$, which is the proximity operator of the MC penalty, and the SCAD shrinkage, i.e., the proximity operator of the SCAD penalty~\cite{Fan2001}, with parameters $\lambda>0$ and $a>2$. Their definitions are given in Appendix~\ref{s:sec:shrinkage_defs}.
These operators are chosen because, like exTrim-$\ell_1$, they can be employed within the same proximal splitting framework with a guarantee of convergence, which allows us to isolate the effect of the shrinkage operator.
Trimmed-$\ell_1$ shrinkage is included to examine the effect of the continuous relaxation.
Accordingly, the comparisons in this section are made among shrinkage operators.
}%
We first show the insensitivity of the proposed method 
to the hyperparameter choice in Sections~\ref{subsubsec:impact_w} and~\ref{subsubsec:impact_delta} {and its advantage over trimmed-$\ell_1$ shrinkage under the sparsity-level mismatch in Section~\ref{subsubsec:impact_mismatch}}.
We then show the efficacy of the proposed method
in the signal recovery task
using synthetic data in Section \ref{sec:exp_2}.
We finally demonstrate the advantage of the proposed method 
in application to image denoising in Section \ref{sec:exp_3}.

\subsection{Synthetic Data}\label{sec:exp_1}

We first describe the common setting of the experiments with synthetic data.
Unless otherwise stated,
$\bm{A}$ is i.i.d.\ standard Gaussian for
$M\coloneqq512$, 
$N\coloneqq128$, and 
$\bm{\epsilon}$ is i.i.d.~zero-mean Gaussian noise.
Each component of $\bm{x}^\diamond$ is generated as follows:
$x_n^{\diamond} =
\begin{cases}
z_n, & n \le k,\\
0, & n > k,
\end{cases}
~
z_n \sim \mathcal{N}(0,1),$
where, unless otherwise stated,
the sparsity level $k$ is chosen randomly from $\{9,10,11\}$ for each trial;
$\mathcal{N}(0,1)$ denotes the standard Gaussian distribution.

To assess sensitivity to the sparsity-level mismatch,
the parameter $N_{\mathrm a}$ of exTrim-$\ell_1$ and trimmed-$\ell_1$ shrinkage is fixed to $N_{\mathrm a}=10$
even when the true sparsity level $k$ is chosen randomly.
The proximal gradient iteration is used:
\begin{equation}\label{eq:pg_iteration}
    \bm{x}_{t+1} = T\bigl(\bm{x}_t - \mu\ \nabla f(\bm{x}_t )\bigr), t\in \mathbb{N},
\end{equation}
where 
$f\colon \mathbb{R}^N \rightarrow \mathbb{R}_{+}\colon \bm{x}\mapsto
(1/2)\|\bm{A}\bm{x}-\bm{y}\|^2$,
$\mu\in\mathbb{R}_{++}$ is the step size, and
$T$ is the shrinkage operator (soft, firm, SCAD, trimmed-$\ell_1$,
or exTrim-$\ell_1$).
The parameters $(\mu,\delta)$ are chosen to meet the convergence
condition given in 
\cite[Theorem~2]{yukawa2025monotonelipschitzgradientdenoiserexplainability}, i.e.,
$\delta = \gamma_\delta ((\kappa-\rho)/(2\rho))$ and
$\mu = \gamma_\mu ((1-\beta)/\rho) + (1-\gamma_\mu)((1+\beta)/\kappa)$,
where $\beta\coloneqq\delta/(\delta+1)$, $\rho = \lambda_{\min}(\bm{A}^\top\bm{A})$, 
$\kappa = \lambda_{\max}(\bm{A}^\top\bm{A})$, 
and $(\gamma_\delta,\gamma_\mu)=(1.01,0.5)$ (see~\cite{Yukawa_2025}).
{Since this condition requires the data-fidelity term to be strongly convex, the underdetermined case ($M<N$), as in compressed sensing, is left for future work.}
{For {firm and SCAD}, we set $\lambda_{1}\coloneqq(1-\beta)\lambda_{2}$ and $a\coloneqq1+1/(1-\beta)$, respectively, so that, like exTrim-$\ell_1$ shrinkage, they are $(1/\beta)$-Lipschitz continuous. Hence, the same $\mu$ satisfies the convergence condition in \cite[Theorem~2]{yukawa2025monotonelipschitzgradientdenoiserexplainability}.}
For exTrim-$\ell_1$ shrinkage, a sufficiently large $w$ is used (see Remark~\ref{rem:large_w_practical}), except in Section~\ref{subsubsec:impact_w}, where the effect of $w$ is examined. For the other algorithms, the remaining parameters are tuned by grid search.
For reference, the least-squares (LS) estimate is also shown.
System mismatch
$\|\bm{x}^{\diamond}-\bm{x}_t\|^2/\|\bm{x}^{\diamond}\|^2$
is used as a performance metric.
The results are averaged over $100,000$ independent trials.

\subsubsection{Impacts of the Scaling Parameter $w$}
\label{subsubsec:impact_w}

Figure \ref{fig:system_mismatch_w} illustrates the impacts
of the scaling parameter on the performance under
the signal-to-noise ratio (SNR) 20 dB.
{In this experiment, exTrim-$\ell_1$ shrinkage is computed by the extension of Algorithms~\ref{alg:judge2} and~\ref{alg:prox} in Appendix~\ref{s:sec:general_w}, which follows the same procedures and modifies only the formulas of $m_{\mathcal{I}}$, condition~$\sharp$, and $\bm{m}^*$.}
{\begin{figure}[t]
    \centering
    \includegraphics[width=0.3\textwidth]{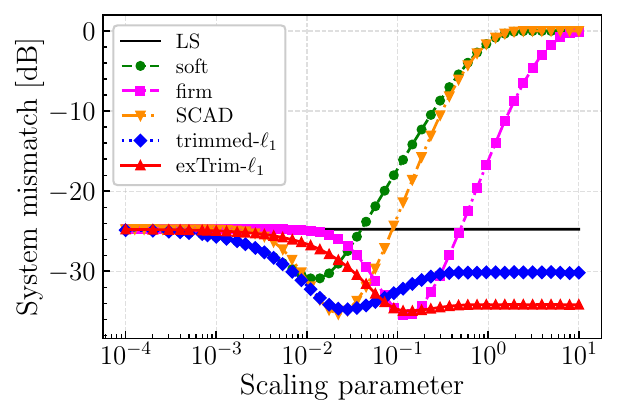}
    \caption{Comparisons with respect to sensitivity to the scaling parameter, i.e., $w$ for exTrim-$\ell_1$ and trimmed-$\ell_1$, $\lambda$ for soft and SCAD {shrinkage}, and $\lambda_2$ for firm shrinkage.}
    \label{fig:system_mismatch_w}
\end{figure}}

{\begin{figure}[t]
    \centering
    \includegraphics[width=0.3\textwidth]{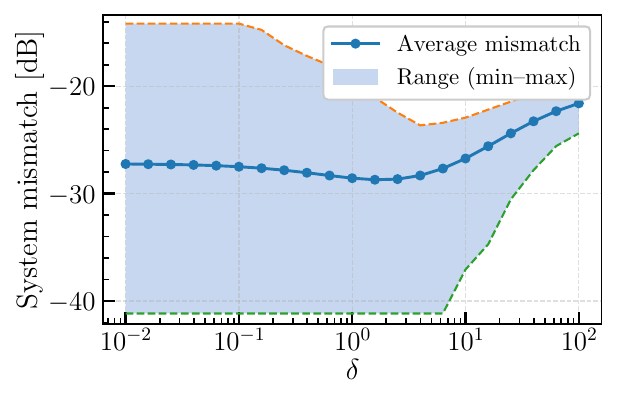}
    \caption{Impacts of the relaxation parameter $\delta$. 
The solid blue curve plots the mean values, and
the dashed orange (green) one plots the largest (smallest) values.}
    \label{fig:system_mismatch_delta}
\end{figure}}

exTrim-$\ell_{1}$ achieves consistently low mismatch
once $w$ exceeds a certain value; i.e., (nearly) best performance is attained with a sufficiently large $w$.
This indicates the advantage of exTrim-$\ell_{1}$
with respect to insensitivity to the choice of the parameter $w$.
It also supports the sufficiently-large-$w$ assumption (Assumption~\ref{asm:large-w}) adopted in Section~\ref{sec:alg} to simplify the discussions.

This advantage over trimmed-$\ell_1$ shrinkage stems from
the soft-decision behavior in the ambiguous region owing to the continuity
(see Remark \ref{remark:soft_decision}).
The performance of the trimmed-$\ell_{1}$ shrinkage (corresponding to $\delta\to 0$)
deteriorates for large $w$ due to its hard-decision nature.
Indeed, trimmed-$\ell_{1}$ exempts exactly the $N_{\mathrm a}$ largest
components from penalization and applies the full weight $w$ to the
others, so that underestimation of the sparsity level ($N_{\mathrm a}<k$) induces a bias
that grows as $w$ increases.
Finally, note that more careful tuning is required for
the soft, firm, and SCAD shrinkage operators.

\subsubsection{Impacts of the Relaxation Parameter $\delta$}
\label{subsubsec:impact_delta}

Figure~\ref{fig:system_mismatch_delta} depicts
the impact of $\delta$ which governs the modulus of continuity
(the Lipschitz constant $1+1/\delta$ of $R_{\delta}$, more specifically)
under SNR $20$ dB,
where we set $\bm{A}=\bm{I}$
so that $\delta$ can be set to an arbitrary positive constant
(see Section \ref{subsubsec:delta_selection}).
In the small $\delta$ regime, exTrim-$\ell_{1}$ behaves similarly
to  trimmed-$\ell_{1}$, 
discriminating active and inactive components in a hard-decision manner,
which may exclude truly active components
or include truly inactive ones under the mismatch between $N_{\mathrm a}$ and $k$.
In the middle $\delta$ regime,
the worst-case performance improves monotonically as $\delta$ increases
up to some point while keeping the mean-value performance nearly constant.
Finally, in the large $\delta$ regime, the performance becomes worse
monotonically as $\delta$ increases,
because unreasonably large $\delta$ would lose
the discriminability between the active and inactive components
(see Remark \ref{remark:soft_decision} for the small and large $\delta$ regimes).
To sum up, $\delta$ needs to be set to a moderate value
to balance the discriminability and the insensitivity to the mismatch.

\subsubsection{{Impacts of the Sparsity-Level Mismatch}}\label{subsubsec:impact_mismatch}

\begin{figure}[t]
    \centering
    \includegraphics[width=0.3\textwidth]{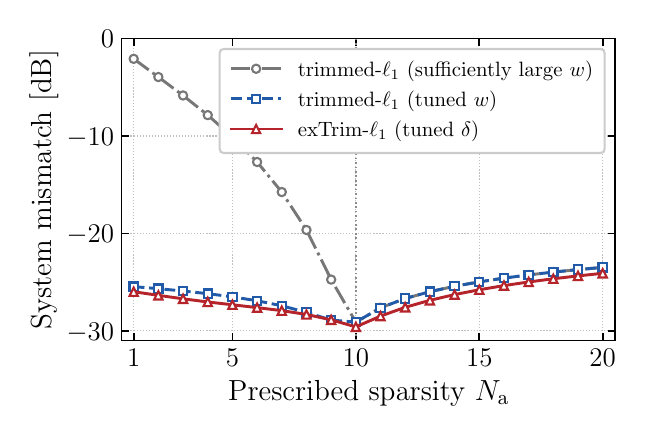}
    
    \caption{{Recovery performance under a mismatch between
 $N_{\mathrm a}$ and { $k:=10$, with $\bm A=\bm I$ and SNR $20$
 dB.} The { scaling parameter} $w$ for exTrim-$\ell_1$ is
 sufficiently large, and its $\delta$ is selected by grid search for
 each $N_{\mathrm a}$.}}
    \label{fig:performance_sparsity_mismatch}
\end{figure}

{%
We examine the recovery performance under a mismatch between the prescribed sparsity level $N_{\mathrm a}$ and the true sparsity level $k$.
We fix $k=10$ and vary $N_{\mathrm a}$ from $1$ to $20$ with $\bm A=\bm I$ at SNR $20$ dB.
For exTrim-$\ell_1$, a sufficiently large $w$ is used, and $\delta$ is selected for each $N_{\mathrm a}$ by grid search.

{Figure~\ref{fig:performance_sparsity_mismatch} shows the system
mismatch of exTrim-$\ell_1$, with $\delta$ selected for each $N_{\mathrm a}$,
and of trimmed-$\ell_1$, with $w$ either tuned for each $N_{\mathrm a}$ or
fixed to a sufficiently large value.
The latter degrades substantially when { $N_{\mathrm a}<k(=10)$}.
Although tuning $w$ largely mitigates this degradation, exTrim-$\ell_1$,
which uses a sufficiently large $w$ without tuning, outperforms tuned
trimmed-$\ell_1$ over a broad range of $N_{\mathrm a}$.
The selected $\delta$ varies little for $N_{\mathrm a}>k$ but increases as
$N_{\mathrm a}$ decreases below $k$ (Fig.~\ref{s:fig:selected_delta} in the
appendix), consistent with Remark~\ref{remark:extrim_l1}.}
These results indicate that continuous relaxation can alleviate the
effects of the mismatch between $N_{\mathrm a}$ and $k$.
}%

\subsubsection{Performance Comparisons}\label{sec:exp_2}

{\begin{figure}[t]
    \centering
    \subfloat[{$k$ randomly chosen from $\{9,10,11\}$.}]{\includegraphics[width=0.3\textwidth]{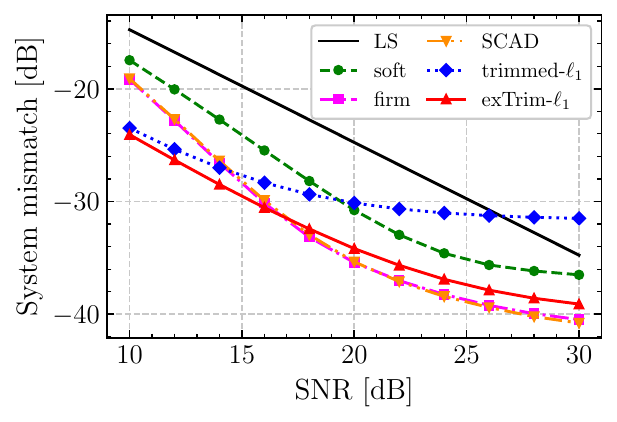}
        \label{fig:system_mismatch_snr_rand}}\hfill
    \subfloat[{{$k=10$.}}]{\includegraphics[width=0.3\textwidth]{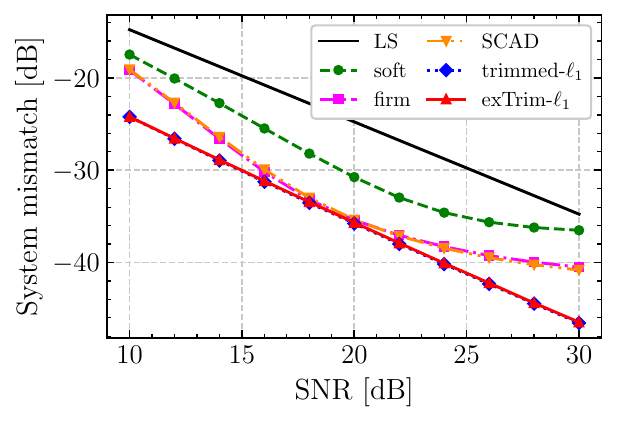}
        \label{fig:system_mismatch_snr_fixed}}
    \caption{Performance comparisons under different SNR conditions.}
    \label{fig:system_mismatch_snr}
\end{figure}}
{\begin{figure*}[t]
  \centering
  \subfloat[{}]{\includegraphics[width=0.30\textwidth]{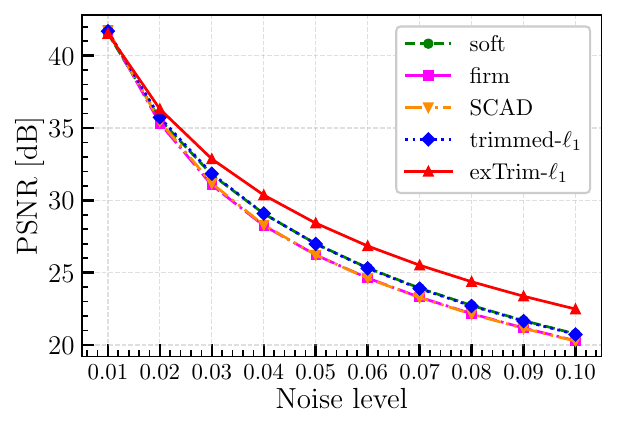}\label{fig:psnr_nl:min}}\hfill
  \subfloat[{}]{\includegraphics[width=0.30\textwidth]{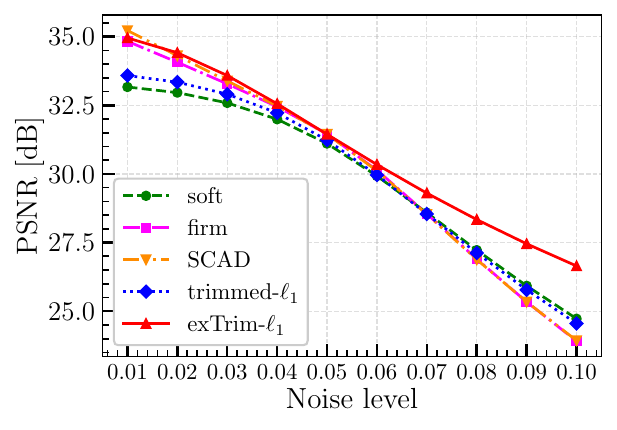}\label{fig:psnr_nl:med}}\hfill
  \subfloat[{}]{\includegraphics[width=0.30\textwidth]{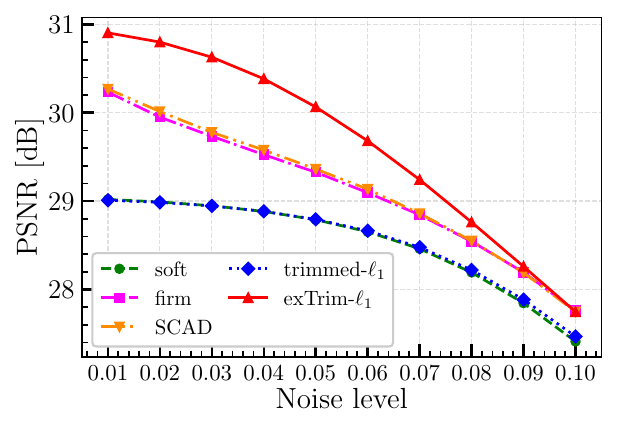}\label{fig:psnr_nl:max}}
  \caption{Sensitivity to  noise level deviations.
The hyperparameters are tuned for noise level (a) 0.01, (b) 0.05, and
 (c) 0.10.}
  \label{fig:psnr_nl}
\end{figure*}}
{\begin{figure}[!t]  \centering

  \subfloat[{ground truth}]{\includegraphics[width=0.44\linewidth]{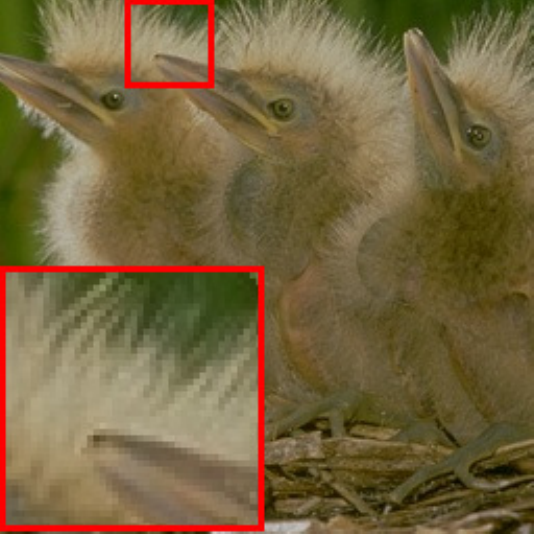}\label{fig:denoise_orig}}
  \hfill
  \subfloat[{noisy ($26.10$ dB)}]{\includegraphics[width=0.44\linewidth]{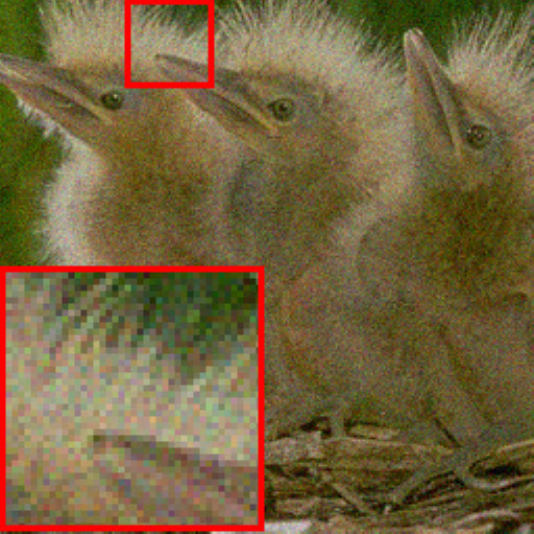}\label{fig:denoise_noisy}}

  \par\vspace{1ex}

  \subfloat[{soft ($28.71$ dB)}]{\includegraphics[width=0.44\linewidth]{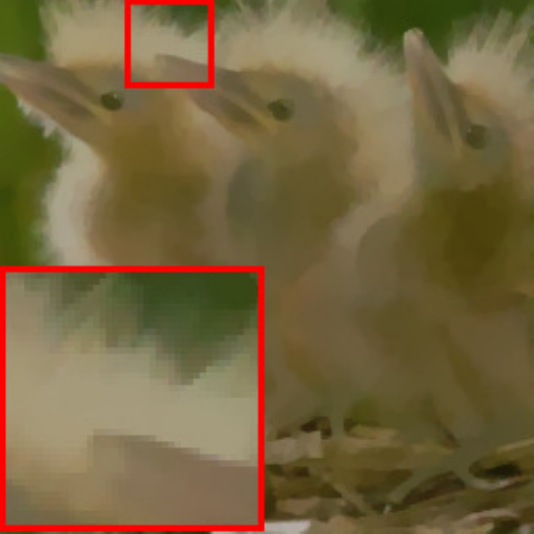}\label{fig:denoise_soft}}
  \hfill
  \subfloat[{firm ($29.80$ dB)}]{\includegraphics[width=0.44\linewidth]{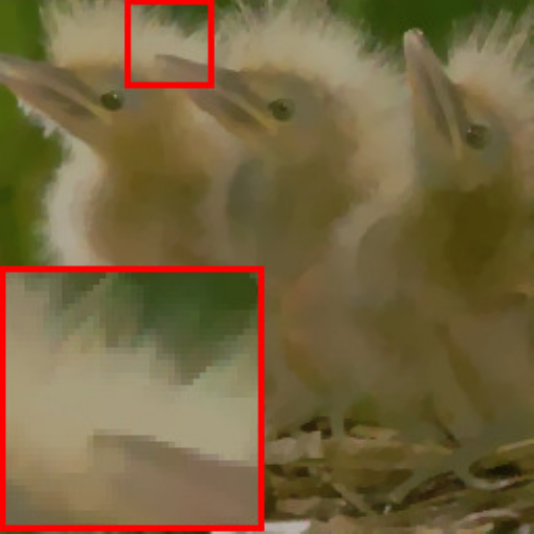}\label{fig:denoise_firm}}

  \par\vspace{1ex}

  \subfloat[{trimmed-$\ell_1$ ($28.95$ dB)}]{\includegraphics[width=0.44\linewidth]{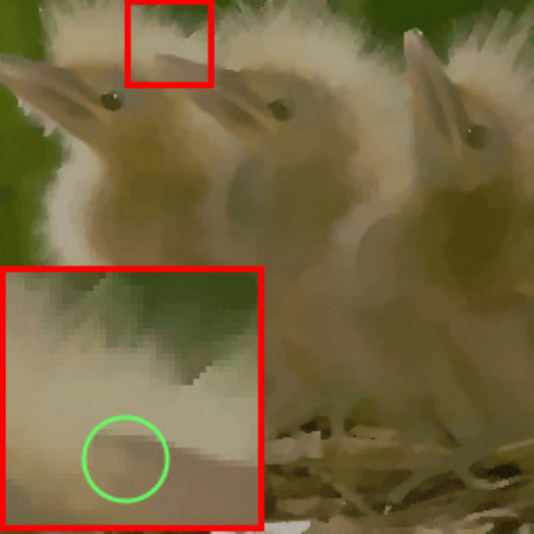}\label{fig:denoise_rowl}}
  \hfill
  \subfloat[{proposed ($30.59$  dB)}]{\includegraphics[width=0.44\linewidth]{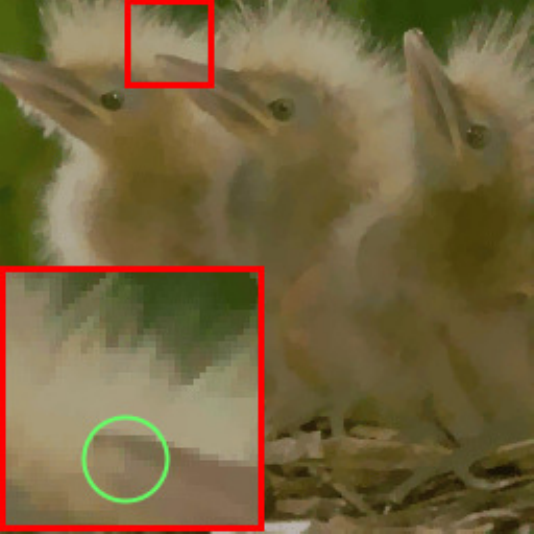}\label{fig:denoise_proposed}}

  \caption{Sample denoised images with PSNRs, where the hyperparameters are tuned for noise level $0.10$ while the actual noise level is $0.05$. The green circle marks the beak of the middle bird discussed in Section~\ref{sec:exp_3_performance}.}
  \label{fig:image_denoise_results}
\end{figure}}
\begin{figure*}[t]
    \centering
    \begin{minipage}{0.85\textwidth}
    \captionsetup[subfloat]{justification=centering}
    \subfloat[Original image]{\includegraphics[width=0.235\linewidth]{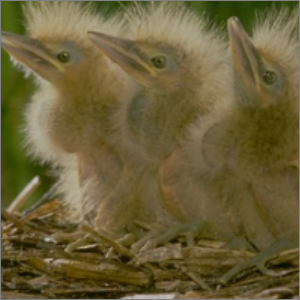}\label{fig:init_original}}\hfill
    \subfloat[exTrim-$\ell_1$\protect\\(sufficiently large $w$)]{\includegraphics[width=0.235\linewidth]{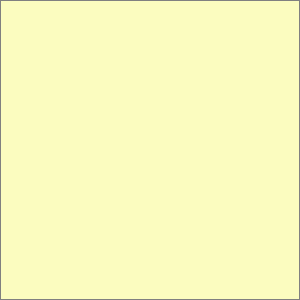}\label{fig:init_extrim}}\hfill
    \subfloat[Trimmed-$\ell_1$\protect\\(tuned $w$)]{\includegraphics[width=0.235\linewidth]{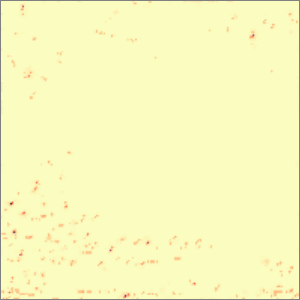}\label{fig:init_trimmed}}\hfill
    \subfloat[Trimmed-$\ell_1$\protect\\(sufficiently large $w$)]{\includegraphics[width=0.235\linewidth]{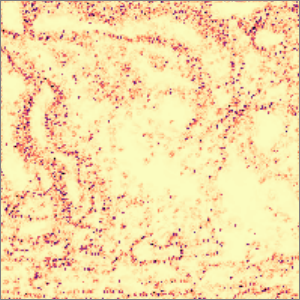}\label{fig:init_trimmed_large_w}}
    \par\vspace{0.5ex}
    \hspace*{0.25\linewidth}\includegraphics[width=0.72\linewidth]{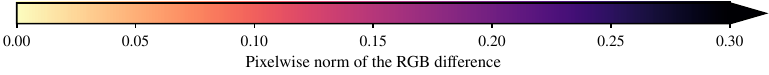}
    \end{minipage}
    
    \caption{{Sensitivity to initialization in image denoising. (a) Original image. (b)--(d) Pixelwise Euclidean norm of the RGB difference between the outputs initialized with the zero image and the observed image (noise level $0.05$), shown on a common color scale (values above 0.3 are saturated).}}
    \label{fig:image_initialization}
\end{figure*}
Figure \ref{fig:system_mismatch_snr} shows
the comparisons of the proposed exTrim-$\ell_1$ shrinkage
with the other shrinkage operators under different noise levels,
where the hyperparameters are tuned for SNR 20 dB and are then fixed for
all SNRs.
In addition to the random sparsity-level setting,
we also test the ``no mismatch'' case in which the sparsity level is fixed to
$k:=10~(=N_{\mathrm a})$.
In the former (random) case, 
exTrim-$\ell_1$ exhibits better performance than
trimmed-$\ell_1$, especially at high SNRs,
while the performance of exTrim-$\ell_{1}$ 
is nearly identical to that of trimmed-$\ell_1$
in the latter (fixed) case.
This indicates that exTrim-$\ell_1$ is relatively insensitive to the mismatch between the true sparsity level $k$ and its estimate $N_{\mathrm a}$ (see Remark~\ref{remark:extrim_l1}).

Although the hyperparameters are tuned for SNR 20 dB,
exTrim-$\ell_1$ and trimmed-$\ell_1$ preserve good performance
over all SNRs in Fig.~\ref{fig:system_mismatch_snr}(b){,
whereas the performance of {soft, firm, and SCAD} 
degrades relative to exTrim-$\ell_1$
as the SNR deviates from 20 dB.
This implies that, when the sparsity level is correctly specified, exTrim-$\ell_1$ (as well as trimmed-$\ell_1$) has
an advantage over {soft, firm, and SCAD} in that it does not require
hyperparameter tuning for each noise level.
Overall, these results show that exTrim-$\ell_1$ is relatively insensitive to uncertainty in the sparsity level while retaining robustness to SNR deviations.}

{
\subsubsection{Practical selection of $\delta$}
\label{subsubsec:delta_selection}

As discussed in Remark~\ref{remark:soft_decision}, a smaller $\delta$ yields
harder component selection and a larger $\delta$ softer selection; the
choice of $\delta$ thus depends on which is desired.
When $N_{\mathrm a}$ matches the true sparsity level $k$ and
the active and inactive components are well separated, ambiguity near the
selection boundary is unlikely, and a hard decision is appropriate;
a relatively small value, such as $\delta=1$, is then a practical starting
point.
Since the sparsity structure of the underlying signal does not change with
the noise level, this guideline is expected to hold across a wide range of
noise levels as long as the components remain well separated, 
which is {supported by} the simulation results in Section~\ref{sec:exp_2}.
When $N_{\mathrm a}<k$, in contrast, a larger $\delta$ is beneficial, as
the resulting soft decision avoids the hard exclusion of important
components (Remark~\ref{remark:extrim_l1}).
This is consistent with the selected values of $\delta$ in
Section~{\ref{subsubsec:impact_mismatch}}
{
(Fig.~\ref{s:fig:selected_delta} in the appendix);
$\delta$} increases as the underestimation becomes more
severe.

In both cases, the choice of $\delta$ is also constrained by the
convergence condition of the splitting algorithm.
For the proximal gradient method used in Section~\ref{sec:exp_1}, $\delta$
must satisfy $\delta>(\kappa-\rho)/(2\rho)$
\cite[Section V.B]{Yukawa_2025}.
(In the setting of Section \ref{subsubsec:impact_delta}
where $\bm{A}=\bm{I}$,
we have $\rho=\kappa= 1$ so that the above condition reduces to 
$\delta>0$.)
If this lower bound exceeds the value suggested above (e.g.,
$\delta=1$), $\delta$ should be set slightly above the bound.
For Algorithm~\ref{alg:image_denoising}, $\delta$ restricts the dual step
size $\sigma$ through $\sigma<\rho\delta/\|\bm D\|^2$
(Remark~\ref{rem:stepsize}).
A smaller $\delta$ thus requires a smaller $\sigma$ but allows a larger
primal step size $\tau$, since the upper bound $1/(\sigma\|\bm D\|^2+1/2)$
on $\tau$ increases as $\sigma$ decreases.
Because the convergence speed of primal--dual algorithms depends on the
balance between the primal and dual step sizes~\cite{goldstein2015adaptive},
the effect of $\delta$ on the convergence speed is difficult to
characterize; a quantitative analysis is beyond the scope of this paper.
}

\subsection{Real Data: Image Denoising}\label{sec:exp_3}

We study the performance of Algorithm \ref{alg:image_denoising} in
application to image denoising.
RGB patches of size  $256\times256$ extracted from source images are
normalized to $[0,1]$, corrupted by i.i.d.~zero-mean Gaussian noise, and then clipped to $[0,1]$; the standard deviation of the Gaussian noise (before clipping) will be referred to as
the noise level.
We primarily use the standard performance metric of 
peak signal-to-noise ratio (PSNR),
$10\log_{10}\bigl(3PL^2/\|\bm{x}^\diamond-\bm{x}_t\|^2\bigr)$,
where $L=1$ is the maximum pixel value, 
$P$ is the number of pixels, 
and $\bm{x}^\diamond$ is the true image.
{In Algorithm~\ref{alg:image_denoising}, we set $\rho\coloneqq0.9$, and the step sizes are set to $\sigma\coloneqq\rho\delta/(2\|\bm{D}\|^2)$ and $\tau\coloneqq0.9/(\sigma\|\bm{D}\|^2+1/2)$, which satisfy the conditions in Remark~\ref{rem:stepsize}.}
{The algorithm is initialized with $\bm{x}_0\coloneqq\bm{f}$ and $\bm{u}_0\coloneqq\sigma\bm{D}\bm{x}_0$.} As in Section~\ref{sec:exp_1}, a sufficiently large $w$ is used for exTrim-$\ell_1$ shrinkage.
Test images are taken from the BSDS dataset,\footnote{The dataset is available at
\url{https://www2.eecs.berkeley.edu/Research/Projects/CS/vision/bsds/}.} and their structures are measured by the $\ell_1$ total variation $\mathrm{TV}_1$, i.e., the sum of the absolute differences between horizontally and vertically adjacent pixels over all color channels (see Appendix~\ref{s:sec:na_property}).

\subsubsection{Sensitivity to Hyperparameter Choice
under Different Noise Levels}\label{sec:exp_3_performance}

We examine sensitivity to hyperparameter choices
under different noise levels.
We select the images in the following way: 
(i) sort all images in the dataset in ascending order with respect to TV$_1$,
(ii) divide the sorted images into three equal-sized parts, and 
(iii) randomly select ten images from each part
to yield a total of thirty test images.
The proposed method based on exTrim-$\ell_1$ 
is compared with methods obtained by replacing $R_\delta$ by each of the other shrinkage operators.

For every image and every method, the hyperparameters
are independently tuned by grid search for three noise levels:
(a) $0.01$, (b) $0.05$, and (c) $0.10$.
Here, the hyperparameters for
exTrim-$\ell_1$ shrinkage,
trimmed-$\ell_1$ shrinkage,
firm shrinkage,
{SCAD shrinkage,}
and soft shrinkage are
$(\delta,N_{\mathrm a})$,
$(w,N_{\mathrm a})$,
$(\lambda_1,\lambda_2)$,
{$(\lambda,a)$,} and
$\lambda$, respectively.
{For every method, the step size $\sigma$ is set to $\sigma\coloneqq\rho\beta/(2\|\bm{D}\|^2(1-\beta))$, where $\beta\coloneqq\delta/(\delta+1)$ for exTrim-$\ell_1$ shrinkage (as in Section~\ref{sec:exp_3}), $\beta\coloneqq1-\lambda_1/\lambda_2$ for firm shrinkage, {$\beta\coloneqq(a-2)/(a-1)$ for SCAD shrinkage,} and $\beta\coloneqq0.9$ for {soft and trimmed-$\ell_1$}; $\tau$ is set as in Section~\ref{sec:exp_3}.}
The hyperparameters tuned for each of the three noise levels (a)--(c)
are fixed for each individual image, and
 the performance is assessed
by sweeping the actual noise level from $0.01$ to $0.10$.
For each noise level, PSNRs are averaged over thirty trials per image
and then again averaged over the thirty images.

Figure~\ref{fig:psnr_nl} shows the PSNR for different noise levels under
the three tuning conditions described above.
{
Compared with the other methods, the proposed exTrim-$\ell_1$
alleviates the performance degradation caused by a mismatch between the
actual noise level and that assumed in hyperparameter tuning, achieving the
highest PSNR in almost all mismatched cases.
This demonstrates its higher robustness to such a mismatch.
}
{We mention that, although firm and SCAD shrinkage perform comparably to
exTrim-$\ell_1$ under perfect tuning, their performance degrades as the
actual noise level deviates from the assumed one, especially toward higher
noise levels, which is consistent with the results in
Section~\ref{sec:exp_2}.}

{
The higher robustness is mainly attributed to the continuity of
$R_\delta$, which makes the treatment of components near the selection
boundary change gradually, rather than abruptly, in response to
noise-induced perturbations in the observation
(Remark~\ref{remark:soft_decision}).
Trimmed-$\ell_1$ shrinkage, in contrast, can cause such abrupt changes
owing to its discontinuity, as mentioned already in Section~\ref{subsec:trimmed_l1}.
This is particularly {problematic} in image denoising, where 
the differences
between adjacent pixels are only weakly sparse: {their magnitudes decay
gradually without a clear gap, so that many components near the selection
boundary have similar magnitudes, making it ambiguous which of them should
be active.}
Moreover, exTrim-$\ell_1$ {``implicitly''} uses a
 sufficiently large $w$ without tuning
(Section~\ref{subsubsec:impact_w} and Remark~\ref{rem:large_w_practical}),
whereas the parameters of the other methods ($w$ for trimmed-$\ell_1$ and
the thresholds for soft, firm, and SCAD shrinkage) are tuned at a single
noise level, and their performance is sensitive to these parameters
(Fig.~\ref{fig:system_mismatch_w}).
}

Figure \ref{fig:image_denoise_results} shows
sample denoised images in the situation of hyperparameter mismatch,
where the hyperparameters are tuned for noise level $0.10$
while the actual noise level is $0.05$.
It can be seen that the proposed exTrim-$\ell_1$ preserves
the fine structures of the image better than the other methods.
To see this, let us compare trimmed-$\ell_1$ and exTrim-$\ell_1$.
Focusing on the beak of the middle bird (marked by the green circle),
for instance, exTrim-$\ell_1$ preserves the structure of the beak.
More specifically, the darker upper beak can be distinguished clearly
from the lower beak.
Aside from this difference,
exTrim-$\ell_1$ maintains the fine structures of the feathers better.
These results indicate that
the proposed exTrim-$\ell_1$ is advantageous
especially in practical situations
where accurate estimation of the noise level is often difficult.

\subsubsection{{Sensitivity to Initialization}}\label{sec:exp_3_convergence}

{%
We finally examine the sensitivity to initialization.
Under the step-size conditions discussed in Remark~\ref{rem:stepsize},
Algorithm~\ref{alg:image_denoising} employing exTrim-$\ell_1$ converges
to the unique minimizer of \eqref{eq:opt_problem} from any initial
point.
In contrast, the trimmed-$\ell_1$ penalty is not even weakly convex, and thus the primal-dual splitting method employing trimmed-$\ell_1$ shrinkage has no guarantee of convergence.
Figure~\ref{fig:image_initialization} compares the outputs obtained from two initial points.
Using the same observed image as in Fig.~\ref{fig:image_denoise_results} at noise level $0.05$, we initialize the estimate with either the zero image, $\bm{x}_0=\bm{0}$, or the observed image, $\bm{x}_0=\bm{f}$.
The parameters for each method are the same as those used in Fig.~\ref{fig:image_denoise_results}: exTrim-$\ell_1$ uses a sufficiently large $w$, whereas trimmed-$\ell_1$ uses the tuned value of $w$.
For trimmed-$\ell_1$, we additionally consider a sufficiently large $w$ while keeping the other parameters unchanged.
The number of iterations is fixed across all runs.

{For exTrim-$\ell_1$, the outputs obtained from different initializations
agree, which is consistent with the convergence to the unique minimizer
regardless of the initial point.
In contrast, trimmed-$\ell_1$ yields initialization-dependent outputs, and
its iterates do not converge (see Appendix~\ref{s:sec:convergence}).
These differences grow as $w$ increases and are particularly pronounced
near image edges.
These results illustrate the stabilizing effect of continuous relaxation
when a sufficiently large $w$ is used.
}}

\section{Conclusion}\label{sec:conc}

This paper studied the exTrim-$\ell_{1}$ shrinkage operator,
which is a continuous relaxation of the discontinuous trimmed-$\ell_{1}$
shrinkage operator, and developed an efficient algorithm for its
computation
using the proximal inclusion and conversion framework.
The exTrim-$\ell_{1}$ shrinkage operator is 
a single-valued proximity operator that preserves the sparsity-control 
mechanism of the trimmed-$\ell_{1}$ penalty while avoiding hard decisions
when multiple components share (nearly) identical magnitudes, thereby
ensuring algorithm convergence under appropriate conditions and avoiding instability.
Since it is a monotone Lipschitz-gradient denoiser \cite{yukawa2025monotonelipschitzgradientdenoiserexplainability}, it can be employed in a wide range of splitting algorithms.

{%
Computing the exTrim-$\ell_1$ shrinkage operator $R_\delta(\bm{x})$ amounts to finding the vector $\bm{m}^*$, which is given in closed form provided that its associated index set $\mathcal{I}_{\bm{m}^*}$ is available.
Under the assumption of a sufficiently large scaling parameter, it was
shown that condition~$\sharp$ can be used to determine whether $|\bm
m^*|_{[N_{\rm a}]}=|\bm m^*|_{[N_{\rm a}+1]}$, and Algorithm~\ref{alg:judge2} was shown to produce $\mathcal{I}_{\bm{m}^*}$ based on its characterization as the unique maximal index set that satisfies condition~$\sharp$.
Building on these results, Algorithm~\ref{alg:prox} was shown to
produce the exact $R_{\delta}(\bm{x})$ for every
$\bm{x}\in\mathbb{R}^N$ in a finite number of operations.
}%

Simulation studies showed that exTrim-$\ell_1$ shrinkage is relatively insensitive to the mismatch between the true sparsity level and its prescribed estimate, as compared with trimmed-$\ell_1$ shrinkage. In image denoising, exTrim-$\ell_1$ shrinkage preserves the fine structures of the image under imperfect hyperparameter tuning. These results were obtained with a sufficiently large scaling parameter $w$, without fine tuning.
The authors believe that the present work will encourage further studies on
continuous relaxations of different discontinuous operators
that have been developed across different fields.


\bibliographystyle{IEEEtran}
\bibliography{refs}

\appendices


\newcounter{appnum}
\setcounter{appnum}{1}

 \setcounter{equation}{0}
 \renewcommand{\theequation}{\Alph{appnum}.\arabic{equation}}

 \setcounter{figure}{0}
 \renewcommand{\thefigure}{\Alph{appnum}.\arabic{figure}}
 \setcounter{table}{0}
 \renewcommand{\thetable}{\Alph{appnum}.\arabic{table}}

\begin{table*}[t]
\centering

\caption{{Main notation.}}
\label{s:tab:notation}
\renewcommand{\arraystretch}{1.15}
{%
\begin{tabular}{@{}p{0.2\textwidth}p{0.6\textwidth}p{0.14\textwidth}@{}}
\hline
Symbol & Meaning / role & Defined in \\
\hline
$\mathbb{R}^N_{+\downarrow}$ & Monotone nonnegative cone $\{\bm{x}\in\mathbb{R}^N \mid x_1\geq\cdots\geq x_N\geq0\}$ & Sec.~\ref{subsec:notation} \\
\leavevmode{$|\bm{x}|$, $|\bm{x}|_{[n]}$, $|\bm{x}|_{\downarrow}$} & \leavevmode{Vector of the magnitudes $|x_n|$ of $\bm{x}$; its $n$th largest component; its components sorted in descending order} & \leavevmode{Sec.~\ref{subsec:notation}} \\
$\overline{i,j}$ & Index set $\{i,i+1,\ldots,j\}$ & Sec.~\ref{subsec:notation} \\
$\bm{x}_{\mathcal{I}}$ & Subvector of $\bm{x}$ indexed by $\mathcal{I}$ & Sec.~\ref{subsec:notation} \\
$\mathrm{sgn}$ & Componentwise signum function (with $\mathrm{sgn}(0)=1$) & Sec.~\ref{subsec:notation} \\
$\odot$ & Componentwise (Hadamard) product & Sec.~\ref{subsec:notation} \\
$\mathrm{Id}$, $\bm{I}$ & Identity mapping; identity matrix (distinct from index sets $\mathcal{I}$) & Sec.~\ref{subsec:notation} \\
$\mathbf{Prox}_{\gamma f}$, $\mathrm{s\text{-}Prox}_{\gamma f}$ & Proximity operator (set-valued in general) and its single-valued version & Sec.~\ref{subsec:prox} \\
$N_{\rm a}$ & Number of active (unpenalized) components & \eqref{eq:trim} \\
$\Omega_{w,N_{\rm a}}$ & Trimmed-$\ell_1$ penalty: $w$ times the sum of the $N-N_{\rm a}$ smallest magnitudes & \eqref{eq:trim} \\
\leavevmode{$\mathcal{P}(|\bm{x}|)$, $\mathbf{\Pi}_{\bm{x}}$} & \leavevmode{Set of permutation matrices that sort $|\bm{x}|$; an element of $\mathcal{P}(|\bm{x}|)$} & Lemma~\ref{lem:trim_prox_set} \\
$\bm{w}$ & Weight vector $[\bm{0}_{N_{\rm a}}^\top~w\bm{1}_{N-N_{\rm a}}^\top]^\top$ & \eqref{eq:w} \\
$\widetilde{\Omega}_{w,N_{\rm a}}$ & $1$-weakly convex envelope of $\Omega_{w,N_{\rm a}}$ & Sec.~\ref{sec:2} \\
$\textsfnormal{R}$ & Proximity operator of $\widetilde{\Omega}_{w,N_{\rm a}}$ (set-valued) & Sec.~\ref{sec:2} \\
$\delta$ & Relaxation parameter; $R_\delta$ is $(1+1/\delta)$-Lipschitz continuous & Prop.~\ref{PROP:new_1} \\
$R_\delta$ & exTrim-$\ell_1$ shrinkage operator, $\mathrm{s\text{-}Prox}_{\widetilde{\Omega}_{w,N_{\rm a}}/(\delta+1)}$ & Prop.~\ref{PROP:new_1} \\
$\bm{m}^*$ & Auxiliary vector from which $R_\delta(\bm{x})$ is obtained by \eqref{eq:proximal_conversion_3} & \eqref{eq:m_star} \\
$\mathcal{I}_{\mathrm{core}}$ & $\{N_{\rm a},N_{\rm a}+1\}$; the initial set of Algorithm~\ref{alg:judge2} & Sec.~\ref{subsec:geometric} \\
$\mathcal{I}_{\bm{m}^*}$ & Maximal set of indices whose components of $\bm{m}^*$ share the magnitude $|\bm m^*|_{[N_{\rm a}]}$ (empty unless $|\bm m^*|_{[N_{\rm a}]}=|\bm m^*|_{[N_{\rm a}+1]}$) & Sec.~\ref{subsec:geometric} \\
\leavevmode{$\mathcal{C}_{\bm{m}}$} & \leavevmode{Preimage of $\bm{m}$ under $(\delta+1)\mathrm{Id}-\delta R_\delta$} & \eqref{eq:Cxim} \\
$n_0(\mathcal{I})$ & Number of $0$'s in the subvector $\bm{w}_{\mathcal{I}}$ & \eqref{s:eq:prox_projection} \\
$n_w(\mathcal{I})$ & Number of $w$'s in the subvector $\bm{w}_{\mathcal{I}}$ & Sec.~\ref{sec:alg} \\
$m_{\mathcal{I}}$ & Value given by \eqref{eq:def_of_m_i}, used in the algorithm; equals $m^*_{\mathcal{I}_{\bm{m}^*}}$ when $\mathcal{I}=\mathcal{I}_{\bm{m}^*}$ under Assumption~\ref{asm:large-w} (Prop.~\ref{s:PROP:prop1}) & \eqref{eq:def_of_m_i} \\
$m^*_{\mathcal{I}_{\bm{m}^*}}$ & Common value of the components of $\bm{m}^*_{\mathcal{I}_{\bm{m}^*}}$ & \eqref{eq:m_asterisk_Im} \\
Condition $\sharp$ & Condition on an interval $\mathcal{I}=\overline{p,q}\supseteq\mathcal{I}_{\mathrm{core}}$: $x_p\leq m_{\mathcal{I}}$ and $x_q\geq m_{\mathcal{I}}/(\delta+1)$ & \leavevmode{Sec.~\ref{sec:alg}} \\
$n^*_{\mathcal{I}}$ & Number of indices $n\in\mathcal{I}$ with $m_{\mathcal{I}}< w_n$ & \eqref{s:eq:n_m} \\
\hline
\end{tabular}
}%
\end{table*}

\section{Overview}\label{s:sec:overview}
Th appendices contain the proofs of the theoretical results presented in the main manuscript, together with additional derivations and experiments.
It is organized as follows.
\begin{itemize}
\item Appendix~\ref{s:sec:aux_lemmas} presents auxiliary lemmas and the proof of Lemma~\ref{LEM:eROWL_order}.
\item Appendix~\ref{s:sec:theo_ana} verifies the expression of $\bm{m}^*$
      in \eqref{eq:m_asterisk_Im} and \eqref{eq:m_asterisk_notIm} and
      presents the proof of Theorem~\ref{thm:condition_sharp}.
\item Appendix~\ref{s:sec:proofs_theorems23} presents the proof of Theorems~\ref{thm:im} and~\ref{thm:main}.
\item Appendix~\ref{s:subsec:large-w} proves the existence of a sufficiently large $w$ satisfying Assumption~\ref{asm:large-w}.
\item { Appendix~\ref{s:proof_proposition_3} presents the proof of Proposition \ref{s:PROP:T_wfree}.}
\item Appendix~\ref{s:sec:general_w} presents extensions of Algorithms~\ref{alg:judge2} and~\ref{alg:prox} for the general case where Assumption~\ref{asm:large-w} could be violated.
\item Appendix~\ref{s:sec:example_validation} gives an illustrative example of Algorithm~\ref{alg:judge2} and a numerical validation of Algorithms~\ref{alg:judge2} and~\ref{alg:prox}.
\item Appendix~\ref{s:sec:group_prox} derives group exTrim-$\ell_1$ shrinkage used in image denoising.
\item Appendix~\ref{s:sec:shrinkage_defs} gives the definitions of the compared shrinkage operators.
\item Appendix~\ref{s:sec:selected_delta} shows the values of $\delta$ selected in Appendix~\ref{subsubsec:impact_mismatch}.
\item Appendix~\ref{s:sec:na_property} presents an empirical relation between $N_{\mathrm a}$ and the image structure.
\item Appendix~\ref{s:sec:convergence} shows the convergence behavior in the image denoising experiments.
\end{itemize}
References [A1]--[A3] are listed at the end of this document, and the other citations refer to the references of the main manuscript.
The main notation used in the main manuscript is summarized in Table~\ref{s:tab:notation}.
In addition, the following notation is used only in the appendices.
For an arbitrary $d\in\mathbb{N}^*$,
we define the one-dimensional linear subspace of $\mathbb{R}^d$:
\begin{align}
    \mathcal{M}_d \coloneqq \text{span}\{\bm{1}_d\}. \label{s:eq:span}
\end{align}
The projection of $\bm{x}\in\mathbb{R}^{d}$ onto $\mathcal{M}_d$ is then given by
\begin{align}
\label{s:eq:proj}
P_{\mathcal{M}_d}(\bm{x})
\coloneqq \underset{\bm{y} \in \mathcal{M}_d}{\operatorname{argmin}} \|\bm{x} - \bm{y}\|
= \frac{1}{d}\bm{1}_d\bm{1}_d^{\top}\bm{x},
~~~
\bm{x} \in \mathbb{R}^d.
\end{align}
Let $\mathbf{Perm}(\bm{x})$ denote the set of all permutations of the entries of $\bm{x}$.

\setcounter{appnum}{2}

 \setcounter{equation}{0}
 \renewcommand{\theequation}{\Alph{appnum}.\arabic{equation}}
 \setcounter{PROP}{0}
 \renewcommand{\thePROP}{\Alph{appnum}.\arabic{PROP}}
 \setcounter{LEM}{0}
 \renewcommand{\theLEM}{\Alph{appnum}.\arabic{LEM}}
 \setcounter{appclaim}{0}
 \renewcommand{\theappclaim}{\Alph{appnum}.\arabic{appclaim}}

\section{Auxiliary Lemmas and Proof of Lemma~\ref{LEM:eROWL_order}}\label{s:sec:aux_lemmas}
The following lemmas on permutation invariance are used in the proofs of
Lemma~\ref{LEM:eROWL_order} and Lemma~\ref{s:lemma:m_monotone}.
{\begin{LEM}
    \label{LEM:conj_ord}
    Let $f: \mathbb{R}^N \rightarrow (-\infty, +\infty]$ be a proper function. 
    Assume that for every $\bm{x} \in \mathbb{R}^N$,
     $f(\bm{x}) = f(\mathbf{P}|\bm{x}|)$ for any permutation matrix $\mathbf{P}$.
    Then, it holds for every $\bm{y} \in \mathbb{R}^N$ that $f^*(\bm{y}) = f^*(\mathbf{P}|\bm{y}|)$.
\end{LEM}}
{\begin{proof}\leavevmode\label{proof:conjugate}
    By definition of the Fenchel conjugate, it holds for every $\bm{y} \in \mathbb{R}^N$ that
    \begin{align}
    f^*(\bm{y}) &= \sup_{\bm{x} \in \mathbb{R}^N} \left( \langle \bm{x}, \bm{y} \rangle - f(\bm{x}) \right) \nonumber\\
    &= \sup_{\bm{x} \in \mathbb{R}^N} \left( \langle \bm{x}, \operatorname{sgn}(\bm{y}) \odot \mathbf{P}^{\top} \mathbf{P}|\bm{y}| \rangle - f(\bm{x}) \right) \nonumber\\
    &= \sup_{\bm{x} \in \mathbb{R}^N} \left( \langle \mathbf{P}(\operatorname{sgn}(\bm{y})\odot \bm{x}), \mathbf{P}|\bm{y}| \rangle - f(\mathbf{P}(\operatorname{sgn}(\bm{y})\odot \bm{x})) \right) \nonumber\\
    &= \sup_{\bm{x} \in \mathbb{R}^N} \left( \langle \bm{x}, \mathbf{P}|\bm{y}| \rangle - f(\bm{x}) \right) \nonumber\\
    &= f^*(\mathbf{P}|\bm{y}|).
    \end{align}
\end{proof}}

{\begin{LEM}[{Symmetry of $\widetilde{\Omega}_{w,N_{\rm a}}$}]
\label{LEM:tilde_omega}
    For every $\bm{x} \in \mathbb{R}^N$ and for every permutation matrix $\mathbf{P}$, it holds that
    $\widetilde{\Omega}_{w,N_{\rm a}}(\bm{x}) = \widetilde{\Omega}_{w,N_{\rm a}}(\mathbf{P}|\bm{x}|)$.
\end{LEM}}
{\begin{proof}\leavevmode\label{proof:penalty_symmetry}
    The definition of $\widetilde{\Omega}_{w,N_{\rm a}}$ and Lemma \ref{LEM:conj_ord} immediately yield the result.
\end{proof}}

Using Lemma~\ref{LEM:tilde_omega}, we now prove Lemma~\ref{LEM:eROWL_order} of the main manuscript.
{\begin{proof}[Proof of Lemma~\ref{LEM:eROWL_order}]\leavevmode\label{proof:order_sign}
    By the definition of the proximity operator (Section~\ref{subsec:prox} of the main manuscript), it can be verified for every $\bm{x} \in \mathbb{R}^N$ that
    \begin{align}
        R_{\delta}(\bm{x}) =&~ \underset{\bm{y} \in \mathbb{R}^N}{\operatorname{argmin}} \left(\frac{1}{\delta+1} \widetilde{\Omega}_{w,N_{\rm a}}(\bm{y}) + \frac{1}{2} \|\bm{x} - \bm{y}\|^2 \right) \notag \\
        =& ~\underset{\bm{y} \in \mathbb{R}^N}{\operatorname{argmin}} \bigg(\!\frac{1}{\delta+1} \widetilde{\Omega}_{w,N_{\rm a}}(\bm{y}) \notag\\
        & \qquad \!+\! \frac{1}{2} \||\bm{x}|_{\downarrow} \!-\! \mathbf{\Pi}_{\bm{x}}(\operatorname{sgn}(\bm{x})\!\odot\!\bm{y})\|^2 \!\bigg), \notag
    \end{align}
    where $\mathbf{\Pi}_{\bm{x}} \in \mathcal{P}(|\bm{x}|)$,
    from which it follows by Lemma \ref{LEM:tilde_omega} that
    \begin{align}
        R_{\delta}(\bm{x}) = \underset{\bm{y} \in \mathbb{R}^N}{\operatorname{argmin}} \bigg(&\frac{1}{\delta+1} \widetilde{\Omega}_{w,N_{\rm a}}(\mathbf{\Pi}_{\bm{x}}(\operatorname{sgn}(\bm{x}) \odot \bm{y})) \notag \\
        &+ \frac{1}{2} \||\bm{x}|_{\downarrow} - \mathbf{\Pi}_{\bm{x}}(\operatorname{sgn}(\bm{x}) \odot \bm{y})\|^2 \bigg). \label{eq:3_15_2}
    \end{align}
    Likewise, it holds for every $\bm{x} \in \mathbb{R}^N$ that
    \begin{align}
        R_{\delta}(|\bm{x}|_{\downarrow}) = \underset{\bm{y} \in \mathbb{R}^N}{\operatorname{argmin}} \left(\frac{1}{\delta+1} \widetilde{\Omega}_{w,N_{\rm a}}(\bm{y}) + \frac{1}{2} \||\bm{x}|_{\downarrow} - \bm{y}\|^2 \right). \label{eq:3_15_3}
    \end{align}
    Comparing (\ref{eq:3_15_2}) and (\ref{eq:3_15_3}) yields the desired result.
\end{proof}}

\setcounter{appnum}{3}

 \setcounter{equation}{0}
 \renewcommand{\theequation}{\Alph{appnum}.\arabic{equation}}
 \setcounter{PROP}{0}
 \renewcommand{\thePROP}{\Alph{appnum}.\arabic{PROP}}
 \setcounter{LEM}{0}
 \renewcommand{\theLEM}{\Alph{appnum}.\arabic{LEM}}
 \setcounter{appclaim}{0}
 \renewcommand{\theappclaim}{\Alph{appnum}.\arabic{appclaim}}

\section{Expression of $\bm{m}^*$ and Proof of Theorem~\ref{thm:condition_sharp}}
\label{s:sec:theo_ana}

We present the proof of Theorem \ref{thm:condition_sharp}
to verify that one can 
determine whether $|\bm m^*|_{[N_{\rm a}]}=|\bm m^*|_{[N_{\rm a}+1]}$
by checking condition $\sharp$ for $\mathcal{I}_{\mathrm{core}}$.
We start by verifying the expressions of $\bm{m}^*$
given in \eqref{eq:m_asterisk_Im} and \eqref{eq:m_asterisk_notIm}.
These expressions can be computed immediately once the associated
index set $\mathcal{I}_{\bm{m}^*}$ is available.
Finding $\mathcal{I}_{\bm{m}^*}$ will be discussed thoroughly in Appendix~\ref{s:subsec:find_ind}.
While the verification of \eqref{eq:m_asterisk_Im} and \eqref{eq:m_asterisk_notIm}
serves as a pillar in the proof of Theorem \ref{thm:main} given in
Appendix~\ref{s:subsec:proof_theorem3},
a part of the results is also used in the proof of Theorem \ref{thm:condition_sharp}.

\subsection{Verification of \eqref{eq:m_asterisk_Im} and \eqref{eq:m_asterisk_notIm}:
Expression of $\bm{m}^*$ using $\mathcal{I}_{\bm{m}^*}$}
\label{s:subsec:der_m}
Relying on the order-sign preservation property
(Lemma~\ref{LEM:eROWL_order}),
we assume, in this section, that $\bm{x} \in
\mathbb{R}^N_{+\downarrow}$.
This also assumes $\bm{m}^* \in \mathbb{R}^N_{+\downarrow}$ implicitly,
as seen from the following lemma.

{\begin{LEM}
\label{s:lemma:m_monotone}
    For every $\bm{x} \in \mathbb{R}_{+\downarrow}^N$, it holds that
    $\bm{m}^* \in \mathbb{R}_{+\downarrow}^N$.
\end{LEM}}
{\begin{proof}

    \label{m:proof:lemma5}Fix $\bm{x} \in \mathbb{R}^N_{+\downarrow}$ arbitrarily.
    By \cite[Proposition 3]{yukawa2025monotonelipschitzgradientdenoiserexplainability}, it holds that
    \begin{align}
        &\mathrm{Id} = \mathrm{s\text{-}Prox}_{\delta(\widetilde{\Omega}_{w,N_{\rm a}}+(1/2)\|\cdot\|^2)^*} + \delta R_{\delta}\circ(\delta+1)^{-1}\mathrm{Id} \notag \\
        \Leftrightarrow &~\mathrm{s\text{-}Prox}_{\delta(\widetilde{\Omega}_{w,N_{\rm a}}+(1/2)\|\cdot\|^2)^*} = \mathrm{Id} - \delta R_{\delta}\circ(\delta+1)^{-1}\mathrm{Id} \notag \\
        \Leftrightarrow &~\mathrm{s\text{-}Prox}_{\delta(\widetilde{\Omega}_{w,N_{\rm a}}+(1/2)\|\cdot\|^2)^*} \circ (\delta+1)\mathrm{Id} = (\delta+1)\mathrm{Id} - \delta R_{\delta} \label{s:eq:3_16_1}.
    \end{align}
    Let $\tilde{\bm{x}} \coloneqq(\delta+1)\bm{x}$.
    Comparing \eqref{eq:m_star} and \eqref{s:eq:3_16_1} yields, 
    \begin{align}
        &\bm{m}^* =~ \mathrm{s\text{-}Prox}_{\delta(\widetilde{\Omega}_{w,N_{\rm a}}+(1/2)\|\cdot\|^2)^*}\Big((\delta+1)\bm{x}\Big) \notag \\
    =&~\mathrm{s\text{-}Prox}_{\delta(\widetilde{\Omega}_{w,N_{\rm a}}+(1/2)\|\cdot\|^2)^*}(\tilde{\bm{x}}) \notag\\
         =& \underset{\bm{y} \in \mathbb{R}^N}{\operatorname{argmin}} \bigg(\frac{1}{2} \|\tilde{\bm{x}} - \bm{y}\|^2 + \delta\Bigl(\widetilde{\Omega}_{w,N_{\rm a}}+\frac{1}{2}\|\cdot\|^2\Bigr)^*(\bm{y})\bigg) \notag \\
            =& \underset{\bm{y} \in \mathbb{R}^N}{\operatorname{argmin}} \bigg(\!\frac{1}{2} \|\tilde{\bm{x}}\|^2 \!+\! \frac{1}{2} \|\bm{y}\|^2 \!-\! \langle\tilde{\bm{x}}, \bm{y} \rangle \notag\\
            & \qquad \!+\! \delta\Bigl(\widetilde{\Omega}_{w,N_{\rm a}}\!+\!\frac{1}{2}\|\cdot\|^2\Bigr)^*(\bm{y})\!\!\bigg) \notag\\
            =& \underset{\bm{y} \in \mathbb{R}^N_{+\downarrow}}{\operatorname{argmin}} \bigg(\!\frac{1}{2} \|\tilde{\bm{x}}\|^2 \!+\! \frac{1}{2} \|\bm{y}\|^2 \!-\! \langle \tilde{\bm{x}}, \bm{y} \rangle \notag\\
            & \qquad \!+\! \delta\Bigl(\widetilde{\Omega}_{w,N_{\rm a}}\!+\!\frac{1}{2}\|\cdot\|^2\Bigr)^*(\bm{y})\!\!\bigg)\!,
    \end{align}
    which verifies the assertion.
    Here, the last equality is due to 
(i) the rearrangement inequality
 $-\innerprod{\bm{u}}{|\bm{v}|_{\downarrow}} \leq
 -\innerprod{\bm{u}}{\bm{v}},\forall \bm{u}\in\mathbb{R}^N_{+\downarrow},\bm{v}\in\mathbb{R}^N$ (see,
 e.g., \cite[Theorem 368]{hardy1952inequalities}), 
(ii) $ \|\bm{y}\|^2= \||\bm{y}|_{\downarrow}\|^2$, and
(iii) 
$(\widetilde{\Omega}_{w,N_{\rm a}}+(1/2)\|\cdot\|^2)^*(\bm{y}) =
 (\widetilde{\Omega}_{w,N_{\rm a}}+(1/2)\|\cdot\|^2)^*(|\bm{y}|_{\downarrow})$,
which is verified by combining Lemmas~\ref{LEM:conj_ord} and~\ref{LEM:tilde_omega}.
    \end{proof}}

{\begin{PROP}[{Verification of \eqref{eq:m_asterisk_Im}}]
\label{s:PROP:prop1}
Assume that
$\mathcal{I}_{\bm{m}^*}\neq\varnothing\big(\Leftrightarrow |\bm m^*|_{[N_{\rm a}]}=|\bm m^*|_{[N_{\rm a}+1]}\big)$.
Let
\begin{equation} 
\label{s:eq:n_m}
    n^*_{\mathcal{I}_{\bm{m}^*}} \coloneqq  |\{n \in \mathcal{I}_{\bm{m}^*} \mid m^*_{\mathcal{I}_{\bm{m}^*}} < w_n\}|.
\end{equation}
Then, for every $\delta>0$, 
it holds that
\begin{equation}
m^*_{\mathcal{I}_{\bm{m}^*}}  =  \frac{(\delta \!+\!1) \Bigg(\!\displaystyle\sum_{n\in \mathcal{I}_{\bm{m}^*}} \!\!x_n\!\Bigg) \!+\! \delta \big(n_w(\mathcal{I}_{\bm{m}^*})- n^*_{\mathcal{I}_{\bm{m}^*}}\big)w}
      {|\mathcal{I}_{\bm{m}^*}|(\delta+1)-\delta n^*_{\mathcal{I}_{\bm{m}^*}}}.
    \label{s:eq:m}
    \end{equation}

If, in particular, Assumption \ref{asm:large-w} is satisfied,
then it holds that
\begin{align}
\label{s:eq:m_2}
    m^*_{\mathcal{I}_{\bm{m}^*}} &= \frac{(\delta +1)
 \displaystyle\sum_{n\in \mathcal{I}_{\bm{m}^*}} x_n}
 {|\mathcal{I}_{\bm{m}^*}|(\delta+1)-\delta n_w(\mathcal{I}_{\bm{m}^*})}\notag\\
    &= m_{\mathcal{I}_{\bm{m}^*}},
\end{align}
where the last equality follows from \eqref{eq:def_of_m_i} with $\mathcal{I}\coloneqq \mathcal{I}_{\bm{m}^*}$.
Consequently, \eqref{eq:m_asterisk_Im} holds under Assumption~\ref{asm:large-w}.

\end{PROP}}
The proof of Proposition~\ref{s:PROP:prop1} uses the following claim.
    
    {\begin{appclaim} 
\label{s:claim:projection}
Assume that
$\mathcal{I}_{\bm{m}^*}\neq\varnothing$.
Then, it holds that
        \begin{align}
            P_{\mathcal{M}_{|\mathcal{I}_{\bm{m}^*}|}}(\bm{u}) = P_{\mathcal{M}_{|\mathcal{I}_{\bm{m}^*}|}}(\bm{v}) \quad \forall \bm{u}, \bm{v} \in [\textsfnormal{R}(\bm{m}^*)]_{\mathcal{I}_{\bm{m}^*}}.
        \end{align}
        See (\ref{s:eq:proj}) for the definition of $P_{\mathcal{M}_{|\mathcal{I}_{\bm{m}^*}|}}$.
    \end{appclaim}}
    
{\begin{proof}[{Proof of Claim~\ref{s:claim:projection}}]
        \label{s:proof:claim1}It suffices to show that $\innerprod{\bm{u}-\bm{v}}{\bm{1}} = 0$ for all
$\bm{u}, \bm{v} \in
[\textsfnormal{R}(\bm{m}^*)]_{\mathcal{I}_{\bm{m}^*}}$,
because one can readily verify that
        \begin{align}
            &\innerprod{\bm{u} - \bm{v}}{\bm{1}} = 0 
            \Leftrightarrow\bm{u} - \bm{v} \in \mathcal{M}_{|\mathcal{I}_{\bm{m}^*}|}^{\perp} \notag \\
            \Leftrightarrow&P_{\mathcal{M}_{|\mathcal{I}_{\bm{m}^*}|}}(\bm{u}) \!-\! P_{\mathcal{M}_{|\mathcal{I}_{\bm{m}^*}|}}(\bm{v}) 
            \!=\! P_{\mathcal{M}_{|\mathcal{I}_{\bm{m}^*}|}}(\bm{u} \!-\! \bm{v}) \!=\! \bm{0}.
        \end{align}
        
    By applying \eqref{eq:proximal_inclusion} with $\bm{x} = \bm{m}^*$ and
recalling that $\bm{m}^* \in \mathbb{R}^N_{+\downarrow}$, we see that
\begin{align}\label{s:eq:R_mstar_conv}
\textsfnormal{R}(\bm{m}^*)= \overline{\text{conv}}\bigg\{ \left(\bm{m}^* \!-\! \mathbf{\Pi}_{\bm{m}^*}^\top\bm{w}\right)_{+} \!\bigg| \mathbf{\Pi}_{\bm{m}^*}\! \in \!\mathcal{P}(|\bm{m}^*|) \!\bigg\},
\end{align}
from which it immediately follows that

\begin{align}
\label{s:eq:XXX} 
[\textsfnormal{R}(\bm{m}^*)]_{\mathcal{I}_{\bm{m}^*}}= \overline{\text{conv}}\bigg\{ \left(\bm{m}^*_{\mathcal{I}_{\bm{m}^*}} \!-\! [\mathbf{\Pi}_{\bm{m}^*}^\top\bm{w}]_{\mathcal{I}_{\bm{m}^*}}\right)_{+} \!\bigg|\notag \\ \mathbf{\Pi}_{\bm{m}^*}\! \in \!\mathcal{P}(|\bm{m}^*|) \!\bigg\}. 
\end{align}
Hence, by \eqref{s:eq:XXX}, it follows that
        \begin{align}
            [\textsfnormal{R}(\bm{m}^*)]_{\mathcal{I}_{\bm{m}^*}}
            =\overline{\text{conv}}\Big(\mathbf{Perm}\Big(\big(\bm{m}^*_{\mathcal{I}_{\bm{m}^*}}-\bm{w}_{\mathcal{I}_{\bm{m}^*}}\big)_{+}\Big)\Big),
        \end{align}
        where we used $\bm{m}^*_{\mathcal{I}_{\bm{m}^*}}=[\mathbf{\Pi}^{\top}_{\bm{m}^*} \bm{m}^*]_{\mathcal{I}_{\bm{m}^*}}$, which follows from $\mathbf{\Pi}_{\bm{m}^*}\bm{m}^*=\bm{m}^*$ (recall that $\bm{m}^*\in\mathbb{R}^N_{+\downarrow}$), and the fact that $\bm{m}^*_{\mathcal{I}_{\bm{m}^*}}\in
\mathcal{M}_{|\mathcal{I}_{\bm{m}^*}|}$ implies that
\begin{align}
 \big\{[\mathbf{\Pi}_{\bm{m}^*}^\top\bm{w}]_{\mathcal{I}_{\bm{m}^*}} \ \big|\ \mathbf{\Pi}_{\bm{m}^*}\in \mathcal{P}(|\bm{m}^*|)\big\} = \mathbf{Perm}\big(\bm{w}_{\mathcal{I}_{\bm{m}^*}}\big). 
 \end{align}
        Since $\innerprod{\bm{p}}{\bm{1}}=\innerprod{\left(\bm{m}^*_{\mathcal{I}_{\bm{m}^*}}-\bm{w}_{\mathcal{I}_{\bm{m}^*}}\right)_{+}}{\bm{1}}$ is constant for all $\bm{p} \in \mathbf{Perm}\Big(\left(\bm{m}^*_{\mathcal{I}_{\bm{m}^*}}-\bm{w}_{\mathcal{I}_{\bm{m}^*}}\right)_{+}\Big)$, it follows that
        \begin{align}
        \innerprod{\bm{u}}{\bm{1}} = \innerprod{\bm{v}}{\bm{1}}, \forall \bm{u},\bm{v} \in[\textsfnormal{R}(\bm{m}^*)]_{\mathcal{I}_{\bm{m}^*}}. 
        \end{align}
        Therefore, it holds that
        \begin{align}
        0 = \innerprod{\bm{u}}{\bm{1}}-\innerprod{\bm{v}}{\bm{1}} =\innerprod{\bm{u}-\bm{v}}{\bm{1}},
        \end{align}
        which completes the proof.
\end{proof}}

{\begin{proof}[{Proof of Proposition~\ref{s:PROP:prop1}}]\label{s:proof:prop1}

    Since $\left(\bm{m}^*_{\mathcal{I}_{\bm{m}^*}} \!-\! [\mathbf{\Pi}_{\bm{m}^*}^\top\bm{w}]_{\mathcal{I}_{\bm{m}^*}}\right)_{+}\in[\textsfnormal{R}(\bm{m}^*)]_{\mathcal{I}_{\bm{m}^*}}$ by \eqref{s:eq:XXX} in the proof of Claim~\ref{s:claim:projection}, Claim \ref{s:claim:projection} implies for any $\bm{u} \in [\textsfnormal{R}(\bm{m}^*)]_{\mathcal{I}_{\bm{m}^*}}$ that 
    \begin{align} 
        &P_{\mathcal{M}_{|\mathcal{I}_{\bm{m}^*}|}}(\bm{u}) \nonumber \\
        &=P_{\mathcal{M}_{|\mathcal{I}_{\bm{m}^*}|}}\bigg(\left(\bm{m}^*_{\mathcal{I}_{\bm{m}^*}} \!-\! [\mathbf{\Pi}_{\bm{m}^*}^\top\bm{w}]_{\mathcal{I}_{\bm{m}^*}}\right)_{+}\bigg) \nonumber \\
        &= \frac{n_0(\mathcal{I}_{\bm{m}^*})m^*_{\mathcal{I}_{\bm{m}^*}}+n_w(\mathcal{I}_{\bm{m}^*})(m^*_{\mathcal{I}_{\bm{m}^*}}-w)_{+}}{|\mathcal{I}_{\bm{m}^*}|} \bm{1}\nonumber \\
        &=
     \frac{|\mathcal{I}_{\bm{m}^*}|m^*_{\mathcal{I}_{\bm{m}^*}}-n^*_{\mathcal{I}_{\bm{m}^*}}m^*_{\mathcal{I}_{\bm{m}^*}}-\left(n_w(\mathcal{I}_{\bm{m}^*})-n^*_{\mathcal{I}_{\bm{m}^*}}\right)w}{|\mathcal{I}_{\bm{m}^*}|}
     \bm{1},
\label{s:eq:prox_projection}
    \end{align}
    where the second equality follows from 
   $ 
        m^*_{\mathcal{I}_{\bm{m}^*}} \bm{1} = \bm{m}^*_{\mathcal{I}_{\bm{m}^*}} \in \mathcal{M}_{|\mathcal{I}_{\bm{m}^*}|} 
     $ (see (\ref{s:eq:proj})), and the last equality follows from the identities
$n_w(\mathcal{I}_{\bm{m}^*})(m^*_{\mathcal{I}_{\bm{m}^*}}-w)_+=(n_w(\mathcal{I}_{\bm{m}^*})-n^*_{\mathcal{I}_{\bm{m}^*}})(m^*_{\mathcal{I}_{\bm{m}^*}}-w)$
and $n_w(\mathcal{I}_{\bm{m}^*})+n_0(\mathcal{I}_{\bm{m}^*})=|\mathcal{I}_{\bm{m}^*}|$.
Here, $n_0(\mathcal{I})$ is the number of $0$'s in the subvector $\bm{w}_{\mathcal{I}}$.
    Using \eqref{eq:m_star}, and then using \eqref{s:eq:prox_projection} under (\ref{eq:proximal_conversion_3}) yield
    {\medmuskip=3mu\thickmuskip=4mu \begin{align}
    \bm{m}^*_{\mathcal{I}_{\bm{m}^*}}&=(\delta+1)P_{\mathcal{M}_{|\mathcal{I}_{\bm{m}^*}|}}\left(\bm{x}_{\mathcal{I}_{\bm{m}^*}}\right)-\delta P_{\mathcal{M}_{|\mathcal{I}_{\bm{m}^*}|}}\left([R_{\delta}(\bm{x})]_{\mathcal{I}_{\bm{m}^*}}\right)\notag\\
    &=\frac{(\delta+1)\displaystyle\sum_{n\in\mathcal{I}_{\bm{m}^*}}x_n}{|\mathcal{I}_{\bm{m}^*}|}\bm{1}\notag\\&-\delta\frac{|\mathcal{I}_{\bm{m}^*}|m^*_{\mathcal{I}_{\bm{m}^*}}\!\!-\!n^*_{\mathcal{I}_{\bm{m}^*}}\!m^*_{\mathcal{I}_{\bm{m}^*}}\!-\!\left(n_w(\mathcal{I}_{\bm{m}^*})\!-\!n^*_{\mathcal{I}_{\bm{m}^*}}\!\right)w}{|\mathcal{I}_{\bm{m}^*}|} \bm{1}\notag\\
    \Leftrightarrow& \frac{|\mathcal{I}_{\bm{m}^*}|(\delta+1)-\delta n^*_{\mathcal{I}_{\bm{m}^*}}}{|\mathcal{I}_{\bm{m}^*}|}m^*_{\mathcal{I}_{\bm{m}^*}}\notag\\
    &=\frac{(\delta+1)\displaystyle\sum_{n\in\mathcal{I}_{\bm{m}^*}}x_n}{|\mathcal{I}_{\bm{m}^*}|}+\delta \frac{ \left(n_w(\mathcal{I}_{\bm{m}^*})-n^*_{\mathcal{I}_{\bm{m}^*}}\right)w}{|\mathcal{I}_{\bm{m}^*}|}\!\!\!\!\!\!\! \notag\\
\Leftrightarrow&m^*_{\mathcal{I}_{\bm{m}^*}}=\frac{(\delta \!+\!1) \Bigg(\!\displaystyle\sum_{n\in \mathcal{I}_{\bm{m}^*}} \!\!x_n\!\Bigg) \!+\! \delta \left(n_w(\mathcal{I}_{\bm{m}^*})-n^*_{\mathcal{I}_{\bm{m}^*}}\right)w}
      {|\mathcal{I}_{\bm{m}^*}|(\delta+1)-\delta n^*_{\mathcal{I}_{\bm{m}^*}}}.
    \end{align}}

Finally, it can readily be verified that
$n^*_{\mathcal{I}_{\bm{m}^*}} = n_w(\mathcal{I}_{\bm{m}^*})$ under Assumption \ref{asm:large-w}.
Thus, substituting this expression into \eqref{s:eq:m} yields \eqref{s:eq:m_2}.
\end{proof}}

Owing to Assumption \ref{asm:large-w}
on which the whole arguments of this work rely,
we can use \eqref{s:eq:m_2} which does not involve 
$n^*_{\mathcal{I}_{\bm{m}^*}}$.
The discussion of computing $n^*_{\mathcal{I}_{\bm{m}^*}}$
will therefore be omitted.

{\begin{PROP}[{Verification of \eqref{eq:m_asterisk_notIm}}]
\label{s:PROP:independ}
Assume that Assumption~\ref{asm:large-w} is satisfied.
Then, $m^*_n$ for $n\in\overline{1,N}\setminus \mathcal{I}_{\bm{m}^*}$ is given
by \eqref{eq:m_asterisk_notIm}.
\end{PROP}}
{\begin{proof}
    \label{m:proof:prop4}Let $\mathcal{I}$ be an index set such that
    \begin{align*}
  &|\bm m^*|_{[k]} = |\bm m^*|_{[l]}, 
    && \forall (k, l) \in \mathcal{I} \times \mathcal{I},\\
  &|\bm m^*|_{[k]} \neq |\bm m^*|_{[l]}, 
    && \forall (k,l) \in \mathcal{I} \times \bigl(\overline{1,N} \setminus \mathcal{I}\bigr),\\
  &\mathcal{I} \neq \mathcal{I}_{\bm{m}^*}.
\end{align*}
By applying \eqref{eq:proximal_inclusion} with $\bm{x}=\bm{m}^*$ and restricting the result to $\mathcal{I}$, we obtain
\begin{equation}
  [\textsfnormal{R}(\bm{m}^*)]_{\mathcal{I}}= \overline{\mathrm{conv}}\bigg\{ \left(\bm{m}^*_{\mathcal{I}} \!-\! [\mathbf{\Pi}_{\bm{m}^*}^\top\bm{w}]_{\mathcal{I}}\right)_{+}  \!\bigg|\notag\\ \mathbf{\Pi}_{\bm{m}^*}\! \in \!\mathcal{P}(|\bm{m}^*|) \!\bigg\}.
\end{equation}
Here, since $\mathcal{I} \neq \mathcal{I}_{\bm{m}^*}$, the subvector
$[\mathbf{\Pi}_{\bm{m}^*}^\top \bm{w}]_{\mathcal{I}}$ is either $\bm{0}$
or $w\bm{1}$. Therefore, we can show that
\begin{align}\label{s:eq:R_m_ind}
    [\textsfnormal{R}(\bm{m}^*)]_n= 
    \begin{cases}
\{m^*_n\},            & \text{if } n\leq N_{\rm a},\\
\{0\},  & \text{if } n\geq N_{\rm a}+1,
\end{cases}
\qquad
  n\in \overline{1,N}\setminus\mathcal{I}_{\bm{m}^*}.
\end{align}
Here, Assumption~\ref{asm:large-w} is used only for the case $n\geq N_{\rm a}+1$, and the case $n\leq N_{\rm a}$ holds for every $w>0$.
Substituting \eqref{s:eq:R_m_ind} into \eqref{eq:proximal_conversion_3} yields \eqref{eq:m_asterisk_notIm}.
    \end{proof}}

Combining Propositions~\ref{s:PROP:prop1} and \ref{s:PROP:independ} suggests,
under Assumption~\ref{asm:large-w}, that
$\bm{m}^*$ can be obtained once the index set $\mathcal{I}_{\bm{m}^*}$ is found.
Thus, the remaining tasks are (i) finding $\mathcal{I}_{\bm{m}^*}$
and (ii) justifying Assumption~\ref{asm:large-w} (proving the existence of a sufficiently large $w$).
For the first task, Theorem \ref{thm:condition_sharp} --- to be proved in
 the following subsection ---
plays a crucial role.

\subsection{Proof of Theorem~\ref{thm:condition_sharp}: Characterization
of Condition~$\sharp$ for $\mathcal{I}_{\mathrm{core}}$}\label{s:subsec:core_cond}

We prove Theorem~\ref{thm:condition_sharp} which states 
the following:
 $\mathcal{I}_{\mathrm{core}}$ satisfies condition~$\sharp$ 
if and only if 
$\mathcal{I}_{\bm{m}^*}\neq\varnothing\big(\Leftrightarrow
 |\bm m^*|_{[N_{\rm a}]}=|\bm m^*|_{[N_{\rm a}+1]}\big)$.
The proposition below shows that
$\mathcal{I}_{\bm{m}^*}$ always satisfies condition~$\sharp$,
unless it is an empty set.

{\begin{PROP}
\label{s:PROP:PROP_condition}
Assume that Assumption~\ref{asm:large-w} is satisfied.
Then, for every $\bm{x}\in\mathbb{R}^N_{+\downarrow}$,  $\mathcal{I}_{\bm{m}^*}$ satisfies condition $\sharp$,
provided that
$\mathcal{I}_{\bm{m}^*}\neq\varnothing\big(\Leftrightarrow |\bm m^*|_{[N_{\rm a}]}=|\bm m^*|_{[N_{\rm a}+1]}\big)$.

\end{PROP}}
{\begin{proof}
\label{m:proof:prop5}By Proposition~\ref{PROP:im_chara}, recalling that $\bm{m}^*\in \mathbb{R}^N_{+\downarrow}$ and noting that $\bm{w}\in\{0,w\}^N$, we have
\begin{align}\label{s:eq:2026_0119}
    x_n \in& ~\overline{\text{conv}}\left\{ 
    m^*_{\mathcal{I}_{\bm{m}^*}} - \frac{\delta}{\delta+1}\min\{m^*_{\mathcal{I}_{\bm{m}^*}},w\},m^*_{\mathcal{I}_{\bm{m}^*}}\right\}\notag \\
    =&\left[\frac{1}{\delta+1}m^*_{\mathcal{I}_{\bm{m}^*}}, m^*_{\mathcal{I}_{\bm{m}^*}}\right],
    \quad (\forall\, n \in \mathcal{I}_{\bm m^*}),
\end{align}
where the equality follows from $\min\{m^*_{\mathcal{I}_{\bm{m}^*}},w\} = m^*_{\mathcal{I}_{\bm{m}^*}}$ by Assumption~\ref{asm:large-w}.
By \eqref{s:eq:m_2} in Proposition~\ref{s:PROP:prop1}, it holds that $m_{\mathcal{I}_{\bm{m}^*}} = m^*_{\mathcal{I}_{\bm{m}^*}}$.
Then, it holds by \eqref{s:eq:2026_0119} that 
\begin{align}
    x_n \in \left[\frac{1}{\delta+1}m_{\mathcal{I}_{\bm{m}^*}}, m_{\mathcal{I}_{\bm{m}^*}}\right],
\end{align}
from which it can readily be verified that $\mathcal{I}_{\bm m^*}$ satisfies condition~$\sharp$.
\end{proof}}

Proposition~\ref{s:PROP:PROP_condition} drives us to consider the following question.
{\begin{itemize}
 \item Given that $\mathcal{I}_{\bm{m}^*}\neq\varnothing$,
is it always possible that
we remove either the largest or the smallest element one by one
with condition~$\sharp$ kept satisfied
until reaching $\mathcal{I}_{\mathrm{core}}$.
\end{itemize}}

The answer to the above question is yes (see Lemma \ref{s:lemma:1} below).
The argument here may sound meaningless 
because such a procedure is infeasible owing to 
the unavailability of $\mathcal{I}_{\bm{m}^*}$ in practice.
Fortunately, however, the ``reverse'' process is feasible.
Namely, if $\mathcal{I}_{\mathrm{core}}$ satisfies condition~$\sharp$,
we ``add'', rather than ``remove'', an adjacent element one by one
(again, with condition~$\sharp$ kept satisfied)
to find $\mathcal{I}_{\bm{m}^*}$.
This is the primitive idea of Algorithm \ref{alg:judge2},
and we justify this intuitive idea 
in Appendix~\ref{s:sec:proofs_theorems23}
by showing that
the reverse process always 
delivers $\mathcal{I}_{\bm{m}^*}$ in the end.

{\begin{LEM}
\label{s:lemma:1}
Let $\bm{x}\in \mathbb{R}^N_{+\downarrow}$ and $\delta\in\mathbb{R}_{++}$.
    Assume that a proper superset
 \(\mathcal{I}\coloneqq\overline{p,q}\subseteq\overline{1,N}\) 
of $\mathcal{I}_{\mathrm{core}}$
satisfies the condition
 \(\sharp\).
    Then, at least one of its proper subsets \( \mathcal{I} \setminus \{p\} = \overline{p+1, q} \) and \( \mathcal{I} \setminus \{q\} = \overline{p, q-1} \) also satisfies condition \( \sharp \).
\end{LEM}}
To prove Lemma~\ref{s:lemma:1}, let ${}_{[-1]}\mathcal{I} \coloneqq \overline{p+1,q}$ and $\mathcal{I}_{[-1]} \coloneqq \overline{p,q-1}$.
    Under these definitions, we have 
    \begin{align} \label{s:eq:card_I}
        |\mathcal{I}|-1 = |{}_{[-1]}\mathcal{I} | = |\mathcal{I}_{[-1]}|.
    \end{align}
    We first present the claims used in the proof.

    {\begin{appclaim}\label{s:claim:cond_another}
    Let $\bm{x} \in \mathbb{R}^N_{+\downarrow}$. Assume that $\mathcal{I} \coloneqq \overline{p,q} \supseteq \mathcal{I}_\mathrm{core}$.
    Then, conditions~$\sharp_1$ and $\sharp_2$ are equivalent to the following inequalities, respectively:
    \begin{align}
        -|\mathcal{I}| x_p + \displaystyle\sum_{n\in \mathcal{I}} x_n \geq -\frac{\delta}{\delta + 1} n_{w}(\mathcal{I}) m_{\mathcal{I}}, \label{s:eq:cond1_another}
    \end{align}
    \begin{align}
          -|\mathcal{I}| x_q + \displaystyle\sum_{n\in \mathcal{I}} x_n \leq \frac{\delta}{\delta + 1} n_{0}(\mathcal{I}) m_{\mathcal{I}} \label{s:eq:cond2_another}
    \end{align}
\end{appclaim}}
{\begin{proof}[{Proof of Claim~\ref{s:claim:cond_another}}]
    \label{s:proof:claim2}By (\ref{eq:def_of_m_i}), it holds that
    \begin{align}
        \displaystyle\sum_{n\in \mathcal{I}} x_n = |\mathcal{I}| m_{\mathcal{I}} - \frac{\delta}{\delta +1} n_w(\mathcal{I}) m_{\mathcal{I}}. \label{s:eq:sum_x}
    \end{align}
    Substituting \eqref{s:eq:sum_x} into the left-hand side of (\ref{s:eq:cond1_another}) and (\ref{s:eq:cond2_another}) yields $\sharp_1$ and $\sharp_2$, respectively.
    \end{proof}}

{\begin{appclaim}\label{s:claim:5}
    Assume that \( \mathcal{I}\coloneqq \overline{p,q} \) satisfies condition \( \sharp \). Assume also that $m_{\mathcal{I}}>0$. Let
    \begin{align}
        \theta_n \coloneqq \frac{(\delta+1)(m_{\mathcal{I} } - x_n)}{\delta m_{\mathcal{I}}}, \quad \forall n \in \mathcal{I} . \label{s:eq:theta}
    \end{align}
    Then, it holds that
    \begin{align}
        x_n = m_{\mathcal{I} }\bigg(1 - \frac{\delta}{\delta +1} \theta_n\bigg), \quad \forall n \in \mathcal{I} , \label{s:eq:C}
    \end{align}
    \begin{align}
        \theta_n \in [0,1], \quad \forall n \in \mathcal{I} , \label{s:eq:theta_range}
    \end{align}
    \begin{align}
        \theta_n \leq \theta_{n+1}, \quad \forall n \in \overline{p,q-1},\label{s:eq:theta_inc}
    \end{align}
    \begin{align}
        \displaystyle\sum_{n\in\mathcal{I} }\theta_n = n_w(\mathcal{I}). \label{s:eq:sum_theta}
    \end{align}
    \end{appclaim}}
{\begin{proof}[{Proof of Claim~\ref{s:claim:5}}]
    \label{s:proof:claim3}By a simple manipulation, (\ref{s:eq:C}) can be derived from (\ref{s:eq:theta}).
    By (\ref{eq:def_of_m_i}), we have \eqref{s:eq:sum_x}, 
    from which \eqref{s:eq:sum_theta} can be derived.
    Since $\bm{x}_{\mathcal{I} } \in \mathbb{R}^{|\mathcal{I} |}_{+\downarrow}$, it holds that $x_n \geq x_{n+1}$,
    which implies (\ref{s:eq:theta_inc}).
    Since $\mathcal{I} $ satisfies condition $\sharp$ by the assumption, it holds by (\ref{s:eq:C}) that
    \begin{align}
         m_{\mathcal{I} }\Big(1-\frac{\delta}{\delta +1}\theta_p\Big) \leq m_{\mathcal{I} },
    \end{align}
    \begin{align}
          m_{\mathcal{I} } \Big(1-\frac{\delta}{\delta +1}\theta_q\Big) \geq \frac{1}{\delta +1} m_{\mathcal{I} },
    \end{align}
    from which it follows that
    \begin{align}
        0 \leq \theta_p \leq \theta_q \leq 1,
    \end{align}
    and thus (\ref{s:eq:theta_range}) holds.
    \end{proof}}

{\begin{appclaim}\label{s:claim:6}
        Assume that $\mathcal{I}\coloneqq \overline{p,q}$ satisfies condition \( \sharp \).
        \begin{enumerate}
        \item[(a)] If ${}_{[-1]}\mathcal{I} \supseteq \mathcal{I}_\mathrm{core}$, then $m_{\mathcal{I}} \leq m_{{}_{[-1]}\mathcal{I}}$.
        \item[(b)] If $\mathcal{I}_{[-1]}\supseteq \mathcal{I}_\mathrm{core}$, then $m_{\mathcal{I}_{[-1]}} \leq m_{\mathcal{I}}$.
        \end{enumerate}
    \end{appclaim}}
{\begin{proof}[{Proof of Claim~\ref{s:claim:6}}]
        \label{s:proof:claim4}(a) Substituting $\bm{x}_{{}_{[-1]}\mathcal{I}}$ into (\ref{eq:def_of_m_i}) yields
        \begin{align}
            m_{{}_{[-1]}\mathcal{I}} \coloneqq& \frac{\sum_{n\in {}_{[-1]}\mathcal{I}} x_n}{|{}_{[-1]}\mathcal{I}|-\frac{\delta}{\delta+1}n_w({}_{[-1]}\mathcal{I})}\notag \\
            =&\frac{|\mathcal{I}|m_{\mathcal{I}}-\frac{\delta}{\delta+1}n_w(\mathcal{I})m_{\mathcal{I}}-x_p}{|{}_{[-1]}\mathcal{I}|-\frac{\delta}{\delta+1}n_w({}_{[-1]}\mathcal{I})}.
        \end{align}
        Since $|\mathcal{I}|=|{}_{[-1]}\mathcal{I}|+1$ and $n_w(\mathcal{I}) = n_w({}_{[-1]}\mathcal{I})$ (note that $p\leq N_{\rm a}-1$ by ${}_{[-1]}\mathcal{I}\supseteq \mathcal{I}_\mathrm{core}$), it follows that
        \begin{align}
            m_{{}_{[-1]}\mathcal{I}} =& m_{\mathcal{I}} + \frac{m_{\mathcal{I}}-x_p}{|{}_{[-1]}\mathcal{I}|-\frac{\delta}{\delta+1}n_w({}_{[-1]}\mathcal{I})} \notag \\
            \geq& m_{\mathcal{I}},
        \end{align}
        where the inequality holds because 
        \[|{}_{[-1]}\mathcal{I}|-\frac{\delta}{\delta+1}n_w({}_{[-1]}\mathcal{I})> 0\] and $ x_p\leq m_{\mathcal{I}}. $    
        (b) Likewise, substituting $\bm{x}_{\mathcal{I}_{[-1]}}$ into (\ref{eq:def_of_m_i}) yields
        \begin{align}
            m_{\mathcal{I}_{[-1]}} \coloneqq& \frac{\sum_{n\in \mathcal{I}_{[-1]}} x_n}{|\mathcal{I}_{[-1]}|-\frac{\delta}{\delta+1}n_w(\mathcal{I}_{[-1]})}\notag \\
            =&\frac{|\mathcal{I}|m_{\mathcal{I}}-\frac{\delta}{\delta+1}n_w(\mathcal{I})m_{\mathcal{I}}-x_q}{|\mathcal{I}_{[-1]}|-\frac{\delta}{\delta+1}n_w(\mathcal{I}_{[-1]})}.
        \end{align}
        Since $|\mathcal{I}|=|\mathcal{I}_{[-1]}|+1$ and $n_w(\mathcal{I}) = n_w(\mathcal{I}_{[-1]})+1$ (note that $q\geq N_{\rm a}+2$ by $\mathcal{I}_{[-1]}\supseteq \mathcal{I}_\mathrm{core}$), it follows that
        \begin{align}
            m_{\mathcal{I}_{[-1]}} =& m_{\mathcal{I}} + \frac{\frac{1}{\delta+1}m_{\mathcal{I}}-x_q}{|\mathcal{I}_{[-1]}|-\frac{\delta}{\delta+1}n_w(\mathcal{I}_{[-1]})} \label{s:eq:6_23_2} \\
            \leq& m_{\mathcal{I}},
        \end{align}
        where the inequality holds because 
        \[|\mathcal{I}_{[-1]}|-\frac{\delta}{\delta+1}n_w(\mathcal{I}_{[-1]})> 0\] and $ x_q\geq (1/(\delta+1))m_{\mathcal{I}}$. 
        \end{proof}}
{\begin{proof}[{Proof of Lemma \ref{s:lemma:1}}]
\label{s:proof:deletion}Suppose that $m_{\mathcal{I}}=0$. Then, by \eqref{eq:def_of_m_i}, it can be verified that $\bm{x}_{\mathcal{I}}=\bm{0}$, from which it follows by \eqref{eq:def_of_m_i} that $m_{{}_{[-1]}\mathcal{I}}=0$ and $m_{\mathcal{I}_{[-1]}}=0$.
Since $\bm{x}_{{}_{[-1]}\mathcal{I}}=\bm{0}$ and $m_{{}_{[-1]}\mathcal{I}}=0$, ${}_{[-1]}\mathcal{I}$ 
trivially satisfies condition $\sharp$.
In an analogous way, one can show that $\mathcal{I}_{[-1]}$ satisfies condition $\sharp$.
Suppose now that $m_{\mathcal{I}}>0$.
In this case, by Claim \ref{s:claim:5}, one can define $\theta_n$ by \eqref{s:eq:theta}.
Under this definition, since $[\bm{w}_{\mathcal{I}}]_{1}=0$, we have
    \begin{align}\label{s:eq:n_w_eq_l}
    n_w({}_{[-1]}\mathcal{I})=n_w(\mathcal{I})=\displaystyle\sum_{n\in \mathcal{I}}\theta_n=\sum_{n \in {}_{[-1]}\mathcal{I}} \theta_n +\theta_p.
    \end{align} 
    Likewise, since $[\bm{w}_{\mathcal{I}}]_{|\mathcal{I}|}=w$, we have
    \begin{align}\label{s:eq:n_w_eq_r}
        n_w(\mathcal{I}_{[-1]})+1=n_w(\mathcal{I})=\sum_{n\in \mathcal{I}}\theta_n=\sum_{n \in \mathcal{I}_{[-1]}} \theta_n +\theta_q.
    \end{align}
We will prove the following:\\
\textbf{(i)} Case of \( 1 \leq p \leq N_{\rm a} - 1 \), \( q \geq N_{\rm a} + 2 \):\\
In this case, we have $n_0(\mathcal{I}) \geq 2$ and $n_w(\mathcal{I}) \geq 2$, and hence $n_0({}_{[-1]}\mathcal{I}) \geq 1$ and $n_w(\mathcal{I}_{[-1]}) \geq 1$ so that ${}_{[-1]}\mathcal{I} \supseteq \mathcal{I}_{\mathrm{core}}$ and $\mathcal{I}_{[-1]} \supseteq \mathcal{I}_{\mathrm{core}}$.

\textbf{(i-a)} \( {}_{[-1]}\mathcal{I} \) always satisfies condition \( \sharp_1 \).

\textbf{(i-b)} \( {}_{[-1]}\mathcal{I} \) satisfies condition \(
  \sharp_2 \) under the following inequality:
\begin{align}
    (|\mathcal{I}| - 1)\theta_{q} + \theta_p \leq |\mathcal{I}| - 1. \label{s:eq:cond200}
\end{align}

\textbf{(i-c)} \( \mathcal{I}_{[-1]} \) satisfies condition \( \sharp_1
  \) under the following inequality:
\begin{align}
    (|\mathcal{I}| - 1)\theta_{q} + \theta_p \geq |\mathcal{I}| - 1. \label{s:eq:cond200_2}
\end{align}

\textbf{(i-d)} \( \mathcal{I}_{[-1]} \) always satisfies condition \( \sharp_2 \).\\
\textbf{(ii)} Case of $p=N_{\rm a}$, \( q \geq N_{\rm a} + 2 \):\\
In this case, we have $n_w(\mathcal{I}) \geq 2$, and hence $n_w(\mathcal{I}_{[-1]}) \geq 1$ so that $\mathcal{I}_{[-1]} \supseteq \mathcal{I}_{\mathrm{core}}$.

\textbf{(ii-a)}  \( \mathcal{I}_{[-1]} \) always satisfies condition $\sharp_1$

\textbf{(ii-b)} \( \mathcal{I}_{[-1]} \) always satisfies condition $\sharp_2$\\
\textbf{(iii)} Case of \( 1 \leq p \leq N_{\rm a} - 1 \), \( q = N_{\rm a} + 1 \):\\
In this case, we have $n_0(\mathcal{I}) \geq 2$, and hence $n_0({}_{[-1]}\mathcal{I}) \geq 1$ so that ${}_{[-1]}\mathcal{I} \supseteq \mathcal{I}_{\mathrm{core}}$.

\textbf{(iii-a)} $ {}_{[-1]}\mathcal{I} $ always satisfies condition $\sharp_1$.

\textbf{(iii-b)} $ {}_{[-1]}\mathcal{I} $ always satisfies condition $\sharp_2$.\\
\textbf{Proof of (i-a):}
Since $\mathcal{I}$ satisfies condition $\sharp_1$, it holds that
\begin{align}
    x_p\leq m_{\mathcal{I}},
\end{align}
from which, together with $x_{p}\geq x_{p+1}$ and Claim~\ref{s:claim:6}(a), it follows that
\begin{align}
    x_{p+1} \leq m_{{}_{[-1]}\mathcal{I}}.
\end{align}
Therefore, ${}_{[-1]}\mathcal{I}$ satisfies condition $\sharp_1$.\\
\textbf{Proof of (i-b):}
By Claim \ref{s:claim:6}(a), it holds that
\begin{align}
    &n_w(\mathcal{I})m_{\mathcal{I}} + n_0({}_{[-1]}\mathcal{I})m_{{}_{[-1]}\mathcal{I}} \geq |{}_{[-1]}\mathcal{I}|m_{\mathcal{I}},
\end{align}
from which it follows by \eqref{s:eq:card_I} that
\begin{align}
    \eqref{s:eq:cond200} &\Rightarrow |{}_{[-1]}\mathcal{I}|m_{\mathcal{I}}\theta_{q} + m_{\mathcal{I}}\theta_p (\leq |{}_{[-1]}\mathcal{I}|m_{\mathcal{I}})\notag \\
    &\leq n_w(\mathcal{I})m_{\mathcal{I}} + n_0({}_{[-1]}\mathcal{I})m_{{}_{[-1]}\mathcal{I}} \notag\\
    \Leftrightarrow &|{}_{[-1]}\mathcal{I}|\frac{\delta}{\delta + 1}m_{\mathcal{I}}\theta_{q} - \frac{\delta}{\delta + 1}(n_w(\mathcal{I})-\theta_p)m_{\mathcal{I}}\notag \\
    &\leq \frac{\delta}{\delta + 1}n_0({}_{[-1]}\mathcal{I})m_{{}_{[-1]}\mathcal{I}}. \label{s:eq:126}
\end{align}
Applying \eqref{s:eq:n_w_eq_l} to \eqref{s:eq:126} yields
\begin{align}
 &-|{}_{[-1]}\mathcal{I}|m_{\mathcal{I}}\left( 1- \frac{\delta}{\delta + 1}\theta_{q}\right) + \displaystyle\sum_{n\in{}_{[-1]}\mathcal{I}}m_{\mathcal{I}} \left(1- \frac{\delta}{\delta + 1}\theta_n\right) \notag \\
    &\leq \frac{\delta}{\delta + 1}n_0({}_{[-1]}\mathcal{I})m_{{}_{[-1]}\mathcal{I}}. \label{s:eq:127}
\end{align}
Substituting (\ref{s:eq:C}) into \eqref{s:eq:127} yields 
\begin{align}\label{s:eq:513_2}
 &-|{}_{[-1]}\mathcal{I}|x_q + \displaystyle\sum_{n\in{}_{[-1]}\mathcal{I}}x_n 
    \leq \frac{\delta}{\delta + 1}n_0({}_{[-1]}\mathcal{I})m_{{}_{[-1]}\mathcal{I}}. 
\end{align}
Letting $\mathcal{I}\coloneqq {}_{[-1]}\mathcal{I}$ in Claim~\ref{s:claim:cond_another}, \eqref{s:eq:513_2} suggests that ${}_{[-1]}\mathcal{I}$ satisfies condition $\sharp_2$.\\
\textbf{Proof of (i-c):}
Since \(  (|\mathcal{I}| - 1)^2 \geq|\mathcal{I}| - 1\geq n_w(\mathcal{I})\) and \( \theta_{q} \leq 1 \) by \eqref{s:eq:theta_range}, it holds that
\begin{align}
    &(|\mathcal{I}| - 1)^2(1 - \theta_{q}) \geq n_w(\mathcal{I})(1 - \theta_{q}). \label{s:eq:333}
\end{align}
Combining (\ref{s:eq:cond200_2}) and (\ref{s:eq:333}) yields
\begin{align}
      &(|\mathcal{I}| - 1)\theta_p \geq n_w(\mathcal{I})(1 - \theta_{q}) \notag \\
    \Leftrightarrow &(|\mathcal{I}| \!-\! 1)\theta_p \!+\! \theta_{q} 
    \!\geq\! 1\! +\! (n_w(\mathcal{I}) \!-\! 1)\!(1\! -\! \theta_{q}). \label{s:eq:444}
\end{align}
Meanwhile, it can readily be verified by $|\mathcal{I}|-1\geq n_w(\mathcal{I})$ that
\begin{align}\label{s:eq:6_29_1}
    \frac{\delta}{(|\mathcal{I}| - 1)(\delta + 1) - \delta(n_w(\mathcal{I}) - 1)} \leq 1.
\end{align}
Since $\mathcal{I}_{[-1]}\supseteq\mathcal{I}_\mathrm{core}$, \eqref{s:eq:6_23_2} holds. Substituting \eqref{s:eq:C} into \eqref{s:eq:6_23_2}, we have
\begin{align}
    m_{\mathcal{I}_{[-1]}} \!&=m_{\mathcal{I}} + \frac{\frac{1}{\delta+1}m_{\mathcal{I}}-(m_{\mathcal{I}}-\frac{\delta}{\delta+1}m_{\mathcal{I}}\theta_q)}{|\mathcal{I}_{[-1]}|-\frac{\delta}{\delta+1}n_w(\mathcal{I}_{[-1]})} \notag \\
    &=m_{\mathcal{I}} - \frac{\delta (1-\theta_q )m_{\mathcal{I}}}{|\mathcal{I}_{[-1]}|(\delta+1)-\delta n_w(\mathcal{I}_{[-1]})}\notag \\
    &=m_{\mathcal{I}} - \frac{\delta (1-\theta_q )m_{\mathcal{I}}}{(|\mathcal{I}|-1)(\delta+1)-\delta (n_w(\mathcal{I})-1)}, \label{s:eq:15_r}
\end{align}
where the third equality is due to \eqref{s:eq:n_w_eq_r}.
By \eqref{s:eq:6_29_1} and \eqref{s:eq:15_r}, it can be verified that
\begin{align}
    \eqref{s:eq:444} \!\!\Rightarrow  &
        (|\mathcal{I}|-1)\theta_{p} + \theta_{q} \geq 1+ (n_w(\mathcal{I})-1)\notag \\
        &\underbrace{\frac{\delta (1-\theta_{q})}{(|\mathcal{I}|-1)(\delta+1)-\delta(n_w(\mathcal{I})-1)}}_{\leq 1-\theta_{q}} \notag\\
    \!\!\Leftrightarrow &
        (|\mathcal{I}|-1)\theta_{p} + \theta_{q} \geq n_w(\mathcal{I})\!-\! (n_w(\mathcal{I})\!-\!1)\notag \\
        &\Big(1-\!\frac{\delta (1\!-\!\theta_{q})}{(|\mathcal{I}|\!-\!1)(\delta\!+\!1)\!-\!\delta(n_w(\mathcal{I})\!-\!1)}\Big). \notag \\
        \Leftrightarrow &(|\mathcal{I}| - 1)\frac{\delta}{\delta + 1}m_{\mathcal{I}}\theta_p - \frac{\delta}{\delta \!+\! 1}(n_w(\mathcal{I})-\theta_q)m_{\mathcal{I}} \notag \\
    &\geq -\frac{\delta}{\delta + 1}(n_w(\mathcal{I}) - 1)m_{\mathcal{I}_{[-1]}}. \label{s:eq:132}
\end{align}
Using \eqref{s:eq:card_I} and \eqref{s:eq:n_w_eq_r}, we have 
\begin{align}
    \eqref{s:eq:132}\Leftrightarrow &-|\mathcal{I}_{[-1]}|m_{\mathcal{I}}\left(1 - \frac{\delta}{\delta + 1}\theta_p\right) \notag \\
    &+ \displaystyle\sum_{n\in \mathcal{I}_{[-1]}}m_{\mathcal{I}}\left(1 - \frac{\delta}{\delta + 1}\theta_n\right) \notag\\
    &\geq -\frac{\delta}{\delta + 1}n_w(\mathcal{I}_{[-1]})m_{\mathcal{I}_{[-1]}}. \label{s:eq:133}
\end{align}
Substituting (\ref{s:eq:C}) into (\ref{s:eq:133}) yields 
\begin{align}
    -|\mathcal{I}_{[-1]}|x_p + \displaystyle\sum_{n\in \mathcal{I}_{[-1]}}x_n \geq -\frac{\delta}{\delta + 1}n_w(\mathcal{I}_{[-1]})m_{\mathcal{I}_{[-1]}}. \label{s:eq:513_3}
\end{align}
Letting $\mathcal{I}\coloneqq \mathcal{I}_{[-1]}$ in Claim~\ref{s:claim:cond_another}, \eqref{s:eq:513_3} suggests that $\mathcal{I}_{[-1]}$ satisfies condition $\sharp_1$.\\
\textbf{Proof of (i-d):}
Since $\mathcal{I}$ satisfies condition $\sharp_2$, it holds that
\begin{align}
    x_q\geq \frac{1}{\delta+1}m_{\mathcal{I}},
\end{align}
from which combining $x_{q-1}\geq x_{q}$ and Claim~\ref{s:claim:6}(b) yields
\begin{align}
    x_{q-1} \geq \frac{1}{\delta+1}m_{\mathcal{I}_{[-1]}}.
\end{align}
Therefore, $\mathcal{I}_{[-1]}$ satisfies condition $\sharp_2$.\\
\textbf{Proof of (ii-a):} 
In this case, we have $\bm{w}_{\mathcal{I}} = [0, w\bm{1}_{|\mathcal{I}|-1}^{\top}]^\top $, and thus noting that \eqref{s:eq:theta_inc} and \eqref{s:eq:sum_theta}, we obtain 
\begin{align}
    n_w(\mathcal{I})\!=\!|\mathcal{I}| \!-\! 1 \!=\! \theta_p\!+\!\displaystyle\sum_{n\in\mathcal{I}\setminus\{p\}} \theta_n \!\leq\! \theta_p \!+\! (|\mathcal{I}|-1)\theta_{q} \!\Rightarrow\! \eqref{s:eq:cond200_2}.
\end{align}
Hence, in an analogous way to the proof of (i-c), one can verify that $\mathcal{I}_{[-1]}$ satisfies condition $\sharp_1$.\\
\textbf{Proof of (ii-b):}
The assertion can be verified in the same way as the proof of (i-d).\\
\textbf{Proof of (iii-a):}
The assertion can be verified in the same way as the proof of (i-a).\\
\textbf{Proof of (iii-b):}
In this case, we have \( \bm{w}_{\mathcal{I}} = [\bm{0}_{|\mathcal{I}|-1}^{\top}, w]^\top \), and thus
\begin{equation}
    \displaystyle\sum_{n\in\mathcal{I}} \theta_n = n_w(\mathcal{I}) = 1. \label{s:eq:1}
\end{equation}
Noting that \eqref{s:eq:theta_inc} and (\ref{s:eq:1}), we obtain
\begin{align}
    1- \theta_{q} =& \displaystyle\sum_{n\in\mathcal{I}\setminus\{q\}} \theta_n \geq (|\mathcal{I}|-1)\theta_p \notag \\
    \geq& \frac{1}{|\mathcal{I}|-1}\theta_p \Rightarrow \eqref{s:eq:cond200}. \label{s:eq:139}
\end{align}
Hence, in an analogous way to the proof of (i-b), one can verify that ${}_{[-1]}\mathcal{I}$ satisfies condition $\sharp_2$.
\end{proof}}

{\begin{proof}[{Proof of Theorem~\ref{thm:condition_sharp}}]\label{m:proof:theorem1}
The equivalence among (i) -- (iii) is due to the definition of
 $\mathcal{I}_{\bm{m}^*}$ and Lemma~\ref{s:lemma:m_monotone}.
\par\smallskip
{
\noindent(iv) $\Leftrightarrow$ (v).
It can be verified first that
$m_{\mathcal{I}_{\mathrm{core}}} = ((\delta+1)/(\delta+2)) (x_{N_{\rm
 a}}+x_{N_{\rm a}+1})$.
Then, substituting it into the two inequalities of condition $\sharp$
gives $(\sharp_1)~\Leftrightarrow {\rm (v)} ~\Leftrightarrow (\sharp_2)$,
thus establishing the {equivalence} between (iv) and (v).
}
\par\smallskip
\noindent(iii) $\Rightarrow$ (iv).
Assume that $m^*_{N_{\rm a}}=m^*_{N_{\rm a}+1}$, (i.e., $\mathcal{I}_{\bm{m}^*}\neq\varnothing$.) 
By Proposition~\ref{s:PROP:PROP_condition},
$\mathcal{I}_{\bm{m}^*}$
satisfies condition $\sharp$.
Suppose that $\mathcal{I}_{\bm{m}^*} = \mathcal{I}_{\mathrm{core}}$.
Then, the claim follows immediately.
Suppose now that $\mathcal{I}_{\bm{m}^*} \neq \mathcal{I}_{\mathrm{core}}$,
i.e., $\mathcal{I}_{\bm{m}^*}\supsetneq \mathcal{I}_{\mathrm{core}}$.
Since $\bm{m}^*\in\mathbb{R}^N_{+\downarrow}$ (Lemma~\ref{s:lemma:m_monotone}), $\mathcal{I}_{\bm{m}^*}$ is an interval.
Let $\mathcal{I}_{\bm{m}^*}=\overline{p^*,q^*}$ for $p^*\in\overline{1,N_{\rm a}}$ and
$q^*\in\overline{N_{\rm a}+1,N}$.
Then, Lemma~\ref{s:lemma:1} implies that at least one of the proper subsets $\overline{p^*+1,q^*}$ or
$\overline{p^*,q^*-1}$ of $\mathcal{I}_{\bm{m}^*}$
satisfies condition $\sharp$.
Note here that such a subset that satisfies condition $\sharp$ still includes
$\mathcal{I}_{\mathrm{core}}$ by the definition of condition $\sharp$.
Hence, repeating this process eventually reaches
 $\mathcal{I}_{\mathrm{core}}$, 
which therefore satisfies condition $\sharp$.

\smallskip
\noindent(iv) $\Rightarrow$ (iii).
We prove the claim by showing the contraposition:
$m^*_{N_{\rm a}}\neq m^*_{N_{\rm a}+1} \Rightarrow
\mathcal{I}_{\mathrm{core}} \text{ fails to satisfy condition } \sharp$.
Assume that $m^*_{N_{\rm a}}\neq m^*_{N_{\rm a}+1}$
($\Leftrightarrow\mathcal{I}_{\bm{m}^*}=\varnothing$).
Then, since $m^*_{N_{\rm a}} \ge m^*_{N_{\rm a}+1}$
by Lemma~\ref{s:lemma:m_monotone}, 
it can immediately be verified that
\begin{align}
&m^*_{N_{\rm a}} > m^*_{N_{\rm a}+1} \notag\\
\Leftrightarrow\ &(\delta+2)m^*_{N_{\rm a}} > (\delta+1)m^*_{N_{\rm a}} + m^*_{N_{\rm a}+1} \notag\\
\Leftrightarrow\ &m^*_{N_{\rm a}} >
\frac{(\delta+1)m^*_{N_{\rm a}} + m^*_{N_{\rm a}+1}}{\delta+2}.
\label{s:eq:1219_1}
\end{align}
On the other hand, since $\mathcal{I}_{\bm{m}^*}=\varnothing$,
Proposition~\ref{s:PROP:independ} implies that
\begin{align}\label{s:eq:1219_2}
m^*_{N_{\rm a}} = x_{N_{\rm a}},
\quad
m^*_{N_{\rm a}+1} = (\delta+1)x_{N_{\rm a}+1}.
\end{align}
Substituting \eqref{s:eq:1219_2} into \eqref{s:eq:1219_1} yields
\begin{align}\label{s:eq:1219_ineq}
x_{N_{\rm a}} >
\frac{(\delta+1)\big(x_{N_{\rm a}} + x_{N_{\rm a}+1}\big)}{\delta+2}.
\end{align}
Because $|\mathcal{I}_{\mathrm{core}}|=2$ and
$n_w(\mathcal{I}_{\mathrm{core}}) = 1$,
letting $\mathcal{I} := \mathcal{I}_{\mathrm{core}}$
in \eqref{eq:def_of_m_i} yields
\begin{align}
\label{s:eq:1219_3}
m_{\mathcal{I}_{\mathrm{core}}}
&= \frac{(\delta+1)\big(x_{N_{\rm a}} + x_{N_{\rm a}+1}\big)}{2(\delta+1)-\delta}\notag\\
&= \frac{(\delta+1)\big(x_{N_{\rm a}} + x_{N_{\rm a}+1}\big)}{\delta+2}.
\end{align}
Combining \eqref{s:eq:1219_ineq} with \eqref{s:eq:1219_3} gives
\begin{align}
x_{N_{\rm a}} > m_{\mathcal{I}_{\mathrm{core}}},
\end{align}
which violates condition~$\sharp_1$. 
This means that $\mathcal{I}_{\mathrm{core}}$ fails to satisfy
condition $\sharp$.
\end{proof}}

\setcounter{appnum}{4}

 \setcounter{equation}{0}
 \renewcommand{\theequation}{\Alph{appnum}.\arabic{equation}}
 \setcounter{PROP}{0}
 \renewcommand{\thePROP}{\Alph{appnum}.\arabic{PROP}}
 \setcounter{LEM}{0}
 \renewcommand{\theLEM}{\Alph{appnum}.\arabic{LEM}}
 \setcounter{appclaim}{0}
 \renewcommand{\theappclaim}{\Alph{appnum}.\arabic{appclaim}}
 \setcounter{definition}{0}
 \renewcommand{\thedefinition}{\Alph{appnum}.\arabic{definition}}

\section{Proofs of Theorems~\ref{thm:im} and~\ref{thm:main}}
\label{s:sec:proofs_theorems23}

We present the proofs of Theorems~\ref{thm:im} and~\ref{thm:main} to justify Algorithms~\ref{alg:judge2} and~\ref{alg:prox}.
We first prove Theorem~\ref{thm:im},
where further technical developments are needed with the new notions of
{\em locally/globally maximal subset}.
We then prove Theorem~\ref{thm:main}, which follows by combining the results presented already
(Theorems~\ref{thm:condition_sharp} and~\ref{thm:im}, Propositions~\ref{s:PROP:prop1} and~\ref{s:PROP:independ}, Proposition~\ref{PROP:new_1}, and Lemma~\ref{LEM:eROWL_order}).

  \subsection{Proof of Theorem \ref{thm:im}:
Justification of Algorithm~\ref{alg:judge2}}\label{s:subsec:find_ind}

We assume in this subsection that $\bm{x}\in\mathbb{R}^N_{+\downarrow}$, Assumption~\ref{asm:large-w} is satisfied, and $\mathcal{I}_{\bm{m}^*} \neq
\varnothing$,
and thus that 
$\mathcal{I}_\mathrm{core}$ satisfies condition $\sharp$ 
(Theorem \ref{thm:condition_sharp}).
Let us recall the discussions given under Proposition \ref{s:PROP:PROP_condition}.
The idea was the following: start from 
$\mathcal{I}_\mathrm{core}$, and
add an adjacent element one by one
in a way that condition $\sharp$ remains satisfied
--- and hopefully one may eventually reach
$\mathcal{I}_{\bm{m}^*}$ which always satisfies condition $\sharp$
(Proposition \ref{s:PROP:PROP_condition}).

This incremental algorithm always
ends up with $\mathcal{I}_{\bm{m}^*}$; i.e., 
the algorithm always reaches $\mathcal{I}_{\bm{m}^*}$ and stops.
To prove this, we introduce two notions of maximality with regard to subsets of
$\overline{1,N}$ satisfying condition $\sharp$.

{\begin{definition}[{Global maximality}]\label{s:def:global}
We say that a subset $(\varnothing \neq)\mathcal{I} \subset \overline{1,N}$ is globally maximal w.r.t. condition $\sharp$ (or we simply say that it is 
globally maximal for short) if (i) $\mathcal{I}$ satisfies condition $\sharp$ and (ii) none of its supersets $(\mathcal{I} \subsetneq) \tilde{\mathcal{I}} \subset \overline{1,N}$ satisfies condition $\sharp$.
\end{definition}}
{\begin{definition}[{Local maximality}]\label{s:def:local}
We say that $(\varnothing \neq)\mathcal{I}\coloneqq
 \overline{p,q}\subset \overline{1,N}$ is locally maximal
 w.r.t. condition $\sharp$ (or locally maximal for short) if 
(i) $\mathcal{I}$ satisfies condition $\sharp$ and
(ii) neither $\overline{p-1,q}$ (if $p\geq 2$) nor $\overline{p,q+1}$ 
(if $q\leq N-1$) satisfies condition $\sharp$.
\end{definition}}

The following lemma ensures that the algorithm stops if
the algorithm reaches \(\mathcal{I}_{\bm{m}^*}\).

{\begin{LEM}[{Maximality of \(\mathcal{I}_{\bm{m}^*}\)}]
\label{s:lemma:maximality}
Assume that $\mathcal{I}_{\bm{m}^*} \neq \varnothing$.
Then, \(\mathcal{I}_{\bm{m}^*}\) is locally maximal.
To be more specific,
let $\mathcal{I}_{\bm{m}^*} \coloneqq \overline{p^*,q^*}$, where 
$p^*\in \overline{1,N_{\rm a}}$ and $q^*\in \overline{N_{\rm a}+1,N}$.
  Then,  the following properties hold.
    {\begin{enumerate}
 \item[{(a)}] Suppose that $p^*\geq2$. Then, $\overline{p^*-1,q^*}$ fails to satisfy condition $\sharp_1$.
 \item[{(b)}] Suppose that $q^*\leq N-1$. Then, $\overline{p^*,q^*+1}$ fails to satisfy condition $\sharp_2$.
\end{enumerate}}
\end{LEM}}
{\begin{proof}
    \noindent\label{s:proof:maximality}\textbf{Proof of (a):}
    We show that $x_{p^*-1} > m_{\overline{p^*-1,q^*}}$.
    By Lemma~\ref{s:lemma:m_monotone}, it holds that
    \begin{align}
        m^*_{p^*-1} > m^*_{\mathcal{I}_{\bm{m}^*}}. \label{s:eq:m_k-1_m_star}
    \end{align}
    On the other hand, since $w_{p^*-1}=0(\Leftarrow w_{p^*}=0)$, Proposition~\ref{s:PROP:independ} implies $ m^*_{p^*-1} = x_{p^*-1}$, and thus we have
    \begin{align}
        x_{p^*-1} > m^*_{\mathcal{I}_{\bm{m}^*}}. \label{s:eq:x_k-1_m_star}
    \end{align}
    As $w_{p^*-1}=0$ implies $n_w(\overline{p^*-1,q^*})=n_w({\mathcal{I}_{\bm{m}^*}})$, it can be verified that (see \eqref{eq:def_of_m_i})
    \begin{align}
        m_{\overline{p^*-1,q^*}} = \frac{(\delta+1)\bigg(x_{p^*-1} + \displaystyle\sum_{n\in \mathcal{I}_{\bm{m}^*}} x_n\bigg)}{(|\mathcal{I}_{\bm{m}^*}|+1)(\delta+1) - \delta n_w(\mathcal{I}_{\bm{m}^*})} \geq 0, \label{s:eq:m_k-1_l}
    \end{align}
    where the strict positivity of the denominator can be verified straightforwardly.
    Here, a simple manipulation of \eqref{s:eq:m_2} yields
    \begin{align}
        \displaystyle\sum_{n\in \mathcal{I}_{\bm{m}^*}} x_n = \frac{|\mathcal{I}_{\bm{m}^*}|(\delta+1)-\delta n_w(\mathcal{I}_{\bm{m}^*})}{(\delta+1)} m^*_{\mathcal{I}_{\bm{m}^*}}. \label{s:eq:sum_x_m_star}
    \end{align}
    Substituting (\ref{s:eq:sum_x_m_star}) into (\ref{s:eq:m_k-1_l}) yields
    \begin{align}
        m_{\overline{p^*-1,q^*}}\! = \!\frac{(\delta\!+\!1)x_{p^*-1} \!+\! \big(|\mathcal{I}_{\bm{m}^*}|(\delta\!+\!1)\!-\!\delta n_w(\mathcal{I}_{\bm{m}^*})\big)m^*_{\mathcal{I}_{\bm{m}^*}}}{(|\mathcal{I}_{\bm{m}^*}|+1)(\delta+1) - \delta n_w(\mathcal{I}_{\bm{m}^*})}, \label{s:eq:m_k-1_l_2}
    \end{align}
    from which it follows that
    \begin{align}
       &x_{p^*-1} - m_{\overline{p^*-1,q^*}} \notag\\
       = &\frac{\big(|\mathcal{I}_{\bm{m}^*}|(\delta\!+\!1)\!-\!\delta n_w(\mathcal{I}_{\bm{m}^*})\big)\big(x_{p^*-1} - m^*_{\mathcal{I}_{\bm{m}^*}}\big)}{(|\mathcal{I}_{\bm{m}^*}|+1)(\delta+1) - \delta n_w(\mathcal{I}_{\bm{m}^*})} > 0, \label{s:eq:x_k-1_m_k-1_l}
    \end{align}
    where the inequality follows from (\ref{s:eq:x_k-1_m_star}).
    Hence, $\overline{p^*-1,q^*}$ fails to satisfy condition~$\sharp_1$.\\
    \textbf{Proof of (b):}
    We show that $x_{q^*+1} < \frac{1}{\delta+1} m_{\overline{p^*,q^*+1}}$.
    By Lemma~\ref{s:lemma:m_monotone}, it holds that
    \begin{align}
        m^*_{q^*+1} < m^*_{\mathcal{I}_{\bm{m}^*}}. \label{s:eq:m_k_l+1_m_star}
    \end{align}
    On the other hand, since $w_{q^*+1}=w(\Leftarrow w_{q^*}=w)$, Proposition~\ref{s:PROP:independ} implies {$m^*_{q^*+1} = (\delta+1)x_{q^*+1}$}, and thus we have
    \begin{align}
        (\delta+1)x_{q^*+1} < m^*_{\mathcal{I}_{\bm{m}^*}}. \label{s:eq:x_l+1_m_star}
    \end{align}
    As $w_{q^*+1}=w$ implies $n_w(\overline{p^*,q^*+1})=n_w({\mathcal{I}_{\bm{m}^*}})+1$,
    it can be verified that (see \eqref{eq:def_of_m_i})
    \begin{align}
        m_{\overline{p^*,q^*+1}} = \frac{(\delta+1)\bigg(x_{q^*+1} + \displaystyle\sum_{n\in \mathcal{I}_{\bm{m}^*}} x_n\bigg)}{(|\mathcal{I}_{\bm{m}^*}|+1)(\delta+1) - \delta (n_w(\mathcal{I}_{\bm{m}^*})+1)} \geq 0. \label{s:eq:m_k_l+1}
    \end{align}
    Substituting (\ref{s:eq:sum_x_m_star}) into (\ref{s:eq:m_k_l+1}) yields
    \begin{align}
        m_{\overline{p^*,q^*+1}} \!=\! \frac{(\delta\!+\!1)x_{q^*+1} \!+\! \big(|\mathcal{I}_{\bm{m}^*}|(\delta\!+\!1)\!-\!\delta n_w(\mathcal{I}_{\bm{m}^*})\big)m^*_{\mathcal{I}_{\bm{m}^*}}}{(|\mathcal{I}_{\bm{m}^*}|+1)(\delta+1) - \delta (n_w(\mathcal{I}_{\bm{m}^*})+1)}, \label{s:eq:m_k_l+1_2}
    \end{align}
    from which it follows that
    \begin{align}
        &m_{\overline{p^*,q^*+1}} - (\delta+1)x_{q^*+1} \notag\\
        =& \frac{\big(|\mathcal{I}_{\bm{m}^*}|(\delta\!+\!1)\!-\!\delta n_w(\mathcal{I}_{\bm{m}^*})\big)(m^*_{\mathcal{I}_{\bm{m}^*}}\!-\!(\delta\!+\!1)x_{q^*+1})}{(|\mathcal{I}_{\bm{m}^*}|+1)(\delta+1) - \delta (n_w(\mathcal{I}_{\bm{m}^*})+1)} \!>\! 0, \label{s:eq:m_k_l+1_3}
    \end{align}
    where the inequality follows from (\ref{s:eq:x_l+1_m_star}).
    Hence, $\overline{p^*,q^*+1}$ fails to satisfy condition~$\sharp_2$.
\end{proof}}

The remaining task is to verify that
the algorithm reaches $\mathcal{I}_{\bm{m}^*}$ with no exception.
To do this, we need to show that there exists no other locally maximal
subset.
As will be shown later in Proposition \ref{s:PROP:local_global_coincide}, a locally maximal subset is also 
globally maximal (i.e., the two notions of maximality coincide), 
and $\mathcal{I}_{\bm{m}^*}$ is the unique globally maximal subset.
This will be proved by using the following two lemmas.

{\begin{LEM}
\label{s:lemma:union}
    Given two sets $\mathcal{I}_1$ and $\mathcal{I}_2$ satisfying condition $\sharp$, their union $\mathcal{I}_1 \cup \mathcal{I}_2$ 
    also satisfies condition~$\sharp$.
\end{LEM}}
To prove Lemma~\ref{s:lemma:union}, it suffices to consider the case where $\mathcal{I}_1\not\subseteq\mathcal{I}_2$ and $\mathcal{I}_2\not\subseteq\mathcal{I}_1$. We thus let $\mathcal{I} \coloneqq \overline{p,q} \supseteq \mathcal{I}_\mathrm{core}$, fix $L\in\overline{1,p-1}$ and $R\in\overline{1,N-q}$ arbitrarily, and let $\mathcal{I}_{L} \coloneqq \overline{p-L,p-1}$, $\mathcal{I}_{R} \coloneqq \overline{q+1,q+R}$,
    $\mathcal{I}_1 = {}_{[+L]}\mathcal{I} \coloneqq \mathcal{I} \cup \mathcal{I}_{L} = \overline{p-L,q}$, 
    $\mathcal{I}_2 = \mathcal{I}_{[+R]} \coloneqq \mathcal{I} \cup \mathcal{I}_{R} = \overline{p,q+R}$,
    and $\mathcal{I}_{L,R} \coloneqq {}_{[+L]}\mathcal{I} \cup \mathcal{I}_{[+R]} = \overline{p-L,q+R}$.
     Under these definitions, we have
     \begin{align}\label{ss:eq:i_plus_r}
        |\mathcal{I}| + R = |\mathcal{I}_{[+R]}|,
     \end{align}
     \begin{align}\label{ss:eq:i_plus_l}
        |\mathcal{I}| + L = |{}_{[+L]}\mathcal{I}|.
     \end{align}
     We first present the claims used in the proof.

{\begin{appclaim}\label{ss:claim:9}
         Assume that $m_{\mathcal{I}_{L,R}} > 0$.
         For $\bm{x}_{\mathcal{I}_{L,R}} \in \mathbb{R}^{|\mathcal{I}_{L,R}|}_{+\downarrow}$, let 
         \begin{align}
             \theta_n \coloneqq \frac{(\delta+1) (m_{\mathcal{I}_{L,R}} - x_{n})}{\delta m_{\mathcal{I}_{L,R}}}, \quad \forall n \in \mathcal{I}_{L,R}. \label{ss:eq:def_of_theta}
         \end{align}
         Then, it holds that
         \begin{align}
             x_{n} = m_{\mathcal{I}_{L,R}} \bigg(1 - \frac{\delta}{\delta + 1}\theta_n\bigg), \quad \forall n \in \mathcal{I}_{L,R},
              \label{ss:eq:x_I12}
         \end{align}
         \begin{align}\label{ss:eq:theta_inc2}
         \theta_n \leq \theta_{n+1}, \forall n \in \overline{p-L,q+R-1},
         \end{align}
         \begin{align}
             \displaystyle\sum_{n \in \mathcal{I}_{L,R}} \theta_n &= n_w(\mathcal{I}_{L,R}) = n_w(\mathcal{I}) + R \notag \\
             \Big(&= n_w(\mathcal{I}_{[+R]})=n_w({}_{[+L]}\mathcal{I})+R\notag \\
             &=\displaystyle\sum_{n \in \mathcal{I}_{R}}\theta_n+\displaystyle\sum_{n \in {}_{[+L]}\mathcal{I}}\theta_n 
             =\displaystyle\sum_{n \in \mathcal{I}_{L}}\theta_n+\displaystyle\sum_{n \in \mathcal{I}_{[+R]} }\theta_n\Big)\label{ss:eq:sum_theta2}
         \end{align}
     \end{appclaim}}
{\begin{proof}[{Proof of Claim~\ref{ss:claim:9}}]
    \label{s:proof:claim5}In an analogous way to Claim~\ref{s:claim:5}, the claim follows.
         \end{proof}}

{\begin{appclaim}\label{ss:claim:10}
         Assume that $m_{\mathcal{I}_{L,R}} > 0$.
         For $m_{{}_{[+L]}\mathcal{I}}$ and $m_{\mathcal{I}_{[+R]}}$, it holds that\\
         (i) \[m_{{}_{[+L]}\mathcal{I}} = m_{\mathcal{I}_{L,R}} \left(1- \frac{\delta\bigl(R-\sum\limits_{n \in \mathcal{I}_{R}}\theta_n \bigr)}{|{}_{[+L]}\mathcal{I}|(\delta+1)-\delta n_w({}_{[+L]}\mathcal{I})}\right)\]
         (ii) \[m_{\mathcal{I}_{[+R]}} = m_{\mathcal{I}_{L,R}} \left(1+ \frac{\delta \sum\limits_{n \in \mathcal{I}_{L}}\theta_n}{|\mathcal{I}_{[+R]}|(\delta+1)-\delta n_w(\mathcal{I}_{[+R]})}\right)\]
     \end{appclaim}}
{\begin{proof}[{Proof of Claim~\ref{ss:claim:10}}]
         \label{s:proof:claim6}(i) By Claim \ref{ss:claim:9},
         substituting $\bm{x}_{{}_{[+L]}\mathcal{I}}$ into (\ref{eq:def_of_m_i}) yields
         \begin{align}
             m_{{}_{[+L]}\mathcal{I}} &= \frac{(\delta+1)m_{\mathcal{I}_{L,R}}\displaystyle\sum_{n\in{}_{[+L]}\mathcal{I}}\left(1 - \frac{\delta}{\delta+1}\theta_{n}\right) }{|{}_{[+L]}\mathcal{I}|(\delta+1)-\delta n_w({}_{[+L]}\mathcal{I})}. \label{ss:eq:3121}
         \end{align}
         Combining (\ref{ss:eq:sum_theta2}) and (\ref{ss:eq:3121}) yields
         \begin{align}
             m_{{}_{[+L]}\mathcal{I}} &= \frac{|{}_{[+L]}\mathcal{I}|(\delta \!+\!1)\!-\!\delta \left(n_w(\mathcal{I}_{L,R})-\! \displaystyle\sum_{n \in \mathcal{I}_{R}}\!\theta_n\right)}{|{}_{[+L]}\mathcal{I}|(\delta+1)-\delta n_w({}_{[+L]}\mathcal{I}) }m_{\mathcal{I}_{L,R}} \notag\\
             &= \myscaleleftparen 1 - \frac{\delta \left(R-\displaystyle\sum_{n \in \mathcal{I}_{R}}\theta_n\right)}{|{}_{[+L]}\mathcal{I}|(\delta+1)-\delta n_w({}_{[+L]}\mathcal{I})}\myscalerightparen m_{\mathcal{I}_{L,R}}.
\label{ss:eq:m_Ll}
         \end{align}
         (ii) By Claim \ref{ss:claim:9}, substituting $\bm{x}_{\mathcal{I}_{[+R]}}$ into (\ref{eq:def_of_m_i}) yields
         \begin{align}
             m_{\mathcal{I}_{[+R]}} &= \frac{(\delta+1)m_{\mathcal{I}_{L,R}}\displaystyle\sum_{n\in\mathcal{I}_{[+R]}}\left(1 - \frac{\delta}{\delta+1}\theta_{n}\right) }{|\mathcal{I}_{[+R]}|(\delta+1)-\delta n_w(\mathcal{I}_{[+R]})}. \label{ss:eq:3122}
         \end{align}
         Combining (\ref{ss:eq:sum_theta2}) and (\ref{ss:eq:3122}) yields
         \begin{align}
            m_{\mathcal{I}_{[+R]}} &\!=\! \frac{|\mathcal{I}_{[+R]}|(\delta \!+\!1)\!-\!\delta \left(n_w(\mathcal{I}_{L,R})\!-\! \displaystyle\sum_{n \in \mathcal{I}_{L}}\!\theta_n\right)}{|\mathcal{I}_{[+R]}|(\delta+1)-\delta n_w(\mathcal{I}_{[+R]}) }m_{\mathcal{I}_{L,R}} \notag\\
             &= \left(1 + \frac{\delta \displaystyle\sum_{n \in \mathcal{I}_{L}}\theta_n}{|\mathcal{I}_{[+R]}|(\delta\!+\!1)-\!\delta n_w(\mathcal{I}_{[+R]})}\right)m_{\mathcal{I}_{L,R}}.
              \label{ss:eq:m_Rr}
         \end{align}
         \end{proof}}
     {\begin{proof}[{Proof of Lemma \ref{s:lemma:union}}]

  \label{s:proof:union}Suppose that $m_{\mathcal{I}_{L,R}} = 0$.
     Then, 
     by (\ref{eq:def_of_m_i}), we have $\bm{x}_{\mathcal{I}_{L,R}} = \bm{0}$.
     Since $\bm{x}_{\mathcal{I}_{L,R}}=\bm{0}$ and $m_{\mathcal{I}_{L,R}} = 0$,
 $\mathcal{I}_{L,R}$ satisfies condition $\sharp$.
Suppose now that $m_{\mathcal{I}_{L,R}} > 0$.
  We prove the contraposition: if the union of
  the two sets fails to satisfy condition~$\sharp$, then at least one of
  two sets also fails to satisfy condition~$\sharp$.
     To prove the contrapositive of Lemma \ref{s:lemma:union}, we will prove the following:\\
     Assume that \( \mathcal{I}_{L,R} \) fails to satisfy condition \( \sharp \).\\
     \textbf{(a)} At least one of the following holds:
     \begin{equation}
         \theta_{p-L} < 0, \label{ss:eq:theta_k}
     \end{equation}
     \begin{equation}
         \theta_{q+R} > 1. \label{ss:eq:theta_kN}
     \end{equation}
     \textbf{(b)} Case of $\displaystyle\sum_{n \in \mathcal{I}_{L}} \theta_n < 0$ and 
     $\displaystyle\sum_{n \in \mathcal{I}_{R}} \theta_n \leq R$; In this case, \( {}_{[+L]}\mathcal{I} \) fails to satisfy condition \( \sharp_1 \).\\
     \textbf{(c)} Case of  $\displaystyle\sum_{n \in \mathcal{I}_{L}} \theta_n \geq 0$ and 
     $\displaystyle\sum_{n \in \mathcal{I}_{R}} \theta_n > R$; In this case,  \( \mathcal{I}_{[+R]} \) fails to satisfy condition \( \sharp_2 \).\\
     \textbf{(d)} Case of $\displaystyle\sum_{n \in \mathcal{I}_{L}} \theta_n \geq 0$ and
     $\displaystyle\sum_{n \in \mathcal{I}_{R}} \theta_n \leq R$; In this case,
     
     (i) if $\theta_{p-L} < 0$, then \( {}_{[+L]}\mathcal{I} \) fails to satisfy condition \( \sharp_1 \);
     
     (ii) if $\theta_{q+R} > 1$, then \( \mathcal{I}_{[+R]} \) fails to satisfy condition \( \sharp_2 \).\\
     \textbf{(e)} Case of $\displaystyle\sum_{n \in \mathcal{I}_{L}} \theta_n < 0$ and
     $\displaystyle\sum_{n \in \mathcal{I}_{R}} \theta_n > R$; In this case,
     
     (i) if $0>R - \displaystyle\sum_{n \in \mathcal{I}_{R}} \theta_n \geq \displaystyle\sum_{n \in \mathcal{I}_{L}} \theta_n$, then \( {}_{[+L]}\mathcal{I} \) fails to satisfy condition \( \sharp_1 \);
     
     (ii) if $R - \displaystyle\sum_{n \in \mathcal{I}_{R}} \theta_n < \displaystyle\sum_{n \in \mathcal{I}_{L}} \theta_n<0$, then \( \mathcal{I}_{[+R]} \) fails to satisfy condition \( \sharp_2 \).\\
     \textbf{Proof of (a):}  
     Suppose that \( \mathcal{I}_{L,R} \) fails to satisfy condition \( \sharp_1 \). Then, we have
     \begin{align}\label{ss:eq:7_3_1}
        x_{p-L}>m_{\mathcal{I}_{L,R}}.
     \end{align}
     By \eqref{ss:eq:def_of_theta} and \eqref{ss:eq:7_3_1}, it follows that
     \begin{align}
        \theta_{p-L} = \frac{(\delta+1)(m_{\mathcal{I}_{L,R}}-x_{p-L})}{\delta m_{\mathcal{I}_{L,R}}}<0.
     \end{align}
     Suppose now that \( \mathcal{I}_{L,R} \) fails to satisfy condition \( \sharp_2 \).
      Then, we have
     \begin{align}\label{ss:eq:7_3_2}
        x_{q+R}<\frac{1}{\delta+1}m_{\mathcal{I}_{L,R}}.
     \end{align}
     By \eqref{ss:eq:def_of_theta} and \eqref{ss:eq:7_3_2}, it follows that
     \begin{align}
        \theta_{q+R}-1 &= \frac{(\delta+1)(m_{\mathcal{I}_{L,R}}-x_{q+R})}{\delta m_{\mathcal{I}_{L,R}}}-1\notag \\
        &=\frac{m_{\mathcal{I}_{L,R}}-(\delta+1)x_{q+R}}{\delta m_{\mathcal{I}_{L,R}}}>0.
     \end{align}

     \noindent\textbf{Proof of (b):}  
     By $\displaystyle\sum_{n \in \mathcal{I}_{L}} \theta_n < 0$ and \eqref{ss:eq:theta_inc2}, we have  $\theta_{p-L} < 0$.
     Since \( \displaystyle\sum_{n \in \mathcal{I}_{R}} \theta_n \leq R \)
     and $\theta_{p-L} < 0,$
     it follows that
     \begin{align}
         |{}_{[+L]}\mathcal{I}|\theta_{p-L} + \displaystyle\sum_{n \in \mathcal{I}_{R}}
         \theta_n < R. \label{ss:eq:cond500}
     \end{align}
     By Claim \ref{ss:claim:10}-(i) and \( \displaystyle\sum_{n \in \mathcal{I}_{R}} \theta_n \leq R \)
     , it holds that
     \begin{align}
         m_{{}_{[+L]}\mathcal{I}} \leq m_{\mathcal{I}_{L,R}} ,
     \end{align}
     from which it follows that
     \begin{align}
         \eqref{ss:eq:cond500} \Rightarrow &
             |{}_{[+L]}\mathcal{I}|\theta_{p-L} \!+\! \displaystyle\sum_{n \in \mathcal{I}_{R}} \theta_n \!<\! R \!+\! n_w(\mathcal{I})\underbrace{\frac{m_{\mathcal{I}_{L,R}} \!-\! m_{{}_{[+L]}\mathcal{I}}}{m_{\mathcal{I}_{L,R}}}}_{\geq 0} \notag\\
          \Leftrightarrow &|{}_{[+L]}\mathcal{I}|m_{\mathcal{I}_{L,R}}\theta_{p-L} - \Big(n_w(\mathcal{I}_{L,R})-\displaystyle\sum_{n \in \mathcal{I}_{R}}\theta_n\Big)m_{\mathcal{I}_{L,R}} \notag \\
         &< -n_w(\mathcal{I})m_{{}_{[+L]}\mathcal{I}} \label{ss:eq:52}\\\Leftrightarrow & -|{}_{[+L]}\mathcal{I}|m_{\mathcal{I}_{L,R}}\left(1 - \frac{\delta}{\delta+1}\theta_{p-L}\right)\notag\\
         &+ \displaystyle\sum_{n \in {}_{[+L]}\mathcal{I}}m_{\mathcal{I}_{L,R}}\left(1 - \frac{\delta}{\delta+1}\theta_n\right) \notag \\
         &< -\frac{\delta}{\delta+1}n_w({}_{[+L]}\mathcal{I})m_{{}_{[+L]}\mathcal{I}}, \label{ss:eq:163}
     \end{align}
     where the first equivalence holds by \eqref{ss:eq:sum_theta2}, and the last equivalence holds by \eqref{ss:eq:sum_theta2} together with $n_w(\mathcal{I})=n_w({}_{[+L]}\mathcal{I})$.
     Substituting \eqref{ss:eq:x_I12} into \eqref{ss:eq:163} yields 
    \begin{align}\label{ss:eq:516}
    &-|{}_{[+L]}\mathcal{I}|x_{p-L}+ \displaystyle\sum_{n \in {}_{[+L]}\mathcal{I}}x_n< -\frac{\delta}{\delta+1}n_w({}_{[+L]}\mathcal{I})m_{{}_{[+L]}\mathcal{I}}.
    \end{align}
    Letting $\mathcal{I}\coloneqq {}_{[+L]}\mathcal{I}$ in Claim~\ref{s:claim:cond_another}, \eqref{ss:eq:516} implies that
 \( {}_{[+L]}\mathcal{I} \) fails to satisfy condition \( \sharp_1 \).\\
     \textbf{Proof of (c):}
     Since \( \displaystyle\sum_{n \in \mathcal{I}_{R}} \theta_n > R \), $|\mathcal{I}_{R}|=R$, and \eqref{ss:eq:theta_inc2}, we have $\theta_{q+R} > 1$, and thus it holds by $ \displaystyle\sum_{n \in \mathcal{I}_{L}} \theta_n \geq 0$ that
     \begin{align}
         &|\mathcal{I}_{[+R]}|\theta_{q+R} + \displaystyle\sum_{n\in\mathcal{I}_{L}}\theta_n > |\mathcal{I}_{[+R]}| + \displaystyle\sum_{n\in\mathcal{I}_{L}} \theta_n \notag \\
     \Rightarrow &
                     |\mathcal{I}_{[+R]}|\theta_{q+R} + \displaystyle\sum_{n\in\mathcal{I}_{L}} \theta_n > |\mathcal{I}_{[+R]}| \notag \\
                     &+ \underbrace{\frac{\delta n_0(\mathcal{I})}{|\mathcal{I}_{[+R]}|(\delta + 1) - \delta n_w(\mathcal{I}_{[+R]})}}_{\leq 1} \displaystyle\sum_{n\in\mathcal{I}_{L}} \theta_n  \label{ss:eq:164} \\
  \Leftrightarrow&  |\mathcal{I}_{[+R]}|\theta_{q+R}+\displaystyle\sum_{n\in\mathcal{I}_{L}}\theta_n \notag \\
         &>|\mathcal{I}_{[+R]}|+\frac{n_0(\mathcal{I})(m_{\mathcal{I}_{[+R]}}-m_{\mathcal{I}_{L,R}})}{m_{\mathcal{I}_{L,R}}} \notag \\
         \Leftrightarrow& |\mathcal{I}_{[+R]}|m_{\mathcal{I}_{L,R}}\theta_{q+R} + \displaystyle\sum_{n\in\mathcal{I}_{L}}\theta_nm_{\mathcal{I}_{L,R}} \notag \\
         &-(|\mathcal{I}_{[+R]}|-n_0(\mathcal{I}_{[+R]}))m_{\mathcal{I}_{L,R}} \notag \\
         &> n_0(\mathcal{I})m_{\mathcal{I}_{[+R]}} \notag \\
    \Leftrightarrow&|\mathcal{I}_{[+R]}|m_{\mathcal{I}_{L,R}}\theta_{q+R} - \Big(n_w(\mathcal{I}_{[+R]})-\displaystyle\sum_{n\in\mathcal{I}_{L}}\theta_n\Big)m_{\mathcal{I}_{L,R}} \notag \\
          &>n_0(\mathcal{I})m_{\mathcal{I}_{[+R]}} \notag \\
          \Leftrightarrow\! &-\!|\mathcal{I}_{[+R]}|m_{\mathcal{I}_{L,R}}\!\Big(\!1\!-\!\frac{\delta}{\delta+1}\theta_{q+R}\!\Big) \!+\! \!\!\!\!\displaystyle\sum_{n\in \mathcal{I}_{[+R]}}\!\!\!m_{\mathcal{I}_{L,R}}\!\Big(\!1\!-\!\frac{\delta}{\delta+1}\theta_n\!\Big) \notag \\
          &>\frac{\delta}{\delta+1}n_0(\mathcal{I}_{[+R]})m_{\mathcal{I}_{[+R]}}. \label{ss:eq:165}
      \end{align}
    where the implication holds because $\sum_{n\in\mathcal{I}_{L}}\theta_n\geq0$ and the underbraced coefficient is at most $1$ by $|\mathcal{I}_{[+R]}|(\delta+1)-\delta n_w(\mathcal{I}_{[+R]})=|\mathcal{I}_{[+R]}|+\delta n_0(\mathcal{I}_{[+R]})\geq\delta n_0(\mathcal{I})$, the first equivalence holds by Claim \ref{ss:claim:10}-(ii), and the last equivalence holds by \eqref{ss:eq:sum_theta2}.
    Substituting (\ref{ss:eq:x_I12}) into (\ref{ss:eq:165}) yields
    \begin{align}
    -|\mathcal{I}_{[+R]}|x_{q+R} + \sum_{n\in\mathcal{I}_{[+R]}} x_n
          >\frac{\delta}{\delta+1}n_0(\mathcal{I}_{[+R]})m_{\mathcal{I}_{[+R]}}. \label{ss:eq:5162}
      \end{align}
    Letting $\mathcal{I}\coloneqq \mathcal{I}_{[+R]}$ in Claim~\ref{s:claim:cond_another}, \eqref{ss:eq:5162} suggests that
 \( \mathcal{I}_{[+R]} \) fails to satisfy condition \( \sharp_2 \).\\
     \textbf{Proof of (d-i):}
     Since $\displaystyle\sum_{n \in \mathcal{I}_{R}} \theta_n \leq R$ and $ \theta_{p-L} < 0$, 
     the assertion can be verified in the same way as the proof of (b).\\
     \textbf{Proof of (d-ii):}
     Since $\displaystyle\sum_{n \in \mathcal{I}_{L}} \theta_n \geq 0$ and $ \theta_{q+R} > 1$,
     the assertion can be verified in the same way as the proof of (c).\\
     \textbf{Proof of (e-i):}
     By \[\frac{\delta n_w(\mathcal{I})}{(|\mathcal{I}|+L)(\delta+1)-\delta n_w(\mathcal{I})} =\frac{n_w(\mathcal{I})}{|\mathcal{I}|+L-n_w(\mathcal{I})+\frac{|\mathcal{I}|+L}{\delta}},\] it can readily be verified that
     \begin{align}
         \frac{|\mathcal{I}|}{L} > \frac{\delta n_w(\mathcal{I})}{(|\mathcal{I}|+L)(\delta+1)-\delta n_w(\mathcal{I})}. \label{ss:eq:3_14_5}
         \end{align}
     Combining $L\theta_{p-L}\leq\displaystyle\sum_{n \in \mathcal{I}_{L}}\theta_n $, $ \displaystyle\sum_{n \in \mathcal{I}_{L}}\theta_n\leq R-\displaystyle\sum_{n \in \mathcal{I}_{R}} \theta_n <0 $, and (\ref{ss:eq:3_14_5}) yields
     \begin{align}
         &(|\mathcal{I}|+L)\theta_{p-L} 
         \leq\bigg(1+\frac{|\mathcal{I}|}{L}\bigg) \displaystyle\sum_{n \in \mathcal{I}_{L}} \theta_n \notag \\
         &< \bigg(1+\frac{\delta n_w(\mathcal{I})}{(|\mathcal{I}|+L)(\delta+1)-\delta n_w(\mathcal{I})}\bigg)\Big(R - \displaystyle\sum_{n \in \mathcal{I}_{R}} \theta_n\Big) \notag \\
     \Rightarrow &
         |{}_{[+L]}\mathcal{I}| \theta_{p-L} \!<\! \Big(R \!-\!\!\! \displaystyle\sum_{n \in \mathcal{I}_{R}} \!\!\theta_n\Big)\! 
         \bigg(1\!+\!\frac{\delta n_w(\mathcal{I})}{|{}_{[+L]}\mathcal{I}|(\delta+1)\!-\!\delta n_w(\mathcal{I})}\bigg) \notag \\
         \Leftrightarrow &
         |{}_{[+L]}\mathcal{I}| \theta_{p-L} - (n_w(\mathcal{I})+R) + \displaystyle\sum_{n \in \mathcal{I}_{R}} \theta_n \notag \\
         &< - n_w(\mathcal{I}) \myscaleleftparen 1 - \frac{\delta \left(R - \displaystyle\sum_{n \in \mathcal{I}_{R}} \theta_n\right)}{|{}_{[+L]}\mathcal{I}|(\delta+1)-\delta n_w(\mathcal{I})}\myscalerightparen. \label{ss:eq:3_14_6}
     \end{align}
     Combining $n_w(\mathcal{I})=n_w({}_{[+L]}\mathcal{I})$, $n_w(\mathcal{I})+R=n_w(\mathcal{I}_{L,R})$ (see \eqref{ss:eq:sum_theta2}), and Claim \ref{ss:claim:10}-(i) yields 
     $ \eqref{ss:eq:3_14_6} \Leftrightarrow \eqref{ss:eq:52},$
     hence in an analogous way to (b), \( {}_{[+L]}\mathcal{I} \) fails to satisfy condition \( \sharp_1 \).\\
     \textbf{Proof of (e-ii):}
     By $R-\displaystyle\sum_{n \in \mathcal{I}_{R}} \theta_n < \displaystyle\sum_{n \in \mathcal{I}_{L}} \theta_n<0$ and $-R\theta_{q+R}\le-\displaystyle\sum_{n \in \mathcal{I}_{R}} \theta_n$, it follows that
     \begin{align}
  & R (1 - \theta_{q+R}) < \displaystyle\sum_{n \in \mathcal{I}_{L}} \theta_n \notag \\
         \Leftrightarrow & (|\mathcal{I}| + R) (1 - \theta_{q+R}) < \frac{|\mathcal{I}|+R}{R}\displaystyle\sum_{n \in \mathcal{I}_{L}} \theta_n. \label{ss:eq:5163}
    \end{align}
    Noting that the conditions \eqref{ss:eq:i_plus_r}, $\displaystyle\sum_{n \in \mathcal{I}_{L}} \theta_n<0$, and $R<|\mathcal{I}_{[+R]}|$ yield
    \begin{align}
        \frac{|\mathcal{I}|+R}{R}\displaystyle\sum_{n \in \mathcal{I}_{L}} \theta_n <\frac{|\mathcal{I}_{[+R]}|}{|\mathcal{I}_{[+R]}|+\delta(|\mathcal{I}|-n_w(\mathcal{I}))} \!\!\displaystyle\sum_{n \in \mathcal{I}_{L}} \theta_n,\label{ss:eq:0806}
    \end{align}
    it follows by \eqref{ss:eq:i_plus_r} and \eqref{ss:eq:0806} that
    {\medmuskip=3mu\thickmuskip=4mu \begin{align}
         \eqref{ss:eq:5163}\Rightarrow & |\mathcal{I}_{[+R]}| (1 - \theta_{q+R}) \!<\! \frac{|\mathcal{I}_{[+R]}|}{|\mathcal{I}_{[+R]}|\!+\!\delta(|\mathcal{I}|\!-\!n_w(\mathcal{I}))} \!\!\displaystyle\sum_{n \in \mathcal{I}_{L}} \theta_n \notag \\
         \Leftrightarrow & |\mathcal{I}_{[+R]}| \theta_{q+R}\notag\\
         &> |\mathcal{I}_{[+R]}|  \!-\! \frac{|\mathcal{I}_{[+R]}|}{|\mathcal{I}_{[+R]}|(\delta+1)\!-\!\delta (n_w(\mathcal{I})+R)} \displaystyle\sum_{n \in \mathcal{I}_{L}} \theta_n. \label{ss:eq:3_14_7}
     \end{align}}
     Since it can readily be verified from \eqref{ss:eq:sum_theta2} and $|\mathcal{I}_{{[+R]}}|=n_0(\mathcal{I}_{{[+R]}})+n_w(\mathcal{I}_{{[+R]}})=n_0(\mathcal{I})+n_w(\mathcal{I}_{{[+R]}})$ that
     \begin{align}
         &\frac{|\mathcal{I}_{[+R]}|}{|\mathcal{I}_{[+R]}|(\delta+1)-\delta (n_w(\mathcal{I})+R)}  \notag \\
         =& 1- \frac{\delta n_0(\mathcal{I})}{|\mathcal{I}_{[+R]}|(\delta+1)-\delta n_w(\mathcal{I}_{[+R]})},
     \end{align}
     it follows that
         \eqref{ss:eq:3_14_7} $\Leftrightarrow $ \eqref{ss:eq:164},
     hence in an analogous way to (c), \( \mathcal{I}_{[+R]} \) fails to satisfy condition \( \sharp_2 \).
     \end{proof}}
{\begin{LEM}\label{s:lemma:superset}
    Given an index set $\mathcal{I} \supsetneq \mathcal{I}_\mathrm{core}$ satisfying condition $\sharp$, 
    let $(\mathcal{I}_\mathrm{core} \subseteq) \hat{\mathcal{I}} \coloneqq \overline{\hat{p},\hat{q}} \subsetneq \mathcal{I}$ be a proper subset of $\mathcal{I}$ that satisfies condition $\sharp$.
    Then the following holds:
{\begin{enumerate}
\item[{(a)}] If $1<\hat{p}$ and $\hat{q}<N$, then at least one of its supersets
$\hat{\mathcal{I}}\cup\{\hat{p}-1\} =\overline{\hat{p}-1,\hat{q}}$ and $\hat{\mathcal{I}}\cup\{\hat{q}+1\}=\overline{\hat{p},\hat{q}+1}$
satisfies condition~$\sharp$.
\item[{(b)}] If $1<\hat{p}$ and $\hat{q}=N$, then $\hat{\mathcal{I}}\cup\{\hat{p}-1\} =\overline{\hat{p}-1,N}$ satisfies condition~$\sharp$.
\item[{(c)}] If $\hat{p}=1$ and $\hat{q}<N$, then $\hat{\mathcal{I}}\cup\{\hat{q}+1\}=\overline{1,\hat{q}+1}$ satisfies condition~$\sharp$.
\end{enumerate}}
Note that the case $\hat{p}=1$ and $\hat{q}=N$ does not arise because
$\hat{\mathcal{I}}=\overline{\hat{p},\hat{q}}$ is a proper subset of $\mathcal{I}$.
    \end{LEM}}
{\begin{proof}
\label{m:proof:lemma9}In light of Lemma~\ref{s:lemma:1}, consider the operation of removing elements one by one from \(\mathcal{I}\) 
to generate $n$ subsets $\mathcal{I}=\hat{\mathcal{I}}_0  \supsetneq \hat{\mathcal{I}}_1 \supsetneq \ldots \supsetneq \hat{\mathcal{I}}_{n-1} = \mathcal{I}_{\mathrm{core}}$
all of which satisfy condition $\sharp$.
Let $\hat{\mathcal{I}}_i = \overline{\hat{p}_i,\hat{q}_i}$ for \(i \in  \overline{0,n-1}\).
Pick up an arbitrary subset $ \hat{\mathcal{I}} = \overline{\hat{p},\hat{q}} \subsetneq \mathcal{I}$ satisfying condition $\sharp$.
Note that $\hat{p}_0\leq\hat{p}\leq N_{\rm a}$ and $N_{\rm a}+1 \leq \hat{q} \leq \hat{q}_0$. 
Since elements are removed one by one until reaching $\mathcal{I}_{\mathrm{core}}$, there exist indices \(j,k\in  \overline{0,n-1}\) such that
\begin{align}
\hat{p}_j = \hat{p},\quad \hat{q}_k = \hat{q}. \label{s:eq:hat_st}
\end{align}
Here, we assume that the indices $j$ and $k$ are the smallest ones that satisfy \eqref{s:eq:hat_st} so that $j \neq k$ (since two elements are not removed simultaneously).

\noindent\textbf{Case~(a) ($1<\hat{p}$ and $\hat{q}<N$).}
Assume that \(j<k\), \textit{i.e.},
\[
\hat{\mathcal{I}}_j = \overline{\hat{p},\hat{q}_j},\quad \hat{q}_j>\hat{q}.
\]
Then, there exists some step $s\in \overline{j,n-1}$ such that
\[
\hat{\mathcal{I}}_s = \overline{\hat{p}_s,\hat{q}+1},\quad \hat{p}_s\in\overline{\hat{p},N_{\rm a}}.
\]
Thus, Lemma~\ref{s:lemma:union} ensures that the union $\hat{\mathcal{I}} \cup \hat{\mathcal{I}}_s = \overline{\hat{p},\hat{q}+1}$ satisfies condition $\sharp$.
Likewise, in the case of $j>k$, we can show that $\overline{\hat{p}-1,\hat{q}}$ satisfies condition $\sharp$.

\noindent\textbf{Case~(b) ($1<\hat{p}$ and $\hat{q}=N$).}
Since $\hat{q}=N$, we have $\hat{q}_0=N$, and hence the smallest index $k$ satisfying
$\hat{q}_k=\hat{q}$ is $k=0$, which yields $j>k$.
Hence, by the same argument as in Case~(a), $\overline{\hat{p}-1,N}$ satisfies condition~$\sharp$.

\noindent\textbf{Case~(c) ($\hat{p}=1$ and $\hat{q}<N$).}
Since $\hat{p}=1$, we have $\hat{p}_0=1$, and hence the smallest index $j$ satisfying
$\hat{p}_j=\hat{p}$ is $j=0$, which yields $j<k$.
Hence, by the same argument as in Case~(a), $\overline{1,\hat{q}+1}$ satisfies condition~$\sharp$.
\end{proof}}

{\begin{PROP}
\label{s:PROP:local_global_coincide}
{\begin{enumerate}
 \item[{(a)}]Every locally maximal subset is globally maximal in the sense of Definitions~\ref{s:def:global} and~\ref{s:def:local}; i.e., the two notions of maximality coincide.
 \item[{(b)}]$\mathcal{I}_{\bm{m}^*}$ is the unique globally maximal subset.
\end{enumerate}}
\end{PROP}}
{\begin{proof}
\label{m:proof:prop7}(a) Suppose that $\mathcal{I}_{\mathrm{G}}$ and $\mathcal{I}_{\mathrm{L}}$ are a globally maximal subset and a locally maximal subset such that $\mathcal{I}_{\mathrm{G}} \neq \mathcal{I}_{\mathrm{L}}$.
Then, by Lemma~\ref{s:lemma:union}, $\mathcal{I}_{\mathrm{G}} \cup \mathcal{I}_{\mathrm{L}}$ satisfies condition $\sharp$.
If $\mathcal{I}_{\mathrm{G}} \subsetneq \mathcal{I}_{\mathrm{L}}$, this contradicts the global maximality of $\mathcal{I}_{\mathrm{G}}$. Otherwise, $\mathcal{I}_{\mathrm{L}} \subsetneq\mathcal{I}_{\mathrm{G}} \cup \mathcal{I}_{\mathrm{L}}$, which contradicts the local maximality of $\mathcal{I}_{\mathrm{L}}$ under Lemma \ref{s:lemma:superset}.\\
(b) Lemma \ref{s:lemma:maximality} and  Proposition \ref{s:PROP:local_global_coincide}(a)
imply the global maximality of $\mathcal{I}_{\bm{m}^*}$.
Suppose that another globally maximal subset $\bar{\mathcal{I}}(\neq \mathcal{I}_{\bm{m}^*})$ exists.
Then, $\mathcal{I}_{\bm{m}^*}\cup\bar{\mathcal{I}}$ satisfies condition $\sharp$ by Lemma~\ref{s:lemma:union}.
If $\mathcal{I}_{\bm{m}^*}\subsetneq\bar{\mathcal{I}}$, this contradicts the global maximality of $\mathcal{I}_{\bm{m}^*}$. Otherwise, $\bar{\mathcal{I}} \subsetneq \mathcal{I}_{\bm{m}^*} \cup \bar{\mathcal{I}}$, which contradicts the global maximality of $\bar{\mathcal{I}}$.
\end{proof}}

{\begin{LEM}
\label{s:lemma:ensure_reaching_locally_maximal_set}
{\begin{enumerate}
 \item[{(a)}] Assume that $\mathcal{I}_{\bm{m}^*} = \overline{p^*,q^*}$ with
$p^*\in\overline{2,N_{\rm a}}$ and $q^*\in\overline{N_{\rm a}+1,N}$.
Then, for every $u\in \overline{N_{\rm a}+1,q^*}$,
$\overline{p^*-1,u}$ fails to satisfy condition $\sharp$.

 \item[{(b)}] Assume that $\mathcal{I}_{\bm{m}^*} = \overline{p^*,q^*}$ with
$p^*\in\overline{1,N_{\rm a}}$ and $q^*\in\overline{N_{\rm a}+1,N-1}$.
Then, for every $v\in \overline{p^*,N_{\rm a}}$,
$\overline{v,q^*+1}$ fails to satisfy condition $\sharp$.
\end{enumerate}}

    \end{LEM}}
{\begin{proof}

\label{m:proof:lemma10}To prove part (a) of the lemma,
suppose for contradiction that $\overline{p^*-1,u}$ 
satisfies condition $\sharp$.
Then, 
since $\mathcal{I}_{\bm{m}^*}$ also satisfies condition $\sharp$
by Proposition \ref{s:PROP:PROP_condition},
it follows that the superset $\overline{p^*-1,u} \cup
 \mathcal{I}_{\bm{m}^*} = \overline{p^*-1,q^*}$
of $\mathcal{I}_{\bm{m}^*}$ satisfies condition $\sharp$
by Lemma \ref{s:lemma:union}.
This contradicts the maximality of $\mathcal{I}_{\bm{m}^*}$ (Lemma \ref{s:lemma:maximality}(a)).
Part (b) can be verified analogously.
\end{proof}}

We are now ready to present a formal proof of Theorem~\ref{thm:im}.

{\begin{proof}[{Proof of Theorem~\ref{thm:im}}]\label{m:proof:theorem2}
    Let $\check{\mathcal{I}}_0 := \mathcal{I}_\mathrm{core}$,
which satisfies condition $\sharp$ by assumption.
If $\check{\mathcal{I}}_0$ is locally maximal, 
the algorithm stops.
In this case, $\check{\mathcal{I}}_0$
is already the unique globally maximal subset
 $\mathcal{I}_{\bm{m}^*}$ by Proposition~\ref{s:PROP:local_global_coincide},
that is  $\check{\mathcal{I}}_0=\mathcal{I}_{\bm{m}^*}$.
If $\check{\mathcal{I}}_0$ is not locally maximal,
at least one of the supersets
$\overline{N_{\rm a} - 1,N_{\rm a}+1}$ or $\overline{N_{\rm a},N_{\rm a}+2}$ satisfies condition $\sharp$
by Lemma \ref{s:lemma:superset}, and thus
$\check{\mathcal{I}}_1$ is set to such a superset that satisfies
condition $\sharp$.
Here, if both supersets satisfy condition $\sharp$,
$\check{\mathcal{I}}_1$ can be set to any of those sets.
This process is repeated to generate a sequence of sets
$\check{\mathcal{I}}_0 \subsetneq \check{\mathcal{I}}_1 \subsetneq
\check{\mathcal{I}}_2\cdots$.
Note here that 
Lemma \ref{s:lemma:superset} can be applied at every step
and the process can be repeated (unless 
the set coincides with $\mathcal{I}_{\bm{m}^*}$),
because Lemma \ref{s:lemma:ensure_reaching_locally_maximal_set}
implies that $\check{\mathcal{I}}_i\subseteq \mathcal{I}_{\bm{m}^*}$
for every $i=0,1,2,\cdots$.
Since $\mathcal{I}_{\bm{m}^*}$ is the unique maximal set
by Proposition \ref{s:PROP:local_global_coincide},
the algorithm must reach $\mathcal{I}_{\bm{m}^*}$
and then stop.
(It is impossible that the algorithm stops at a subset of $\mathcal{I}_{\bm{m}^*}$
because there is no other locally maximal set.)

\end{proof}}

    \subsection{Proof of Theorem \ref{thm:main}: 
Justification of Algorithm~\ref{alg:prox}}\label{s:subsec:proof_theorem3}

\label{m:proof:theorem3}
For the sake of simplicity, we first consider the case of
$\bm{x}\in \mathbb{R}^N_{+\downarrow}$.
Suppose that $\mathcal{I}_{\mathrm{core}}$ fails to satisfy
 condition~$\sharp$.
In this case, Theorem~\ref{thm:condition_sharp} implies
 $\mathcal{I}_{\bm{m}^*}=\varnothing$.
Suppose now that $\mathcal{I}_{\mathrm{core}}$ satisfies condition~$\sharp$.
In this case, Theorem  \ref{thm:condition_sharp} implies that
 $\mathcal{I}_{\bm{m}^*}\neq\varnothing$. Hence, by
 Theorem~\ref{thm:im}, the index set $\mathcal{I}_{\bm{m}^*}$ is
 generated by Algorithm~\ref{alg:judge2}.
The computation step of $\bm{m}^*$ by 
\eqref{eq:m_asterisk_Im} and \eqref{eq:m_asterisk_notIm}
is verified by 
Propositions \ref{s:PROP:prop1} and \ref{s:PROP:independ}.
Finally, Proposition~\ref{PROP:new_1} verifies that
 substituting the obtained $\bm{m}^*$ into
 \eqref{eq:proximal_conversion_3} yields
 $R_{\delta}(\bm{x})$.

We now consider the general case 
of $\bm{x}\in \mathbb{R}^N$,
where
$\bm{x}$ need not lie in 
the monotone nonnegative cone.
In this general case,
we apply to $|\bm{x}|_{\downarrow}$ the same proof as for the case of 
$\bm{x}\in \mathbb{R}^N_{+\downarrow}$
to obtain  $R_{\delta}(|\bm{x}|_{\downarrow})$
in place of $R_{\delta}(\bm{x})$.
Finally, Lemma~\ref{LEM:eROWL_order}
verifies that
$R_{\delta}(\bm{x})$ is obtained by \eqref{eq:eROWL_order}.
\hfill $\square$

 \setcounter{appnum}{5}

 \setcounter{equation}{0}
 \renewcommand{\theequation}{\Alph{appnum}.\arabic{equation}}
 \setcounter{PROP}{0}
 \renewcommand{\thePROP}{\Alph{appnum}.\arabic{PROP}}
 \setcounter{LEM}{0}
 \renewcommand{\theLEM}{\Alph{appnum}.\arabic{LEM}}
 \setcounter{appclaim}{0}
 \renewcommand{\theappclaim}{\Alph{appnum}.\arabic{appclaim}}

\section{Existence of a Sufficiently Large $w$ for Every Fixed $\bm x$}\label{s:subsec:large-w}

To justify Assumption~\ref{asm:large-w} for every fixed $\bm x$,
we prove the existence of $w$ such that
Assumption~\ref{asm:large-w} holds.
To clarify the point, we explicitly state,
only in this section,  the dependency of
$m^*_n$ and $m^*_{\mathcal{I}_{\bm{m}^*}}$ on $w$ by writing $m^*_n(w)$ and $m^*_{\mathcal{I}_{\bm{m}^*}}(w)$.
The following proposition establishes the existence of such a $w$.

{%
{\begin{PROP} [Justification of Assumption~\ref{asm:large-w} given $\bm x$]
\label{s:PROP:large_w}
Given every  $\bm{x} \in \mathbb{R}^{N}$
and every $\delta\in\mathbb{R}_{++}$, 
Assumption~\ref{asm:large-w} is satisfied for every
  $w \in \mathbb{R}_{++}$ such that
  \begin{equation}\label{s:eq:cond_w}
   w \;>\; \|\bm{x}\|_1.
  \end{equation}
\end{PROP}}
{\begin{proof}
  \label{m:proof:prop6}{We present the proof for the case of
$\bm{x} \in \mathbb{R}^{N}_{+\downarrow}$;
the proof extends to the general case straightforwardly.
By Lemma~\ref{s:lemma:m_monotone},
  $\bm{m}^*\in\mathbb{R}^N_{+\downarrow}$, and hence it suffices to show
  $m^*_1(w)< w$. We consider two cases. 

Case (a): $1\in\mathcal{I}_{\bm{m}^*}$. In this case, $m^*_1=m^*_{\mathcal{I}_{\bm{m}^*}}$, and we show $m^*_{\mathcal{I}_{\bm{m}^*}}(w)< w$.}
  Suppose for contradiction that there exists $\delta\in\mathbb{R}_{++}$ such that 
  $m^*_{\mathcal{I}_{\bm{m}^*}}(w) \geq w$.
  Then, by the definition of $n^*_{\mathcal{I}_{\bm{m}^*}}$ in \eqref{s:eq:n_m},
  we have $n^*_{\mathcal{I}_{\bm{m}^*}} = 0$.
  Using \eqref{s:eq:m} with $n^*_{\mathcal{I}_{\bm{m}^*}} = 0$, we obtain
\begin{equation}\label{s:eq:m_3}
      m^*_{\mathcal{I}_{\bm{m}^*}}(w)
      = \frac{(\delta +1) \displaystyle\sum_{n\in \mathcal{I}_{\bm{m}^*}} x_n
      + \delta n_w(\mathcal{I}_{\bm{m}^*}) w}
      {|\mathcal{I}_{\bm{m}^*}|(\delta+1)}.
\end{equation}
Since $\mathcal{I}_{\bm{m}^*}\neq \varnothing$, we have $|\mathcal{I}_{\bm{m}^*}| \ge 2$ and $ n_0(\mathcal{I}_{\bm{m}^*}) \ge 1$, from which, together with \eqref{s:eq:cond_w}, it follows that
\begin{equation}\label{s:eq:cond_w_2}
w \;>\; \frac{\delta+1}{\delta n_0(\mathcal{I}_{\bm{m}^*})+|\mathcal{I}_{\bm{m}^*}|} \sum_{n=1}^N x_n . 
\end{equation}
Moreover, since $\bm{x}\in\mathbb{R}^N_{+}$ and 
$\mathcal{I}_{\bm{m}^*}\subseteq\overline{1,N}$, we have
\begin{align} \label{s:eq:1205}
  \sum_{n\in \mathcal{I}_{\bm{m}^*}} x_n
  \;\le\; \sum_{n=1}^N x_n.
\end{align}
Combining \eqref{s:eq:cond_w_2} and \eqref{s:eq:1205} yields
  \begin{equation}\label{s:eq:cond_w_t}
    w \;>\;
    \frac{\delta+1}{\delta n_0(\mathcal{I}_{\bm{m}^*})+|\mathcal{I}_{\bm{m}^*}|}
    \sum_{n\in \mathcal{I}_{\bm{m}^*}} x_n .
  \end{equation}
 Substituting \eqref{s:eq:cond_w_t} into \eqref{s:eq:m_3}
  and using $n_0(\mathcal{I}_{\bm{m}^*}) + n_w(\mathcal{I}_{\bm{m}^*})
  = |\mathcal{I}_{\bm{m}^*}|$, we obtain
\begin{equation}
     m^*_{\mathcal{I}_{\bm{m}^*}}(w)
     < \frac{(\delta n_0(\mathcal{I}_{\bm{m}^*})
           + |\mathcal{I}_{\bm{m}^*}|)w
           + \delta n_w(\mathcal{I}_{\bm{m}^*})w}
           {|\mathcal{I}_{\bm{m}^*}|(\delta+1)}
     = w,
\end{equation}
  which contradicts the assumption.

Case (b): $1\notin\mathcal{I}_{\bm{m}^*}$. By \eqref{s:eq:R_m_ind} with $n=1$ ($\leq N_{\rm a}$), we have $[\textsfnormal{R}(\bm{m}^*)]_1=\{m^*_1\}$. Hence, \eqref{eq:proximal_conversion_3} yields $[R_\delta(\bm{x})]_1=m^*_1$. Substituting this into the first component of \eqref{eq:m_star} gives $m^*_1=(\delta+1)x_1-\delta m^*_1$, i.e., $m^*_1=x_1$. Therefore, $m^*_1(w)=x_1\leq\sum_{n=1}^N x_n< w$.
    \end{proof}}
}%

Proposition \ref{s:PROP:large_w} justifies Assumption~\ref{asm:large-w}
in the following sense:
for every given $\delta$ and $N_{\mathrm{a}}$, 
one can always choose a sufficiently large scaling parameter $w$
so that the assumption holds true.
{%

\setcounter{appnum}{6}

 \setcounter{equation}{0}
 \renewcommand{\theequation}{\Alph{appnum}.\arabic{equation}}
 \setcounter{PROP}{0}
 \renewcommand{\thePROP}{\Alph{appnum}.\arabic{PROP}}
 \setcounter{LEM}{0}
 \renewcommand{\theLEM}{\Alph{appnum}.\arabic{LEM}}
 \setcounter{appclaim}{0}
 \renewcommand{\theappclaim}{\Alph{appnum}.\arabic{appclaim}}

\section{Proof of Proposition \ref{s:PROP:T_wfree}}
\label{s:proof_proposition_3}

{
Fix $w\in\mathbb{R}_{++}$ and let
$B_w\coloneqq\{\bm{x}\in\mathbb{R}^N\mid\|\bm{x}\|_1<w\}$, an open convex
set containing $\bm{0}$.
For every $\bm{x}\in B_w$, Assumption~\ref{asm:large-w} holds
(Proposition~\ref{s:PROP:large_w}), and hence
$T_\delta(\bm{x})
= \mathrm{s\text{-}Prox}_{\widetilde{\Omega}_{w,N_{\rm a}}/(\delta+1)}(\bm{x})\,
(=R_\delta(\bm{x}))$ by Theorem~\ref{thm:main}.
Since $\widetilde{\Omega}_{w,N_{\rm a}}+(1/2)\|\cdot\|^2$ is proper l.s.c.\
convex (Fact~\ref{fac:fact1}), $
 \mathrm{s\text{-}Prox}_{\widetilde{\Omega}_{w,N_{\rm
 a}}/(\delta+1)}=\nabla f_w$ over $\mathbb{R}^N$
for some 
differentiable convex function $f_w\colon\mathbb{R}^N\to\mathbb{R}$
\cite[Theorem~1]{yukawa2025monotonelipschitzgradientdenoiserexplainability}
(see also the footnote in
Section~\ref{subsec:molgrad_continuous_relaxation} of the main
manuscript),
which we normalize by $f_w(\bm{0})=0$; moreover, 
$ \mathrm{s\text{-}Prox}_{\widetilde{\Omega}_{w,N_{\rm a}}/(\delta+1)}$ is
$(1+1/\delta)$-Lipschitz continuous (Proposition~\ref{PROP:new_1}).

For every $w'>w$, we have $\nabla f_w=T_\delta=\nabla f_{w'}$ on the convex
set $B_w\ni\bm{0}$, and hence $f_w=f_{w'}$ on $B_w$.
Thus, $f_\infty(\bm{x})\coloneqq\lim_{w\to+\infty}f_w(\bm{x})
=f_{\hat{w}}(\bm{x})$ ($\hat{w}>\|\bm{x}\|_1$) is well defined and finite
for every $\bm{x}\in\mathbb{R}^N$.
As the pointwise limit of convex functions, $f_\infty$ is convex
\cite[Proposition~8.18]{bauschke2017convex}, and hence continuous, being
real-valued on $\mathbb{R}^N$.
Since $f_\infty=f_w$ on the open set $B_w$, $f_\infty$ is differentiable
with $\nabla f_\infty=T_\delta$ on $B_w$, and thus on $\mathbb{R}^N$ because
$w$ is arbitrary.
Similarly,
$T_\delta=\mathrm{s\text{-}Prox}_{\widetilde{\Omega}_{w,N_{\rm a}}/(\delta+1)}$ 
on $B_w$ implies that $T_\delta$ is
$(1+1/\delta)$-Lipschitz continuous.
Applying
\cite[Theorem~1]{yukawa2025monotonelipschitzgradientdenoiserexplainability}
to $T_\delta=\nabla f_\infty$
gives
$T_\delta=\mathrm{s\text{-}Prox}_{\varphi_\delta}$,
where
$\varphi_\delta:=f_{\infty}^{*} - (1/2)\|\cdot\|^2$
is proper, l.s.c., and $(\delta+1)^{-1}$-weakly convex;
since $T_\delta$ does not depend on $w$, neither
does $\varphi_\delta$.
}

The above discussion also applies to the group exTrim-$\ell_1$ shrinkage
used in Algorithm~\ref{alg:image_denoising}
(see \eqref{eq:group_prox} and Appendix~\ref{s:sec:group_prox}) by replacing
$\|\bm{x}\|_1$ with $\|\bm{s}\|_1$, where $\bm{s}$ is the vector of the
group norms.
}%

\setcounter{appnum}{7}

 \setcounter{equation}{0}
 \renewcommand{\theequation}{\Alph{appnum}.\arabic{equation}}
 \setcounter{PROP}{0}
 \renewcommand{\thePROP}{\Alph{appnum}.\arabic{PROP}}
 \setcounter{LEM}{0}
 \renewcommand{\theLEM}{\Alph{appnum}.\arabic{LEM}}
 \setcounter{appclaim}{0}
 \renewcommand{\theappclaim}{\Alph{appnum}.\arabic{appclaim}}

\section{Extensions of Algorithms~\ref{alg:judge2} and~\ref{alg:prox} for the General Case}\label{s:sec:general_w}

We present an extension of Algorithms \ref{alg:judge2} and \ref{alg:prox}
to the general case where
Assumption \ref{asm:large-w} (the sufficiently-large-$w$ assumption)
    could be violated.
While the extension can be justified by extending the arguments given in
the main manuscript and the appendices, such a lengthy proof is omitted for brevity.

Let $\bm{x}\in\mathbb{R}_{+\downarrow}^N$.
To cover the general case, 
$m_{\mathcal{I}}$ is redefined as follows:
\begin{align}
\label{s:eq:m_unified}
 m_{\mathcal{I}} \coloneqq &\frac{(\delta \!+\!1) \bigg(\displaystyle\sum_{n\in \mathcal{I}} x_n\bigg) \!+\! \delta \big(n_w(\mathcal{I})- n^*_{\mathcal{I}}\big)w}
 {|\mathcal{I}|(\delta+1)-\delta n^*_{\mathcal{I}}},
\end{align}
where 
\begin{align} 
\label{s:eq:n_m_general}
    n^*_{\mathcal{I}} \coloneqq  &
   \begin{cases}
        0,  & \text{if }\left( 1-\dfrac{\delta n_w(\mathcal{I})}{|\mathcal{I}|(\delta+1)}\right)w<\dfrac{\bm{1}^\top\bm{x}_{\mathcal{I}} }{|\mathcal{I}|} ,\\
        n_w(\mathcal{I}), & \text{otherwise}.
   \end{cases}
\end{align}

Using the above definition of $m_{\mathcal{I}}$,
condition \(\sharp\) is modified as follows.

     Condition $\sharp$:
\begin{align}
&(\sharp_1)~ |\mathcal{I}| x_p  \leq 
\displaystyle\sum_{n\in \mathcal{I}} x_n +
\frac{\delta}{\delta + 1} n_{w}(\mathcal{I}) \min\{m_{\mathcal{I}},w\},\\
 &(\sharp_2)~ |\mathcal{I}| x_q \geq 
 \displaystyle\sum_{n\in \mathcal{I}} x_n -
\frac{\delta}{\delta + 1} n_{0}(\mathcal{I}) \min\{m_{\mathcal{I}},w\},
 \end{align}
where $m_{\mathcal{I}}$ is given by \eqref{s:eq:m_unified}.

Finally, the modified way of computing $\bm{m}^*$ is 
given as follows.
{\begin{enumerate}
     \item The vector $\bm{m}^*_{\mathcal{I}_{\bm{m}^*}}$ is computed as
	   $\bm{m}^*_{\mathcal{I}_{\bm{m}^*}} =
	   m_{\mathcal{I}_{\bm{m}^*}}\bm{1}$, 
where $m_{\mathcal{I}_{\bm{m}^*}}$ is computed using
	   \eqref{s:eq:m_unified} with $\mathcal{I} \coloneqq
	   \mathcal{I}_{\bm{m}^*}$.
    \item The remaining components of $\bm{m}^*$ are computed by
    \begin{equation}
m^*_n \!\!=\!\! 
\begin{cases}
x_n,     &\!\!\!\! \text{if }\!n\leq N_{\rm a},\\
x_n \!+\! \dfrac{\delta}{\delta+1}w,         &\!\!\!\!  \text{if }\!n\!\geq\! N_{\rm a}\!+\!1 \mbox{ and } 
x_n \!\geq\! w/(\delta+1),\\
(\delta+1)x_n,  &\!\!\!\! \text{if }\!n\!\geq\! N_{\rm a}\!+\!1 \mbox{ and } x_n \!<\!
 w/(\delta+1).
\notag
\end{cases}
\end{equation}

\end{enumerate}}

Under Assumption~\ref{asm:large-w}, the modified definitions given above reduce to those in the main manuscript.
All other computations in Algorithms \ref{alg:judge2} and \ref{alg:prox} 
remain the same for the general case.

\setcounter{appnum}{8}

 \setcounter{equation}{0}
 \renewcommand{\theequation}{\Alph{appnum}.\arabic{equation}}
 \setcounter{PROP}{0}
 \renewcommand{\thePROP}{\Alph{appnum}.\arabic{PROP}}
 \setcounter{LEM}{0}
 \renewcommand{\theLEM}{\Alph{appnum}.\arabic{LEM}}
 \setcounter{appclaim}{0}
 \renewcommand{\theappclaim}{\Alph{appnum}.\arabic{appclaim}}

 \setcounter{figure}{0}
 \renewcommand{\thefigure}{\Alph{appnum}.\arabic{figure}}
 \setcounter{table}{0}
 \renewcommand{\thetable}{\Alph{appnum}.\arabic{table}}

\section{{Illustrative Example and Numerical Validation of Algorithms~\ref{alg:judge2} and~\ref{alg:prox}}}\label{s:sec:example_validation}
{%

\subsection{Illustrative Example of Algorithm~\ref{alg:judge2}}
Let $\bm{x}=[5,\,3.2,\,3.0,\,2.9,\,2.0,\,0.5]^\top\in\mathbb{R}^6_{+\downarrow}$, $N_{\rm a}=3$, $\delta=1$, and let $w$ be sufficiently large so that Assumption~\ref{asm:large-w} is satisfied.
Table~\ref{s:tab:example} shows the steps of Algorithm~\ref{alg:judge2}.
Starting from $\mathcal{I}_{\mathrm{core}}=\{3,4\}$, the current set is extended to the left and then to the right, as long as the extended set satisfies condition~$\sharp$.
The extension to $\{1,\ldots,5\}$ is rejected since $x_1=5>m_{\mathcal{I}}$, which violates $(\sharp_1)$, and the extension to $\{2,\ldots,6\}$ is rejected since $x_6=0.5<m_{\mathcal{I}}/(\delta+1)$, which violates $(\sharp_2)$.
Hence, $\mathcal{I}_{\bm{m}^*}=\{2,\ldots,5\}$.
Algorithm~\ref{alg:prox} then gives $\bm{m}^*=[5,\,3.7,\,3.7,\,3.7,\,3.7,\,1.0]^\top$ by \eqref{eq:m_asterisk_Im} and \eqref{eq:m_asterisk_notIm}, and \eqref{eq:proximal_conversion_3} yields
\begin{equation*}
R_\delta(\bm{x})=[5,\,2.7,\,2.3,\,2.1,\,0.3,\,0]^\top.
\end{equation*}
For comparison, the trimmed-$\ell_1$ shrinkage with a sufficiently large $w$ gives $[5,\,3.2,\,3.0,\,0,\,0,\,0]^\top$; the components $x_2,\ldots,x_5$ near the selection boundary, which are treated by a hard decision in the trimmed-$\ell_1$ shrinkage, are shrunk continuously by exTrim-$\ell_1$ shrinkage.

\begin{table}[h]
\centering
\caption{{Steps of Algorithm~\ref{alg:judge2} for the example in Appendix~\ref{s:sec:example_validation}-A.}}
\label{s:tab:example}
{%
\begin{tabular}{llcc}
\hline
Step & Candidate set & $m_{\mathcal{I}}$ & Condition $\sharp$ \\
\hline
Initialization & $\{3,4\}$ & $3.933$ & satisfied \\
Left extension & $\{2,3,4\}$ & $3.640$ & satisfied \\
Right extension & $\{2,\ldots,5\}$ & $3.700$ & satisfied \\
Left extension & $\{1,\ldots,5\}$ & $4.025$ & violated ($\sharp_1$) \\
Right extension & $\{2,\ldots,6\}$ & $3.314$ & violated ($\sharp_2$) \\
\hline
\end{tabular}
}%
\end{table}

\subsection{Numerical Validation}
We compare the output of Algorithm~\ref{alg:prox} with the solution obtained by a general-purpose convex solver that does not use the results of this paper.
Let $\beta\coloneqq\delta/(\delta+1)$ and $\psi\coloneqq\Omega_{w,N_{\rm a}}+(1/2)\|\cdot\|^2$, so that $\widetilde{\Omega}_{w,N_{\rm a}}=\psi^{**}-(1/2)\|\cdot\|^2$.
Using the conjugate function $\psi^*$ of $\psi$, it can be verified that $R_\delta(\bm{x})=(\bm{x}-\bm{z}^\star)/\beta$, where $\bm{z}^\star$ is the unique minimizer of the strongly convex function
\begin{equation*}
F(\bm{z})\coloneqq\frac{\|\bm{x}-\bm{z}\|^2}{2\beta}+\frac{1}{\delta+1}\psi^{*}\bigl((\delta+1)\bm{z}\bigr),
\end{equation*}
and $\psi^*(\bm{u})=\frac12\sum_{n=1}^N(|u_n|-w)_+^2+\sum_{n=1}^{N_{\rm a}}[H_w(|\bm{u}|)]_{[n]}$ with the Huber function $H_w$ applied componentwise.
The former follows from \eqref{s:eq:3_16_1}. Indeed, since $(\widetilde{\Omega}_{w,N_{\rm a}}+\frac{1}{2}\|\cdot\|^2)^*=\psi^{***}=\psi^*$, \eqref{s:eq:3_16_1} yields
\begin{align*}
\bm{x}-\beta R_\delta(\bm{x})
&=(\delta+1)^{-1}\,\mathrm{s\text{-}Prox}_{\delta\psi^*}\bigl((\delta+1)\bm{x}\bigr)\\
&=\mathrm{s\text{-}Prox}_{(\beta/(\delta+1))\,\psi^*\circ(\delta+1)\mathrm{Id}}(\bm{x})\\
&=\underset{\bm{z}\in\mathbb{R}^N}{\operatorname{argmin}}\,F(\bm{z}),
\end{align*}
where the second equality follows from \cite[Proposition~24.14]{bauschke2017convex}.
The latter follows from $\psi^*(\bm{u})=\frac12\|\bm{u}\|^2-\inf_{\bm{y}}\bigl(\Omega_{w,N_{\rm a}}(\bm{y})+\frac12\|\bm{y}-\bm{u}\|^2\bigr)$, where the infimum is attained by applying soft thresholding with threshold $w$ to the $N-N_{\rm a}$ components of $\bm{u}$ with the smallest magnitudes.
We minimize $F$ with CVXPY and the Clarabel solver for random inputs with i.i.d.\ standard Gaussian components, where $N\in\overline{2,50}$, $N_{\rm a}\in\overline{1,N-1}$, and $\delta\in[10^{-1},10]$. We consider the following two cases.
(a) For $10{,}000$ inputs, $R_\delta(\bm{x})$ is computed by Algorithm~\ref{alg:prox}, and $F$ is defined with $w$ satisfying Assumption~\ref{asm:large-w}.
(b) For another $10{,}000$ inputs, $w$ is drawn randomly, and $R_\delta(\bm{x})$ is computed for the given $w$ by the extension in Appendix~\ref{s:sec:general_w}.
In all trials of both cases, $F(\bm{x}-\beta R_\delta(\bm{x}))$ agrees with the value attained by the solver within numerical errors.
}%

\setcounter{appnum}{9}

 \setcounter{equation}{0}
 \renewcommand{\theequation}{\Alph{appnum}.\arabic{equation}}
 \setcounter{PROP}{0}
 \renewcommand{\thePROP}{\Alph{appnum}.\arabic{PROP}}
 \setcounter{LEM}{0}
 \renewcommand{\theLEM}{\Alph{appnum}.\arabic{LEM}}
 \setcounter{appclaim}{0}
 \renewcommand{\theappclaim}{\Alph{appnum}.\arabic{appclaim}}

\section{Derivation of the Group exTrim-$\ell_1$ Shrinkage}\label{s:sec:group_prox}
We derive the expression \eqref{eq:group_prox} of the proximity operator of the group exTrim-$\ell_1$ regularizer used in Section~\ref{sec:denoising} of the main manuscript.
To reduce the problem size from $dG$ to $G$,
let us express
$(\bm{0}\neq)\bm{x}_{\mathcal{G}_i} = r_i \bm{u}_{\mathcal{G}_i}$
for every $i\in\overline{1,G}$ 
by letting
$\bm{u}_{\mathcal{G}_i}:=\bm{x}_{\mathcal{G}_i}/\norm{\bm{x}_{\mathcal{G}_i}}$
and $r_i:=\norm{\bm{x}_{\mathcal{G}_i}}$.
Note here that $\bm{x}_{\mathcal{G}_i}\coloneqq\bm{0}$ can be expressed in the form of
$\bm{0}= r_i \bm{u}_{\mathcal{G}_i}$ with
$r_i:=\norm{\bm{0}}=0$ and an arbitrary $\bm{u}_{\mathcal{G}_i}$ of unit norm.
Using the reparametrization $(\bm{r},\bm{u})$
with $\bm{r}\coloneqq[r_1,\dots,r_G]^\top$ and
$\bm{u}:=
[\bm{u}_{\mathcal{G}_1}^\top~\bm{u}_{\mathcal{G}_2}^\top~\cdots
\bm{u}_{\mathcal{G}_G}^\top]^\top$,
we have
  $\widetilde{\Omega}_{w,N_{\rm a}}^{\mathcal{G}}(\bm{x})
  = \widetilde{\Omega}_{w,N_{\rm a}}(\bm{r})$, and thus
$\operatorname{s-Prox}_{\widetilde{\Omega}_{w,N_{\rm a}}^{\mathcal{G}}/(\delta+1)}(\bm{y})$
can be obtained by solving
the alternative problem
\begin{align}
    (\hat{\bm{r}},\hat{\bm{u}})
    &= \argmin_{\substack{\bm{r}\in\mathbb{R}_{+}^{G},\\ \|\bm{u}_{\mathcal{G}_i}\|=1}}
    \bigg(
      \frac{1}{2}\sum_{i=1}^{G} \|r_i\bm{u}_{\mathcal{G}_i}-\bm{y}_{\mathcal{G}_i}\|^2 \notag\\
    &\qquad\qquad
      +\frac{1}{\delta+1}\widetilde{\Omega}_{w,N_{\rm a}}(\bm{r})
    \bigg).
\label{eq:prox_para}
\end{align}

If $\bm{y}_{\mathcal{G}_i}= \bm{0}$,
the minimum is attained with $\bm{x}_{\mathcal{G}_i} \coloneqq \bm{0}$
in this minimization problem,
and with $r_i:=0$ and an arbitrary $\bm{u}_{\mathcal{G}_i}$ in
\eqref{eq:prox_para} so that 
$\bm{x}_{\mathcal{G}_i} = r_i \bm{u}_{\mathcal{G}_i}=\bm{0}$.
Suppose now that $\bm{y}_{\mathcal{G}_i}\neq \bm{0}$.
It is then clear that
$\hat{\bm{u}}_{\mathcal{G}_i}=\bm{y}_{\mathcal{G}_i}/\norm{\bm{y}_{\mathcal{G}_i}}$,
and it can be verified that 
\begin{align}
\label{eq:prox_scalar}
    \hat{\bm{r}} :=&~ [\hat{r}_1, \cdots, \hat{r}_G]^{\top}\nonumber\\
=&~  \argmin_{\bm{r}\in \mathbb{R}^G_{+}} \left(\frac{1}{2}
 \|\bm{r}-\bm{s}\|^2+\frac{1}{\delta+1}\widetilde{\Omega}_{w,N_{\rm a}}(\bm{r})\right)\nonumber\\
=&~ R_{\delta}(\bm{s}),
\end{align}
where $\bm{s}\coloneqq \left[\|\bm{y}_{\mathcal{G}_1}\|,\cdots,\|\bm{y}_{\mathcal{G}_G}\|\right]^{\top}$.
Substituting $\hat{\bm{u}}_{\mathcal{G}_i}$ and $\hat{r}_i=[R_\delta(\bm{s})]_i$ into $\bm{x}_{\mathcal{G}_i}=r_i\bm{u}_{\mathcal{G}_i}$ yields \eqref{eq:group_prox}.

\setcounter{appnum}{10}

 \setcounter{equation}{0}
 \renewcommand{\theequation}{\Alph{appnum}.\arabic{equation}}
 \setcounter{PROP}{0}
 \renewcommand{\thePROP}{\Alph{appnum}.\arabic{PROP}}
 \setcounter{LEM}{0}
 \renewcommand{\theLEM}{\Alph{appnum}.\arabic{LEM}}
 \setcounter{appclaim}{0}
 \renewcommand{\theappclaim}{\Alph{appnum}.\arabic{appclaim}}

\section{Definitions of the Compared Shrinkage Operators}\label{s:sec:shrinkage_defs}
We give the definitions of the shrinkage operators compared with exTrim-$\ell_1$ shrinkage in Section~\ref{sec:numerical} of the main manuscript.
The soft shrinkage is defined componentwise for $\bm{x}\in\mathbb{R}^N$ by
\[
(\mathrm{soft}_{\lambda}(\bm{x}))_n = \operatorname{sgn}(x_n)\,(|x_n|-\lambda)_+,
\]
where $\lambda>0$.
The firm shrinkage~\cite{Gao} is defined componentwise for $\bm{x}\in\mathbb{R}^N$ by
{\medmuskip=3mu\thickmuskip=4mu \[
(\mathrm{firm}_{\lambda_1,\lambda_2}\!(\bm{x}))_n \!=\!\!
\begin{cases}
0, & |x_n|\le \lambda_1,\\
\!\!\dfrac{\lambda_2}{\lambda_2\!-\!\lambda_1}\!\operatorname{sgn}(x_n)\!\,(|x_n|\!-\!\lambda_1), &\!\! \!\!\!\lambda_1\!<\!|x_n|\!<\!\lambda_2,\\
x_n, & |x_n|\ge \lambda_2,
\end{cases}
\]}
where $0<\lambda_1<\lambda_2$.
{%
The firm shrinkage operator is the proximity operator of the MC penalty.
The SCAD shrinkage operator, i.e., the proximity operator of the SCAD penalty~\cite{Fan2001}, is defined componentwise for $\bm{x}\in\mathbb{R}^N$ by
{\medmuskip=3mu\thickmuskip=4mu
\[
(\mathrm{scad}_{\lambda,a}(\bm{x}))_n \!=\!\!
\begin{cases}
\operatorname{sgn}(x_n)\,(|x_n|\!-\!\lambda)_+, & |x_n|\le 2\lambda,\\
\!\!\dfrac{(a\!-\!1)x_n\!-\!\operatorname{sgn}(x_n)\,a\lambda}{a-2}, &\!\! 2\lambda\!<\!|x_n|\!\le\! a\lambda,\\
x_n, & |x_n|> a\lambda,
\end{cases}
\]}
where $\lambda>0$ and $a>2$.
}%

\setcounter{appnum}{11}

 \setcounter{equation}{0}
 \renewcommand{\theequation}{\Alph{appnum}.\arabic{equation}}

 \setcounter{PROP}{0}
 \renewcommand{\thePROP}{\Alph{appnum}.\arabic{PROP}}
 \setcounter{LEM}{0}
 \renewcommand{\theLEM}{\Alph{appnum}.\arabic{LEM}}
 \setcounter{appclaim}{0}
 \renewcommand{\theappclaim}{\Alph{appnum}.\arabic{appclaim}}

 \setcounter{figure}{0}
 \renewcommand{\thefigure}{\Alph{appnum}.\arabic{figure}}
 \setcounter{table}{0}
 \renewcommand{\thetable}{\Alph{appnum}.\arabic{table}}

\section{{Values of $\delta$ Selected in Section~\ref{subsubsec:impact_mismatch}}}\label{s:sec:selected_delta}
{\begin{figure}[!t]
    \centering
    \includegraphics[width=0.45\textwidth]{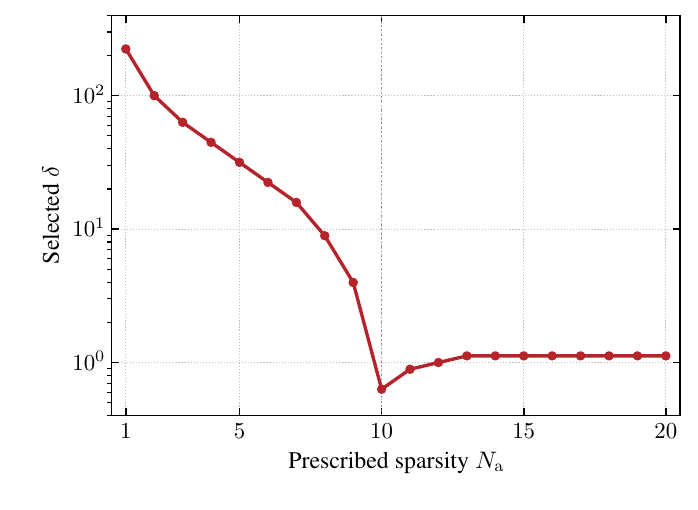}
    \caption{{Values of $\delta$ selected by grid search for each $N_{\mathrm a}$ in Section~\ref{subsubsec:impact_mismatch} of the main manuscript ($k=10$).}}
    \label{s:fig:selected_delta}
\end{figure}}
{%
Figure~\ref{s:fig:selected_delta} shows the values of $\delta$ selected by grid search for each $N_{\mathrm a}$ in Section~\ref{subsubsec:impact_mismatch} of the main manuscript, where $\delta$ is searched over a logarithmically spaced grid. The selected $\delta$ increases monotonically as $N_{\mathrm a}$ decreases from $k=10$, i.e., as underestimation becomes more severe, whereas it stays around $1$ for $N_{\mathrm a}>k$.
}%

\setcounter{appnum}{12}

 \setcounter{equation}{0}
 \renewcommand{\theequation}{\Alph{appnum}.\arabic{equation}}
 \setcounter{PROP}{0}
 \renewcommand{\thePROP}{\Alph{appnum}.\arabic{PROP}}
 \setcounter{LEM}{0}
 \renewcommand{\theLEM}{\Alph{appnum}.\arabic{LEM}}
 \setcounter{appclaim}{0}
 \renewcommand{\theappclaim}{\Alph{appnum}.\arabic{appclaim}}

 \setcounter{figure}{0}
 \renewcommand{\thefigure}{\Alph{appnum}.\arabic{figure}}
 \setcounter{table}{0}
 \renewcommand{\thetable}{\Alph{appnum}.\arabic{table}}

\section{Empirical Relation between $N_{\mathrm a}$ and Image Structure}\label{s:sec:na_property}
{\begin{figure}[t]
    \centering
    \includegraphics[width=0.45\textwidth]{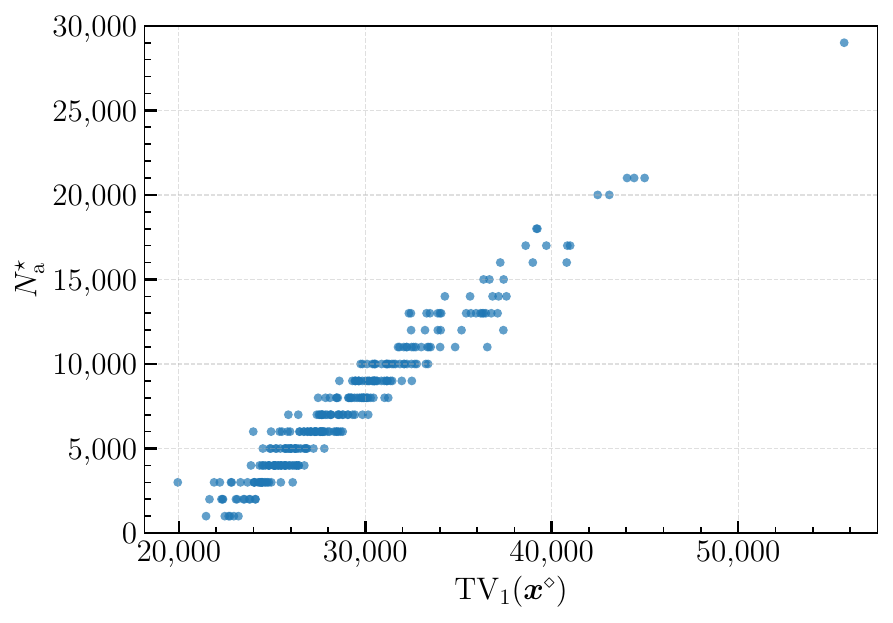}
    \caption{Relationship between $N_{\mathrm a}^\star$ and $\mathrm{TV}_1(\bm{x}^\diamond)$.}
    \label{fig:na_property}
\end{figure}}
In this section, we examine how an optimal choice of $N_{\mathrm a}$ in the image denoising experiments of Section~\ref{sec:exp_3} of the main manuscript is related to the image structure.
To this end, we investigate the relation between
the optimal $N_{\mathrm a}$, say $N_{\mathrm a}^\star$, and
the $\ell_1$ total variation
\begin{align}
\label{s:eq:tv1}
\mathrm{TV}_{1}(\bm{x})
\coloneqq
\sum_{c=1}^{3}\Bigg(
\sum_{i=1}^{256}\sum_{j=1}^{255} |(\nabla_{\mathrm{h}} \bm{x})_{i,j,c}|
\;+\;
\sum_{i=1}^{255}\sum_{j=1}^{256} |(\nabla_{\mathrm{v}} \bm{x})_{i,j,c}|\Bigg),
\end{align}
where
\[
(\nabla_{\mathrm{h}} \bm{x})_{i,j,c} \coloneqq x_{i,j+1,c}-x_{i,j,c},\quad
(\nabla_{\mathrm{v}} \bm{x})_{i,j,c} \coloneqq x_{i+1,j,c}-x_{i,j,c},
\]
and $x_{i,j,c}$ denotes the value of the $c$th color channel at pixel $(i,j)$.
Here, $N_{\mathrm a}^\star$ is determined so as to maximize PSNR
for noise level $0.05$.
We sample
300 images from the BSDS dataset.

Figure \ref{fig:na_property} shows an approximately linear trend between $N_{\mathrm a}^\star$ and $\mathrm{TV}_{1}(\bm{x}^\diamond)$.
{%
Since $\mathrm{TV}_1(\bm{x}^\diamond)$ depends on the unknown true image, this relation does not directly provide a practical rule for selecting $N_{\mathrm a}$.
Nevertheless, it suggests that a suitable $N_{\mathrm a}$ is related to the structure of the underlying image and could be estimated from the observation, e.g., by neural networks, as in noise level estimation~\cite{6466947,guo2019convolutionalblinddenoisingreal}.
Developing such an estimation method for $N_{\mathrm a}$ is left for future work.
}%

\setcounter{appnum}{13}

 \setcounter{equation}{0}
 \renewcommand{\theequation}{\Alph{appnum}.\arabic{equation}}
 \setcounter{PROP}{0}
 \renewcommand{\thePROP}{\Alph{appnum}.\arabic{PROP}}
 \setcounter{LEM}{0}
 \renewcommand{\theLEM}{\Alph{appnum}.\arabic{LEM}}
 \setcounter{appclaim}{0}
 \renewcommand{\theappclaim}{\Alph{appnum}.\arabic{appclaim}}

 \setcounter{figure}{0}
 \renewcommand{\thefigure}{\Alph{appnum}.\arabic{figure}}
 \setcounter{table}{0}
 \renewcommand{\thetable}{\Alph{appnum}.\arabic{table}}

\section{{Convergence Behavior in Image Denoising}}\label{s:sec:convergence}
{\begin{figure}[!t]
    \centering
    \includegraphics[width=0.45\textwidth]{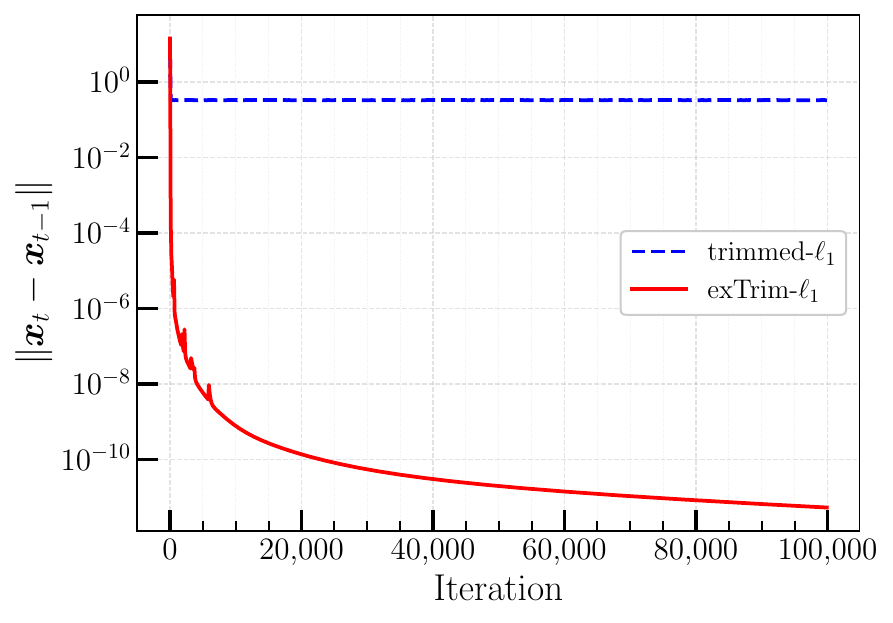}
    \caption{{Convergence curves showing the average $\|\bm{x}_{t}-\bm{x}_{t-1}\|$ between successive iterates for exTrim-$\ell_1$ and trimmed-$\ell_1$.}}
    \label{fig:convergence}
\end{figure}}
{%
Figure~\ref{fig:convergence} shows the convergence curves of Algorithm~\ref{alg:image_denoising} employing exTrim-$\ell_1$ and trimmed-$\ell_1$ shrinkage (with the tuned value of $w$) for noise level $0.05$ in Section~\ref{sec:exp_3_convergence} of the main manuscript, where the vertical axis is $\|\bm{x}_t-\bm{x}_{t-1}\|$.
While the difference for exTrim-$\ell_1$ keeps decreasing, that for trimmed-$\ell_1$ stays constant from the very beginning of the iterations, i.e., the iterates of trimmed-$\ell_1$ do not converge.
}%

\end{document}